\documentclass[a4paper,11pt]{article}
\usepackage{jheppub}
\usepackage[T1]{fontenc}
\usepackage{mathrsfs}
\usepackage{amsmath}
\allowdisplaybreaks[3]
\usepackage{amssymb}
\usepackage{epsfig}
\usepackage{graphicx}
\usepackage{booktabs}
\usepackage{multirow}
\usepackage{subfigure}
\usepackage[section]{placeins}
\usepackage{float}
\usepackage{slashed}
\usepackage{longtable}
\usepackage{rotating}
\usepackage{footnote}
\usepackage{siunitx}
\title{Angular analysis of $\Omega_b\to \Omega(\to \Lambda K)\ell^+\ell^-$ decays}
\author[1]{Zhi-Tian Zou}
\author[1]{Ying Li}
\author[1]{Zhou Rui}
\affiliation[1]{Department of Physics, Yantai University,Qingquan Road, Yantai 264005, China}
\emailAdd{zouzt@ytu.edu.cn}
\emailAdd{liying@ytu.edu.cn}
\emailAdd{jindui1127@126.com}

\abstract{
We carry out a detailed investigation of the rare flavor-changing neutral current (FCNC)  decays \(\Omega_b\to\Omega(\to\Lambda K)\ell^+\ell^-\), which proceed via a spin-\(\frac{1}{2}^+\to\frac{3}{2}^+\) transition. Adopting the helicity basis and keeping lepton masses, we establish for the first time the complete four-fold angular distribution of this four-body decay and derive analytic expressions for a broad set of angular observables, encompassing forward--backward asymmetries,   
and longitudinal polarization fraction. These formulas are general and can be readily extended to other similar \(\frac{1}{2}^+\to\frac{3}{2}^+\) semileptonic decay processes.  Within the perturbative QCD framework, we evaluate the \(\Omega_b\to\Omega\) transition form factors and present the first Standard Model estimates for the differential and integrated branching fractions as well as the angular observables in these channels.  
This work bridges the existing gap in \(\Omega_b\) FCNC studies and offers a benchmark for forthcoming experimental searches and theoretical explorations of spin-\(\frac{3}{2}\) baryon transitions.
}

\begin{document}
\maketitle
\flushbottom
\section{Introduction}
In the Standard Model (SM), quark-level neutral transitions such as \(b\to s\) and \(b\to d\) are forbidden at tree level by the gauge structure of the electroweak interactions. They can arise only through loop diagrams involving the \(W\) boson and up-type quarks, such as penguin and box diagrams, and are further suppressed by the Glashow--Iliopoulos--Maiani (GIM) mechanism~\cite{Glashow:1970gm}. These transitions, which are referred to as flavor-changing neutral current (FCNC) processes, are therefore rare yet highly sensitive to virtual contributions from new particles. They thus provide  one of the most sensitive windows onto  physics beyond the SM~\cite{Blake:2016olu}. Even new degrees of freedom far above the electroweak scale can leave observable imprints in these transitions, making rare FCNC \(b\)-hadron decays an ideal arena for indirect searches for new physics (NP).

In recent years, several deviations from the SM predictions---commonly referred to as ``\(B\) anomalies''---have been reported in rare FCNC \(B\)-meson decays. The lepton-universality ratios \(R_K\) and \(R_{K^*}\)~\cite{LHCb:2021lvy, LHCb:2022qnv, LHCb:2022vje, CMS:2024syx, LHCb:2024rto} no longer constitute a tension, as the latest measurements, including the updated LHCb results at low and high dilepton invariant mass, agree with the SM expectation to within about \(1\sigma\)~\cite{LHCb:2022qnv,LHCb:2022vje,LHCb:2024rto}. The anomalies that currently remain are concentrated instead in the angular observable \(P_5'\) in \(B\to K^*\mu^+\mu^-\)~\cite{Carus:2026uwl}, and in various branching fractions~\cite{LHCb:2014cxe, LHCb:2016ykl, LHCb:2021zwz} and angular distributions~\cite{LHCb:2015svh, CMS:2017rzx, ATLAS:2018gqc, LHCb:2020lmf, LHCb:2020gog, LHCb:2021xxq, LHCb:2023gel, LHCb:2023gpo, LHCb:2024onj, CMS:2024atz} in \(b\to s\ell^+\ell^-\) transitions, such as \(B_s\to \phi\mu^+\mu^-\). See, e.g., the reviews in Refs.~\cite{Albrecht:2021tul,Capdevila:2023yhq}. Although the experimental situation is still evolving, these anomalies have stimulated a vast theoretical literature. If confirmed, they would imply the presence of new operators, new sources of flavor violation, or lepton non-universality in the underlying \(b\to s\ell^+\ell^-\) transition. Because the same quark-level transition governs all hadronic channels containing a \(b\) quark, any NP explanation of the \(B\)-meson anomalies must also manifest itself in \(b\)-baryon decays. Thus, rare baryonic FCNC processes offer a crucial and complementary test of the same short-distance physics.


Baryonic FCNC decays exhibit many distinctive features relative to their mesonic counterparts, offering access to complementary information that is otherwise inaccessible from mesonic decays alone.
First, \(b\) baryon has half-integer spin, so its polarization is a well-defined observable that can be probed through the angular distributions of its decay products. Although the LHC proton beams are unpolarized, \(b\) baryon acquires non-zero polarization through spin-dependent production and hadronization effects. Such polarization can induce additional spin correlations in their decays compared with mesonic decays, making it possible to construct observables sensitive to right-handed currents, tensor operators, and other new-physics structures. Second, a final-state baryon can be self-analyzed through its weak decay, e.g., $\Lambda\to p\pi$. The angular distribution of the proton directly reflects the $\Lambda$ polarization, allowing lepton--hadron spin correlations to be measured. This gives access to polarization observables that are not available in the same way in mesonic decays. Third, baryonic FCNC decays involve a larger number of angular variables: the lepton-pair angles, the orientation of the final-state baryon, and, when the subsequent baryon decay is reconstructed, its decay angles. In the case of \(\Omega_b\to\Omega\ell^+\ell^-\), the final-state \(\Omega\) has spin-\(\frac{3}{2}\), which enlarges the spin space and leads to a more involved angular distribution, thereby providing a larger set of independent angular observables~\cite{Gutsche:2013pp,Boer:2014kda}. Fourth, a \(\frac{1}{2}\to\frac{1}{2}\) baryon transition involves about ten independent form factors, while a \(\frac{1}{2}\to\frac{3}{2}\) transition involves even more. Both cases require more form factors than a \(0\to1\) transition such as \(B\to K^*\ell^+\ell^-\). The additional helicity amplitudes give rise to a larger set of independent angular observables, which depend on different combinations of Wilson coefficients and form factors. This allows different Wilson coefficients and new-physics operators to be disentangled more effectively.
Fifth, baryon angular distributions and polarization observables can provide complementary sensitivity to scalar, pseudoscalar, tensor, and right-handed operators. Some of these operators may be suppressed or difficult to disentangle in mesonic decays, whereas in baryonic decays they can be probed through different angular correlations and polarization asymmetries. Finally, the spectator system in a baryon consists of two quarks---e.g., \(ud\) in \(\Lambda_b\) or \(ss\) in \(\Omega_b\)---whereas in a meson it is a single antiquark. Consequently, the non-perturbative QCD effects, final-state interactions, and resonance structures can differ significantly. Baryonic FCNC decays therefore offer additional handles on hadronic uncertainties and provide complementary cross-checks of various theoretical calculations.

The baryonic FCNC sector has so far been dominated by studies of \(\Lambda_b\to \Lambda\) transitions~\cite{LHCb:2018jna}. Experimentally, LHCb has observed \(\Lambda_b\to \Lambda\gamma\)~\cite{LHCb:2019wwi} and \(\Lambda_b\to \Lambda\mu^+\mu^-\)~\cite{LHCb:2015tgy}, and has measured several angular observables in these channels~\cite{LHCb:2018jna}. On the theoretical side, \(\Lambda_b\to \Lambda\ell^+\ell^-\) has been analyzed in detail within the effective Hamiltonian framework, using form factors obtained from lattice QCD~\cite{Detmold:2016pkz,Detmold:2012vy}, QCD sum rules~\cite{Aliev:2010uy}, SCET sum rules~\cite{Lu:2025gjt}, and quark models~\cite{Faustov:2017wbh}. These studies have established that baryonic FCNC decays offer valuable sensitivity to the Wilson coefficients of the \(b\to s\ell^+\ell^-\) effective Hamiltonian and can probe NP scenarios that are difficult to access in mesonic modes. Nevertheless, both experimental and theoretical efforts have concentrated almost exclusively on \(\frac{1}{2}^+ \to \frac{1}{2}^+\) transitions, such as \(\Lambda_b\to\Lambda\) and \(\Xi_b\to\Xi\)~\cite{Rui:2025ajk,Nayek:2020hna,Farrell:2026swf,Azizi:2011mw,LHCb:2026ymd}, and, more recently, on the \(\frac{1}{2}^+ \to \frac{3}{2}^-\) transition \(\Lambda_b\to\Lambda(1520)\)~\cite{Amhis:2020phx,Li:2022nim,LHCb:2023ptw,Huang:2024oik,LHCb:2026dbi}. Other \(b\)-baryon FCNC channels have so far received considerably less attention.

In particular, FCNC decays of the \(\Omega_b\) baryon into the \(\Omega\) baryon have not yet been studied in detail, either experimentally or theoretically. The \(\Omega_b^-\) baryon has quark content \(bss\) and belongs to the spin-\(\frac{1}{2}\) sextet of bottom baryons, whereas the \(\Omega^-\) baryon has quark content \(sss\) and is a member of the spin-\(\frac{3}{2}\) decuplet. The underlying FCNC transition is therefore \(b\to s\ell^+\ell^-\) or \(b\to s\gamma\), with the spectator \(ss\) pair remaining in the final state. The spin-\(\frac{3}{2}\) nature of the \(\Omega\) baryon implies a substantially larger number of independent form factors and helicity amplitudes than in the \(\frac{1}{2}\to\frac{1}{2}\) case, including additional contributions associated with the spin-\(\frac{3}{2}\) component. 
These additional contributions can significantly affect the observable in certain kinematic region, resulting in a differential distribution that differs from the one obtained without them. 
 Although the $\Lambda(1520)$ is also a spin-$\frac{3}{2}$ resonance, it decays predominantly via the strong interaction, which conserves parity; consequently, the angular distribution of its decay products cannot exhibit a non-zero hadronic-side asymmetry. In contrast, the $\Omega$ is the only known baryon of a spin--$\frac{3}{2}$ that decays weakly. The parity-violating nature of this weak decay makes the angular distribution of its decay products directly reflect the $\Omega$ polarization and exhibit non-zero hadronic-side asymmetries. Therefore, the $\Omega_b\to\Omega$ transition provides additional hadronic-side observables that are inaccessible in the $\Lambda_b\to\Lambda(1520)$ channel. To the best of our knowledge, the full angular distribution of the four-body decay \(\Omega_b\to \Omega(\to \Lambda K)\ell^+\ell^-\) remains unavailable at present. The full angular distribution can be described by three helicity angles associated with the lepton- and hadron-side decay planes, leading to a much larger set of angular observables. These include forward-backward asymmetries, lepton-side and hadron-side asymmetries, polarization parameters, and angular coefficients that are sensitive to different combinations of Wilson coefficients. Such observables can distinguish among scalar, pseudoscalar, vector, axial-vector, and tensor NP operators, and can test the chirality structure of the underlying \(b\to s\ell^+\ell^-\) interaction. The study of \(\Omega_b\to \Omega(\to \Lambda K)\ell^+\ell^-\)  therefore provides a novel and potentially powerful probe of NP that is complementary to both mesonic and \(\Lambda_b\) baryonic decays.

Theoretically, the decays \(\Omega_b\to \Omega(\to \Lambda K)\ell^+\ell^-\) can be analyzed using the standard effective Hamiltonian for \(b\to s\ell^+\ell^-\) transitions. In the SM, the relevant operators are the electromagnetic dipole operator \(\mathcal{O}_7\), the vector operator \(\mathcal{O}_9\), and the axial-vector operator \(\mathcal{O}_{10}\), with associated Wilson coefficients \(C_7\), \(C_9\), and \(C_{10}\). New physics can modify these coefficients and can also generate additional operators, such as scalar, pseudoscalar, and tensor operators, which are absent or highly suppressed in the SM.
The hadronic matrix elements of these operators between the \(\Omega_b\) and \(\Omega\) states are parameterized in terms of form factors,
and their calculation requires nonperturbative methods such as lattice QCD, light-cone QCD sum rules, or quark models. The resulting form factors encode the internal structure of the baryons and are essential for making reliable predictions for the decay rates and angular observables.

Motivated by the above considerations, we perform a detailed study of the FCNC decays \(\Omega_b\to \Omega(\to \Lambda K)\ell^+\ell^-\). Working within the SM, we derive for the first time the full angular distribution for these decays in the helicity basis and obtain analytic expressions for a set of angular observables. Using the perturbative QCD approach (PQCD), we calculate the relevant form factors and thereby provide the first SM predictions for these decays. We then compare our results with those for the \(\Lambda_b\to \Lambda\ell^+\ell^-\) and \(\Xi_b\to \Xi \ell^+\ell^-\) processes and discuss the complementarity as well as differences between these channels. This work aims to fill the current gap in the study of \(\Omega_b\) semileptonic FCNC decays, to provide a benchmark for future experimental searches, and to stimulate further theoretical investigations of spin-\(\frac{3}{2}\) baryon transitions in the era of precision flavor physics.

\section{Effective Hamiltonian}\label{sec:framework}
The FCNC transition \(b\to s\ell^+\ell^-\) is governed by the weak effective Hamiltonian
\begin{equation}\label{eq:heff}
\mathcal{H}_{\text{eff}}(b \to s\ell^+ \ell^-)
= -\frac{4G_F}{\sqrt{2}} V_{tb} V_{ts}^*
\sum_{i}C_i(\mu)\,\mathcal{O}_i(\mu).
\end{equation}
Here \(G_F\) is the Fermi constant, \(\alpha_e=e^2/4\pi\) is the fine-structure constant, and \(V_{tb}V_{ts}^*\) are the relevant Cabibbo--Kobayashi--Maskawa (CKM) matrix elements. The Wilson coefficients \(C_i(\mu)\) encode the short-distance physics, while the matrix elements of the operators \(\mathcal{O}_i(\mu)\) encode the long-distance physics.

In the SM, it is sufficient to consider the radiative  operator \(\mathcal{O}_7\)  describing the  \(b\to s\gamma\) transition with an on-shell photon then decaying into the lepton pair and two semileptonic operators \(\mathcal{O}_{9\ell}\) and \(\mathcal{O}_{10\ell}\), which involve different lepton chiralities. The relevant dimension-four operators for \(b\to s\ell^+\ell^-\) transitions are
\begin{align}
\mathcal{O}_{7} &= \frac{e}{16\pi^2} m_b\,
(\bar{s}\sigma_{\mu\nu} P_{R(L)} b) F^{\mu\nu}, \\
\mathcal{O}_{9\ell} &= \frac{e^2}{16\pi^2}\,
(\bar{s}\gamma_\mu P_{L(R)} b)(\bar{\ell}\gamma^\mu \ell), \\
\mathcal{O}_{10\ell} &= \frac{e^2}{16\pi^2}\,
(\bar{s}\gamma_\mu P_{L(R)} b)(\bar{\ell}\gamma^\mu \gamma_5 \ell),
\end{align}
with the left- and right-handed chiral projection operators
\(P_{L,R}=\frac{1}{2}(1\mp\gamma_5)\)
and \(\sigma_{\mu\nu}=\frac{i}{2}[\gamma_\mu,\gamma_\nu]\).
The \(b\)-quark mass multiplying the dipole operator is defined in the \(\overline{\text{MS}}\) scheme.

The four-quark current--current and QCD-penguin operators, usually denoted \(\mathcal{O}_{1\text{--}6}\), also contribute to \(b\to s\ell^+\ell^-\) transitions. We retain only their factorizable quark-loop and gluon-penguin contributions, which are conventionally absorbed into the effective Wilson coefficients \(C^{\mathrm{eff}}_{7,9}\). In our calculation, we neglect the long-distance contributions from the charmonium family entering the effective Wilson coefficients, and take the Wilson coefficients at the scale \(\mu=4.8\) GeV as~\cite{Descotes-Genon:2013vna}
\[
C_7^{\mathrm{eff}}=-0.2923,\qquad
C_9^{\mathrm{eff}}=4.0749,\qquad
C_{10}=-4.3085.
\]

\section{Kinematics of  \texorpdfstring{$\Omega_b\to \Omega (\rightarrow \Lambda K) \ell^+\ell^- $}{Omega	extunderscore b to Omega (to Lambda K) l+l-} decays }\label{sec:kin}
  \begin{figure}[htbp]
	\begin{center}
    \centerline{\epsfxsize=10cm \epsffile{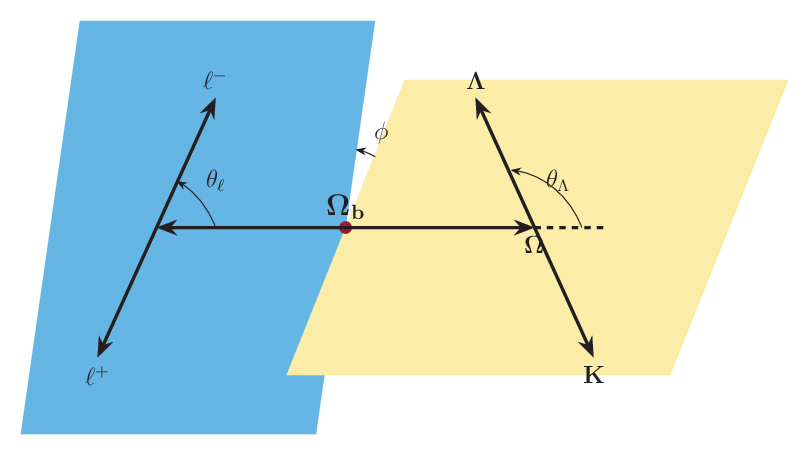}}
     \vspace{0.5cm}
     \caption{Decay geometries for the four-body  $\Omega_b\rightarrow \Omega (\to \Lambda K) \ell^+\ell^- $ decays.
     The angles are defined in the corresponding rest frames.}
		\label{fig:four}
	\end{center}
\end{figure}
The momenta and spin variables of the particles in the decay chain
\(\Omega_b\to \Omega \ell^+\ell^-\), \(\Omega\to \Lambda K\) are assigned as
\begin{equation}
\Omega_b(p_1, s_1) \to [\Omega(p_2, s_2)\to \Lambda (p_3,s_3) K(p_4)]
\ell^-(q_1,s_{\ell^-}) \ell^+(q_2,s_{\ell^+}),
\end{equation}
where \(p_1,p_2,p_3,p_4,q_1,q_2\) are the four-momenta of
\(\Omega_b,\Omega,\Lambda,K,\ell^-,\ell^+\), respectively, and \(s_i\) denote
the projections of the corresponding baryonic or leptonic spins onto the
\(z\)-axis in their respective rest frames. For later convenience, we define
the four-momentum of the dilepton pair as \(q=q_1+q_2\), which is also the
momentum transferred to the leptons and satisfies \(q=p_1-p_2\). The physical
region of \(q^2\) is then
\[
q^2\in\left[4m_\ell^2,(m_1-m_2)^2\right],
\]
where \(m_1\), \(m_2\), and \(m_\ell\) are the masses of
\(\Omega_b\), \(\Omega\), and the charged lepton \(\ell\), respectively.
Finally, for the secondary decay \(\Omega\to\Lambda K\), momentum conservation
implies \(p_2=p_3+p_4\).

The decay can be fully described by four independent kinematic variables, which we choose as the dilepton invariant mass squared \(q^2\); the angle \(\theta_\ell\), defined as the angle between the \(\ell^-\) momentum and the \(+z\)-axis in the dilepton rest frame; the angle \(\theta_\Lambda\), defined as the angle between the \(\Lambda\) momentum and the \(+z\)-axis in the \(\Lambda K\) rest frame; and the angle \(\phi\) between the \(\ell^+\ell^-\) and \(\Lambda K\) decay planes. The allowed ranges for the angles are \(\theta_\ell,\theta_\Lambda\in[0,\pi]\) and \(\phi\in[0,2\pi]\). A visual representation of this angular basis is shown in the figure~\ref{fig:four}.

In the rest frame of the \(\Omega_b\) baryon, the daughter \(\Omega\) baryon and the dilepton pair move back-to-back. We assume that the \(\Omega\) travels along the positive \(z\)-direction and the lepton pair along the negative \(z\)-direction. The relevant four-momenta in this frame are
\begin{align}
p_1^\mu &= (m_1,0,0,0), \quad
p_2^\mu = (E_2,0,0,P_2), \quad
q^\mu = (q^0,0,0,-P_2),
\end{align}
where
\[
E_2=\frac{m_1^2+m_2^2-q^2}{2m_1},\qquad
q^0=\frac{m_1^2-m_2^2+q^2}{2m_1},\qquad
P_2=\frac{\sqrt{s_+s_-}}{2m_1},
\]
with \(s_\pm=(m_1\pm m_2)^2-q^2\).

In the dilepton rest frame, assuming that the negatively charged lepton \(\ell^-\) moves in the direction \((\theta=\theta_\ell,\phi=0)\), we have
\begin{align}
q_1^\mu &= (E_\ell, P_\ell \sin\theta_\ell, 0, P_\ell \cos\theta_\ell), \quad
q_2^\mu = (E_\ell, -P_\ell \sin\theta_\ell, 0, -P_\ell \cos\theta_\ell),
\end{align}
with
\[
P_\ell=E_\ell \beta_\ell,\qquad
E_\ell=\frac{\sqrt{q^2}}{2},\qquad
\beta_\ell=\sqrt{1-\frac{4m_\ell^2}{q^2}}.
\]
Here \(E_\ell\), \(P_\ell\), and \(\beta_\ell\) denote the lepton energy, three-momentum magnitude,  and velocity, respectively.
Our choice of gauge-boson polarizations is detailed in appendix~\ref{sec:pol}.

Similarly, in the rest frame of \(\Omega\), we take the final-state \(\Lambda\) baryon to move along the \((\theta_\Lambda,\phi)\) direction, so that the \(K\) meson moves along the \((\pi-\theta_\Lambda,\pi+\phi)\) direction. We therefore have
\begin{align}
p_2^\mu &= (m_2,0,0,0), \nonumber\\
p_3^\mu &= (E_3, P_3\sin\theta_\Lambda\cos\phi, P_3\sin\theta_\Lambda\sin\phi, P_3\cos\theta_\Lambda), \nonumber\\
p_4^\mu &= (E_4, -P_3\sin\theta_\Lambda\cos\phi, -P_3\sin\theta_\Lambda\sin\phi, -P_3\cos\theta_\Lambda),
\end{align}
with
\begin{align}
E_3 &= \frac{m_2^2+m_3^2-m_4^2}{2m_2}, \quad
E_4 = \frac{m_2^2-m_3^2+m_4^2}{2m_2}, \quad
P_3 = \frac{\sqrt{\lambda(m_2^2,m_3^2,m_4^2)}}{2m_2},
\end{align}
where \(\lambda(x, y, z) = x^2 + y^2 + z^2 - 2xy - 2xz - 2yz\) is the kinematic triangle K\"all\'en function.
Here \(E_3\) and \(E_4\) are the energies of the \(\Lambda\) and \(K\) in the \(\Omega\) rest frame, and \(P_3\) is the magnitude of their common three-momentum. The masses \(m_2\), \(m_3\), and \(m_4\) correspond to the \(\Omega\), \(\Lambda\), and \(K\), respectively.

\section{Decay amplitudes }
We derive the decay distribution within the helicity formalism, specializing to the case of an unpolarized \(\Omega_b\). Starting from the Hamiltonian given in Eq.~(\ref{eq:heff}), the decomposition of the operators into hadronic and leptonic currents leads to
\begin{align}
\mathcal{M}(s_1, s_3, s_{\ell^+}, s_{\ell^-})
&=
\frac{4G_F}{\sqrt{2}} V_{tb} V_{ts}^* \sum_{i} C_{i}
\langle \ell^+(s_{\ell^+}) \ell^- (s_{\ell^-})| O_{\text{L}, i}^{\mu} | 0 \rangle
\langle \Lambda (s_3) K| O_{\text{H}, i}^{\nu} | \Omega_{b}(s_1) \rangle
g_{\mu \nu}\nonumber\\
&=
\frac{4G_F}{\sqrt{2}} V_{tb} V_{ts}^* \sum_{s_V} g_{s_Vs_V}\sum_{i}
\bigl[\epsilon_\mu(s_V)
\langle \ell^+(s_{\ell^+}) \ell^- (s_{\ell^-})| O_{\text{L}, i}^{\mu} | 0 \rangle\bigr]\nonumber\\
& \qquad
\times C_{i}
\bigl[\epsilon_\nu^*(s_V)
\langle \Lambda (s_3) K| O_{\text{H}, i}^{\nu} | \Omega_{b}(s_1) \rangle\bigr]\nonumber\\
&=
\frac{G_F\alpha_e}{4\sqrt{2}\pi} V_{tb} V_{ts}^* \sum_{s_V} g_{s_Vs_V}
\mathcal H(s_1, s_3, s_V) L(s_{\ell^+}, s_{\ell^-}, s_V),
\end{align}
where the completeness relation in Eq.~(\ref{eq:ee}) is implied. The polarization vectors \(\epsilon_\mu(s_V)\), with \(s_V=t,0,\pm\), correspond to the virtual gauge boson that decays into the dilepton pair. \(\mathcal H\) and \(L\) represent the Lorentz-invariant hadronic and leptonic matrix elements, respectively.

The hadronic decay proceeds in two steps: \(\Omega_b\to \Omega\) followed by \(\Omega\to\Lambda K\). Focusing on the hadronic part and inserting the one-particle completeness states of the intermediate baryon, one obtains
\begin{align}
\langle \Lambda (s_3) K| O_{\text{H}, i}^{\nu} | \Omega_{b}(s_1) \rangle
=
\sum_{s_2} \int \frac{d^4 p_2}{(2\pi)^4}
\frac{i}{p_2^2 - m_2^2 + i\,m_2 \Gamma_2}
\langle \Lambda (s_3) K| \Omega (s_2) \rangle
\langle \Omega (s_2)| O_{\text{H}, i}^{\nu} | \Omega_{b}(s_1) \rangle,
\end{align}
with \(\Gamma_2\) being the decay width of the intermediate state. Therefore, the hadronic decay amplitude \(\mathcal H(s_1, s_3, s_V)\) can be decomposed as
\begin{align}
\mathcal H(s_1, s_3, s_V)
=
\sum_{s_2}
H(s_1, s_2, s_V)
\frac{i}{p_2^2 - m_2^2 + i\,m_2 \Gamma_2}
H^\prime(s_2, s_3),
\end{align}
where the helicity conservation equation reads \(s_1=s_2-s_V\).

In what follows, we successively calculate the three amplitudes:
\(H(s_1,s_2,s_V)\) for the \(\Omega_b\to\Omega\) transition,
\(H^\prime(s_2,s_3)\) for the \(\Omega\to\Lambda K\) decay, and
\(L(s_{\ell^+},s_{\ell^-},s_V)\) for the leptonic part.

\subsection{\texorpdfstring{$\Omega_b \rightarrow \Omega$}{Omega	extsubscript{b} -> Omega} hadronic helicity amplitudes and helicity based form factors}
The \(\Omega_b\to\Omega\) hadronic helicity amplitudes,
\(H^{\Gamma_i}_{s_2s_V}\),\footnote{Here we adopt the shorthand
\(H^{\Gamma_i}_{s_2s_V}\equiv
H^{\Gamma_i}(s_1,s_2,s_V)\), with
\(\Gamma_i=V,A,T,T5\) denoting the vector, axial-vector, tensor, and
pseudotensor currents, respectively. The helicity of the parent baryon is
suppressed in the amplitudes, since it is fixed by the helicity-conservation
relation \(s_1=s_2-s_V\).}
are defined as the projections of the \(\Omega_b\to\Omega\) hadronic matrix
elements onto the polarization direction of the virtual gauge boson decaying
into the dilepton pair,
\begin{align}
H^{V(A)}_{s_2s_V}&=
\epsilon_\mu^*(s_V)
\langle \Omega(p_2,s_2) | \bar{s}\gamma^\mu(\gamma_5) b |
\Omega_b( p_1,s_1) \rangle,\nonumber\\
H^{T(T5)}_{s_2s_V} &=
\epsilon_\mu^*(s_V)
\langle \Omega(p_2,s_2) | \bar{s} i \sigma^{\mu\nu}q_\nu(\gamma_5) b |
\Omega_b(p_1,s_1) \rangle.
\end{align}
In the helicity basis, the hadronic matrix elements for a $\frac{1}{2}^{+}\to \frac{3}{2}^{+}$ transition are conventionally expressed in terms of form factors as
\begin{align}
\langle \Omega(p_2,s_2) | \bar{s} \gamma^\mu b | \Omega_b(p_1,s_1) \rangle
&= -\bar{u}_2^\alpha(p_2,s_2) \gamma_5 \Bigg\{
p_{1\alpha} \Bigg[
   f_t^V (m_1+m_2) \frac{q^\mu}{q^2}
 + f_0^V \frac{m_1-m_2}{s_-} e^\mu \notag \\
&\quad + f_\perp^V \left( \gamma^\mu + \frac{2m_2}{s_-} p_1^\mu - \frac{2m_1}{s_-} p_2^{\mu} \right)
\Bigg]+ f_g^V \Bigg[
   g_{\mu\alpha}
   - p_{1\alpha}\frac{m_2}{s_+} \notag \\
&\quad
   \left( \gamma^\mu + 2\frac{p_2^{\mu}}{m_2}
          - 2 \frac{m_2 p_1^\mu - m_1 p_2^\mu}{s_-}
   \right)
\Bigg] \Bigg\} u_1(p_1,s_1), \notag \\[2ex]
\langle \Omega(p_2,s_2) | \bar{s} \gamma^\mu \gamma_5 b | \Omega_b(p_1,s_1) \rangle
&= \bar{u}_2^\alpha(p_2,s_2) \Bigg\{
p_{1\alpha} \Bigg[
   f_t^A (m_1-m_2) \frac{q^\mu}{q^2}   + f_0^A \frac{m_1+m_2}{s_+} e^\mu \notag \\
&\quad + f_\perp^A \left( \gamma^\mu - \frac{2m_2}{s_+} p_1^\mu - \frac{2m_1}{s_+} p_2^{\mu} \right)
\Bigg] + f_g^A \Bigg[
   g_{\mu\alpha}
   + p_{1\alpha}\frac{m_2}{s_-} \notag \\
&\quad
   \left( \gamma^\mu - 2\frac{p_2^{\mu}}{m_2}
          + 2 \frac{m_2 p_1^\mu + m_1 p_2^\mu}{s_+}
   \right)
\Bigg] \Bigg\} u_1(p_1,s_1), \notag \\[2ex]
\langle \Omega(p_2,s_2) | \bar{s} i \sigma^{\mu\nu} q_\nu b | \Omega_b(p_1,s_1) \rangle
&= -\bar{u}_2^\alpha(p_2,s_2) \gamma_5 \Bigg\{
p_{1\alpha} \Bigg[
   f_0^T \frac{q^2}{s_-} e^\mu + f_\perp^T (m_1-m_2) \notag \\
&\quad
   \left( \gamma^\mu + \frac{2m_2}{s_-} p_1^\mu - \frac{2m_1}{s_-} p_2^{\mu} \right)
\Bigg]+ f_g^T \Bigg[
   g_{\mu\alpha}
   - p_{1\alpha}\frac{m_2}{s_+} \notag \\
&\quad
   \left( \gamma^\mu + 2\frac{p_2^{\mu}}{m_2}
          - 2 \frac{m_2 p_1^\mu - m_1 p_2^\mu}{s_-}
   \right)
\Bigg] \Bigg\} u_1(p_1,s_1), \notag \\[2ex]
\langle \Omega(p_2,s_2) | \bar{s} i \sigma^{\mu\nu} q_\nu \gamma_5 b | \Omega_b(p_1,s_1) \rangle
&= -\bar{u}_2^\alpha(p_2,s_2) \Bigg\{
p_{1\alpha} \Bigg[
   f_0^{T5} \frac{q^2}{s_+} e^\mu   + f_\perp^{T5} (m_1+m_2) \notag \\
&\quad
   \left( \gamma^\mu - \frac{2m_2}{s_+} p_1^\mu - \frac{2m_1}{s_+} p_2^{\mu} \right)
\Bigg]
 + f_g^{T5} \Bigg[
   g_{\mu\alpha}
   + p_{1\alpha}\frac{m_2}{s_-} \notag \\
&\quad
   \left( \gamma^\mu - 2\frac{p_2^{\mu}}{m_2}
          + 2 \frac{m_2 p_1^\mu + m_1 p_2^\mu}{s_+}
   \right)
\Bigg] \Bigg\} u_1(p_1,s_1),
\end{align}
with $e^{\mu} = p_1^{\mu} + p_2^{\mu} - \frac{q^{\mu}}{q^2} (m_1^2 - m_2^2)$ and $e^2=-\frac{\lambda(m_1^2,m_2^2,q^2)}{q^2}$.
The spin-\(\frac{3}{2}\) projection of a Rarita-Schwinger object is denoted by
\(\bar{u}_2^\alpha(p_2,s_2)\), where \(\alpha\) is a Lorentz index. It
satisfies the usual projective and transversity conditions~\cite{Rui:2023fiz}
\[
\gamma_\alpha u_2^\alpha(p_2,s_2)=0,\qquad
p_{2\alpha} u_2^\alpha(p_2,s_2)=0,
\]
and is normalized as
\[
\bar{u}_2^\alpha(p_2,s_2)u_{2\alpha}(p_2,s_2)=2m_2.
\]
Consequently, the \(\Omega_b\to\Omega\) transition is
characterized by fourteen independent form factors, which are functions of
\(q^2\) only. Although these helicity-basis form factors are independent,
they are subject to certain constraints at the kinematic endpoints. For
instance, the tensor-pseudotensor operator identity
\[
2\sigma_{\mu\nu}\gamma_5=i\epsilon_{\mu\nu\rho\sigma}\sigma^{\rho\sigma}
\]
relates the tensor and pseudotensor form factors~\cite{Hiller:2021zth},
yielding
\begin{align}\label{eq:rela}
f_\perp^{T5}(0)=f_\perp^{T}(0),\qquad
f_g^{T5}(0)=f_g^{T}(0)\frac{m_1-m_2}{m_1+m_2}.
\end{align}
Furthermore, requiring that the vector and axial-vector matrix elements have
no singularity at either \(q^2=0\) or
\(q^2_{\text{max}}=(m_1-m_2)^2\) leads to the following constraints:
\begin{align}\label{eq:rela1}
f_t^{V/A}(0)=f_0^{V/A}(0),\qquad
f_g^{V}(q^2_{\text{max}})=4m_1
\bigl[f_0^{V}(q^2_{\text{max}})-f_\perp^{V}(q^2_{\text{max}})\bigr].
\end{align}

Using the polarization conventions presented in Appendix~\ref{sec:pol}, the complete helicity amplitudes $H^{V}_{s_2s_V}$ for the vector current  read as
\begin{align}
H^{V}_{s_2t} &= -f_t^V(q^2)\frac{m_1+m_2}{\sqrt{q^2}}\bar u_{2}^{\alpha}(p_2,s_2)p_{1\alpha}\gamma_5u_{1}(p_1,s_1),\nonumber\\
H^{V}_{s_20}&= f_0^V(q^2)\frac{m_1-m_2}{\sqrt{q^2}}\frac{\sqrt{s_+}}{\sqrt{s_-}}\bar u_{2}^{\alpha}(p_2,s_2)p_{1\alpha}\gamma_5u_{1}(p_1,s_1),\nonumber\\
H^{V}_{s_2\pm1} &= \left[f_\bot^V(q^2)-\frac{m_2}{s_+}f_g^V(q^2)\right]\bar  u_{2}^{\alpha}(p_2,s_2)p_{1\alpha} \rlap{/}{\epsilon}^*(\pm)\gamma_5u_{1}(p_1,s_1)\nonumber\\& -
f_g^V (q^2) \bar u_{2}^{\alpha}(p_2,s_2)\epsilon^{*}_{\alpha}(\pm)\gamma_5 u_{1}(p_1,s_1).
\end{align}
Analogous expressions for the helicity amplitudes of the axial-vector, tensor, and pseudotensor currents are written as
\begin{align}
H^{A}_{s_2t} &= f_t^A(q^2)\frac{m_1-m_2}{\sqrt{q^2}}\bar u_{2}^{\alpha}(p_2,s_2)p_{1\alpha} u_{1}(p_1,s_1),\nonumber\\
H^{A}_{s_20} &= -f_0^A(q^2)\frac{m_1+m_2}{\sqrt{q^2}}\frac{\sqrt{s_-}}{\sqrt{s_+}}\bar u_{2}^{\alpha}(p_2,s_2)p_{1\alpha} u_{1}(p_1,s_1),\nonumber\\
H^{A}_{s_2\pm1} &= \left[f_\bot^A(q^2)+\frac{m_2}{s_-}f_g^A(q^2)\right]\bar u_{2}^{\alpha}(p_2,s_2)p_{1\alpha} \rlap{/}{\epsilon}^*(\pm) u_{1}(p_1,s_1) \nonumber\\&+
f_g^A (q^2)\bar u_{2}^{\alpha}(p_2,s_2) \epsilon^{*\alpha}(\pm)  u_{1}(p_1,s_1),\nonumber\\
H^{T}_{s_20} &= f_0^T(q^2)\sqrt{q^2}  \frac{\sqrt{s_+}}{\sqrt{s_-}}\bar u_{2}^{\alpha}(p_2,s_2)p_{1\alpha}  \gamma_5 u_{1}(p_1,s_1),\nonumber\\
H^{T}_{s_2\pm1} &= \left[f_\bot^T(q^2)(m_1-m_2)-\frac{m_2}{s_+}f_g^T(q^2)\right]\bar u_{2}^{\alpha}(p_2,s_2)p_{1\alpha} \rlap{/}{\epsilon}^*(\pm)\gamma_5u_{1}(p_1,s_1)\nonumber\\&-
f_g^T (q^2)\bar u_{2}^{\alpha}(p_2,s_2)\epsilon^{*\alpha}(\pm)\gamma_5 u_{1}(p_1,s_1),\nonumber\\
H^{T5}_{s_20} &= f_0^{T5}(q^2)\sqrt{q^2}  \frac{\sqrt{s_-}}{\sqrt{s_+}}\bar u_{2}^{\alpha}(p_2,s_2)p_{1\alpha}   u_{1}(p_1,s_1),\nonumber\\
H^{T5}_{s_2\pm1}&= -\left[f_\bot^{T5}(q^2)(m_1+m_2)+\frac{m_2}{s_-}f_g^{T5}(q^2)\right]\bar u_{2}^{\alpha}(p_2,s_2)p_{1\alpha}\rlap{/}{\epsilon}^*(\pm) u_{1}(p_1,s_1)\nonumber\\& -
f_g^{T5} (q^2)\bar u_{2}^{\alpha}(p_2,s_2)\epsilon^{*\alpha}(\pm)  u_{1}(p_1,s_1).
\end{align}
Using the expression for the spinor matrix elements given in appendix~\ref{sec:spinor},
the nonzero terms for the above helicity amplitudes of the vector, axial-vector, tensor, and pseudotensor currents are collected as
\begin{align}\label{eq:ffs}
H^{V}_{\pm \frac{1}{2}t} &=\pm \frac{f_t^V(q^2)(m_1+m_2)s_-\sqrt{s_+}}{\sqrt{6q^2}m_2}, \nonumber\\
H^{V}_{\pm \frac{1}{2}0} &=\mp \frac{f_0^V(q^2)(m_1-m_2)s_+\sqrt{s_-}}{\sqrt{6q^2}m_2}, \nonumber\\
H^{V}_{\pm \frac{1}{2}\pm1} &=\mp \frac{f_\bot^V(q^2)s_+\sqrt{s_-}}{\sqrt{3}m_2}, \nonumber\\
H^{V}_{\pm \frac{3}{2}\pm1} &=\pm f_g^V(q^2)\sqrt{s_-}, \nonumber\\
H^{A}_{\pm \frac{1}{2}t} &=  \frac{f_t^A(q^2)(m_1-m_2)s_+\sqrt{s_-}}{\sqrt{6q^2}m_2}, \nonumber\\
H^{A}_{\pm \frac{1}{2}0} &=- \frac{f_0^A(q^2)(m_1+m_2)s_-\sqrt{s_+}}{\sqrt{6q^2}m_2}, \nonumber\\
H^{A}_{\pm \frac{1}{2}\pm1} &=- \frac{f_\bot^A(q^2)s_-\sqrt{s_+}}{\sqrt{3}m_2}, \nonumber\\
H^{A}_{\pm \frac{3}{2}\pm1} &= f_g^A(q^2)\sqrt{s_+}, \nonumber\\
H^{T}_{\pm \frac{1}{2}0} &=\mp \frac{f_0^T(q^2)s_+\sqrt{q^2s_-}}{\sqrt{6}m_2}, \nonumber\\
H^{T}_{\pm \frac{1}{2}\pm1} &=\mp \frac{f_\bot^T(q^2)(m_1-m_2)s_+\sqrt{s_-}}{\sqrt{3}m_2}, \nonumber\\
H^{T}_{\pm \frac{3}{2}\pm1} &=\pm f_g^T(q^2)\sqrt{s_-}, \nonumber\\
H^{T5}_{\pm \frac{1}{2}0} &=  \frac{f_0^{T5}(q^2)s_-\sqrt{q^2s_+}}{\sqrt{6}m_2}, \nonumber\\
H^{T5}_{\pm \frac{1}{2}\pm1}&=  \frac{f_\bot^{T5}(q^2)(m_1+m_2)s_-\sqrt{s_+}}{\sqrt{3}m_2}, \nonumber\\
H^{T5}_{\pm \frac{3}{2}\pm1} &=  -f_g^{T5}(q^2)\sqrt{s_+}.
\end{align}

\subsection{Cascade decay \texorpdfstring{$\Omega\rightarrow \Lambda K$}{Omega->Lambda K} decay amplitudes}
The parity-violating weak decay \(\Omega\to\Lambda K\) is governed by the \(\Delta s=1\) effective Hamiltonian
\begin{align}
H_{\Delta S=1}^{\text{eff}} = \frac{4G_F}{\sqrt{2}} V_{ud}^* V_{us} \left[ \bar{d} \gamma_\mu P_L u \right] \left[ \bar{u} \gamma^\mu P_L s \right].
\end{align}
The corresponding matrix elements are parametrized in terms of two partial-wave amplitudes \(A\) and \(B\) as~\cite{Xie:2017xwx,Huang:2021ots}
\begin{align}\label{eq:m2}
H^\prime(s_2,s_3) = \frac{g_\Lambda}{m_4} \bar{u}_{\Lambda} (p_3, s_3) (A - B \gamma_5) u_{\Omega}^{\alpha} (p_2, s_2) p_{4\alpha},
\end{align}
where \(g_\Lambda\) denotes the coupling constant of the hadronic vertex \(\Omega\Lambda K\). This nonperturbative parameter is usually determined from the experimental partial decay width of the relevant process and can be absorbed into the spin-averaged decay width to avoid the uncertainties and model dependence of nonperturbative methods. The  partial-wave amplitudes \(A\) and \(B\) can be extracted from the decay width and polarization measurements of the \(\Omega\to\Lambda K\) decay. It is convenient to introduce the asymmetry parameter
\begin{equation}
\alpha_\Omega = \frac{2 \Re[ s^* r ]}{|s|^2 + |r|^2},
\end{equation}
with \(s = A\) and \(r = B \frac{P_3}{E_3 + m_3}\) and \((s \pm r)^2 = (|s|^2 + |r|^2)(1 \pm \alpha_\Omega)\).
Its value is taken from the PDG average: \(\alpha_\Omega=0.0154\pm 0.0020\).

We compute the amplitude in Eq.~(\ref{eq:m2}) in the rest frame of the \(\Omega\), with the \(z\)-axis pointing along the direction of the \(\Lambda\) momentum. Substituting the appropriate spinors from appendix~\ref{sec:spinor} into Eq.~(\ref{eq:m2}), we obtain
\begin{align}
H^\prime(\pm\frac{3}{2}, \pm\frac{1}{2}) & = -\exp\left(\pm i\frac{\phi}{2}\right)N_\Lambda P_3(r\pm s)\cos \frac{\theta_\Lambda}{2}\sin \theta_\Lambda,  \nonumber\\
H^\prime(\pm\frac{3}{2}, \mp\frac{1}{2}) & = \exp\left(\pm i\frac{\phi}{2}\right)N_\Lambda P_3(s\mp r)\sin \frac{\theta_\Lambda}{2}\sin \theta_\Lambda,  \nonumber\\
H^\prime(\pm\frac{1}{2}, \pm\frac{1}{2}) & = \pm \frac{1}{\sqrt{3}}N_\Lambda P_3(r\pm s)\cos \frac{\theta_\Lambda}{2}
\nonumber\\&\left[ \exp\left(\pm i\frac{3\phi}{2}\right) (\cos \theta_\Lambda -1)+\exp\left(\mp i\frac{\phi}{2}\right) 2\cos \theta_\Lambda\right],  \nonumber\\
H^\prime(\pm\frac{1}{2}, \mp\frac{1}{2}) & =  \frac{1}{\sqrt{3}}N_\Lambda P_3(r\mp s)\sin \frac{\theta_\Lambda}{2}
\nonumber\\&\left[ \exp\left(\pm i\frac{3\phi}{2}\right) (1+\cos \theta_\Lambda)+\exp\left(\mp i\frac{\phi}{2}\right) 2\cos \theta_\Lambda\right],
\end{align}
with \(N_\Lambda = g_\Lambda \sqrt{(E_3 + m_3)m_2 / m_4}\)~\cite{Huang:2021ots}.

The total decay width for the secondary decay \(\Omega\to\Lambda K\) is given by
\begin{align}
\Gamma(\Omega\to\Lambda K)&=\int d\Phi_2(p_2,p_3,p_4)\frac{1}{2m_2} \frac{1}{4} \sum_{s_2,s_3} |H^\prime(s_2, s_3)|^2  \nonumber\\
&=\frac{N_\Lambda^2P_3^2\sqrt{\lambda(m_2^2,m_3^2,m_4^2)}}{24m_2^3\pi}(|r|^2+|s|^2).
\end{align}

\subsection{Leptonic helicity amplitudes}

Similarly, we define the leptonic helicity amplitudes as
\begin{align}
L^{V(A)}(s_{\ell^+}, s_{\ell^-}, s_V) &= \epsilon_\mu(s_V)\langle \ell^+(q_2,s_{\ell^+}) \ell^- (q_1,s_{\ell^-})|\bar \ell \gamma^{\mu}(\gamma_5)\ell | 0 \rangle\nonumber\\
&=\epsilon_\mu(s_V)\bar u_{\ell^-} (q_1,s_{\ell^-} )  \gamma^{\mu}(\gamma_5) v_{\ell^+} (q_2,s_{\ell^+}).
\end{align}
Using the kinematics and conventions presented in Sec.~\ref{sec:kin} and the
leptonic spinors in the dilepton rest frame given in Appendix~\ref{sec:spinor},
the leptonic helicity amplitudes for different combinations of
\(s_{\ell^+}\) and \(s_{\ell^-}\) are obtained as
\begin{align}
L^V(\pm\frac{1}{2}, \pm\frac{1}{2}, t) &= 0, \quad L^A(\pm\frac{1}{2}, \pm\frac{1}{2}, t) = -2m_\ell, \nonumber\\
L^V(\pm\frac{1}{2}, \pm\frac{1}{2}, 0) &=\pm 2m_\ell \cos \theta_\ell, \quad L^A(\pm\frac{1}{2}, \pm\frac{1}{2}, 0) =0, \nonumber\\
L^V(\pm\frac{1}{2}, \mp\frac{1}{2}, 0)&=-\sqrt{q^2} \sin\theta_\ell, \quad  L^A(\pm\frac{1}{2}, \mp\frac{1}{2}, 0)=\mp\sqrt{q^2}\beta_\ell \sin\theta_\ell, \nonumber\\
L^V(\pm\frac{1}{2}, \pm\frac{1}{2}, +)&=\pm\sqrt{2}m_\ell \sin\theta_\ell, \quad L^A(\pm\frac{1}{2}, \pm\frac{1}{2}, +)=0, \nonumber\\
L^V(\pm\frac{1}{2}, \pm\frac{1}{2}, -)&=\mp\sqrt{2}m_\ell \sin\theta_\ell, \quad L^A(\pm\frac{1}{2}, \pm\frac{1}{2}, -)=0, \nonumber\\
L^{V}(\pm\frac{1}{2}, \mp\frac{1}{2}, \pm)&=\mp\sqrt{2q^2} \sin^2\frac{\theta_\ell}{2}, \quad
L^{A}(\pm\frac{1}{2}, \mp\frac{1}{2}, \pm)=-\sqrt{2q^2}\beta_\ell \sin^2\frac{\theta_\ell}{2}, \nonumber\\
L^{V}(\mp\frac{1}{2}, \pm\frac{1}{2}, \pm)&=\pm\sqrt{2q^2} \cos^2\frac{\theta_\ell}{2}, \quad
L^{V}(\mp\frac{1}{2}, \pm\frac{1}{2}, \pm)=-\sqrt{2q^2}\beta_\ell \cos^2\frac{\theta_\ell}{2}.
\end{align}
The vanishing amplitude \(L^V(\pm\tfrac{1}{2}, \pm\tfrac{1}{2}, t)=0\) implies
that the timelike component of the gauge boson can couple only to the
axial-vector current, and therefore cannot have separate left- and right-handed parts.

\section{Four fold angular distribution and physical observables}
We compute the distribution using the helicity formalism for unpolarized $\Omega_b$ baryons and keeping finite lepton masses, $m_\ell\neq 0$.
The results of the previous sections yield the following four-fold angular distribution for $\Omega_b\rightarrow \Omega (\rightarrow\Lambda K )\ell^+\ell^-$ decay
\begin{align}\label{eq:effs}
\frac{d^4\Gamma}{dq^2\,d\cos\theta_\Lambda\,d\cos\theta_\ell\,d\phi}
&= \int d\Phi_4(p_1;p_3,p_4,q_1,q_2)\,
\frac{1}{2m_1}\,\frac{1}{2}
\sum_{s_1,s_2,s_3,s_V,s_{\ell^+},s_{\ell^-}}
|\mathcal{M}(s_1,s_2,s_3,s_V,s_{\ell^+},s_{\ell^-})|^2
\nonumber\\[1ex]
&=\frac{3|N|^2\beta_\ell
\sqrt{\lambda(m_1^2,m_2^2,q^2)}\,\mathcal{B}_\Omega}
{8192 m_1^3\pi^4}
\Bigl[
a^A_+|\mathcal M^A_{\frac{1}{2}t}|^2
+a^A_-|\mathcal M^A_{-\frac{1}{2}t}|^2
\nonumber\\[0.5ex]
&\qquad
+b^A_+|\mathcal M^A_{\frac{1}{2}0}|^2
+b^A_-|\mathcal M^A_{-\frac{1}{2}0}|^2
+c^A_+|\mathcal M^A_{\frac{1}{2}1}|^2
+c^A_-|\mathcal M^A_{-\frac{1}{2}-1}|^2
\nonumber\\[0.5ex]
&\qquad
+d^A_+|\mathcal M^A_{\frac{3}{2}1}|^2
+d^A_-|\mathcal M^A_{-\frac{3}{2}-1}|^2
+b^V_+|\mathcal M^V_{\frac{1}{2}0}|^2
+b^V_-|\mathcal M^V_{-\frac{1}{2}0}|^2
\nonumber\\[0.5ex]
&\qquad
+c^V_+|\mathcal M^V_{\frac{1}{2}1}|^2
+c^V_-|\mathcal M^V_{-\frac{1}{2}-1}|^2
+d^V_+|\mathcal M^V_{\frac{3}{2}1}|^2
+d^V_-|\mathcal M^V_{-\frac{3}{2}-1}|^2
\nonumber\\[0.5ex]
&\qquad
+e_+\Re\bigl[\mathcal{M}^V_{-\frac{1}{2}-1}\mathcal{M}^{V*}_{\frac{1}{2}0}
+\mathcal{M}^A_{-\frac{1}{2}-1}\mathcal{M}^{A*}_{\frac{1}{2}0}\bigr]
\nonumber\\[0.5ex]
&\qquad
+e_-\Re\bigl[\mathcal{M}^V_{\frac{1}{2}1}\mathcal{M}^{V*}_{-\frac{1}{2}0}
+\mathcal{M}^A_{\frac{1}{2}1}\mathcal{M}^{A*}_{-\frac{1}{2}0}\bigr]
\nonumber\\[0.5ex]
&\qquad
+f_+\Re\bigl[\mathcal{M}^V_{\frac{3}{2}1}\mathcal{M}^{V*}_{\frac{1}{2}0}
+\mathcal{M}^A_{\frac{3}{2}1}\mathcal{M}^{A*}_{\frac{1}{2}0}\bigr]
\nonumber\\[0.5ex]
&\qquad
+f_-\Re\bigl[\mathcal{M}^V_{-\frac{3}{2}-1}\mathcal{M}^{V*}_{-\frac{1}{2}0}
+\mathcal{M}^A_{-\frac{3}{2}-1}\mathcal{M}^{A*}_{-\frac{1}{2}0}\bigr]
\nonumber\\[0.5ex]
&\qquad
+g_+\Re\bigl[\mathcal{M}^V_{-\frac{3}{2}-1}\mathcal{M}^{V*}_{\frac{1}{2}1}
+\mathcal{M}^A_{-\frac{3}{2}-1}\mathcal{M}^{A*}_{\frac{1}{2}1}\bigr]
\nonumber\\[0.5ex]
&\qquad
+g_-\Re\bigl[\mathcal{M}^V_{\frac{3}{2}1}\mathcal{M}^{V*}_{-\frac{1}{2}-1}
+\mathcal{M}^A_{\frac{3}{2}1}\mathcal{M}^{A*}_{-\frac{1}{2}-1}\bigr]
\nonumber\\[0.5ex]
&\qquad
+h_+\Re\bigl[\mathcal{M}^V_{\frac{3}{2}1}\mathcal{M}^{A*}_{\frac{1}{2}0}
+\mathcal{M}^A_{\frac{3}{2}1}\mathcal{M}^{V*}_{\frac{1}{2}0}\bigr]
\nonumber\\[0.5ex]
&\qquad
+h_-\Re\bigl[\mathcal{M}^V_{-\frac{3}{2}-1}\mathcal{M}^{A*}_{-\frac{1}{2}0}
+\mathcal{M}^A_{-\frac{3}{2}-1}\mathcal{M}^{V*}_{-\frac{1}{2}0}\bigr]
\nonumber\\[0.5ex]
&\qquad
+j\Re\bigl[\mathcal{M}^V_{\frac{1}{2}1}\mathcal{M}^{A*}_{-\frac{1}{2}0}
+\mathcal{M}^A_{\frac{1}{2}1}\mathcal{M}^{V*}_{-\frac{1}{2}0}
\nonumber\\[0.5ex]
&\qquad\qquad
+\mathcal{M}^V_{-\frac{1}{2}-1}\mathcal{M}^{A*}_{\frac{1}{2}0}
+\mathcal{M}^A_{-\frac{1}{2}-1}\mathcal{M}^{V*}_{\frac{1}{2}0}\bigr]
\nonumber\\[0.5ex]
&\qquad
+k_+\Re\bigl[\mathcal{M}^A_{\frac{1}{2}1}\mathcal{M}^{V*}_{\frac{1}{2}1}\bigr]
+k_-\Re\bigl[\mathcal{M}^A_{-\frac{1}{2}-1}\mathcal{M}^{V*}_{-\frac{1}{2}-1}\bigr]
\nonumber\\[0.5ex]
&\qquad
+l_+\Re\bigl[\mathcal{M}^A_{\frac{3}{2}1}\mathcal{M}^{V*}_{\frac{3}{2}1}\bigr]
+l_-\Re\bigl[\mathcal{M}^A_{-\frac{3}{2}-1}\mathcal{M}^{V*}_{-\frac{3}{2}-1}\bigr]
\Bigr],
\end{align}
with the normalization constant $N=\frac{G_F\alpha_e}{2\sqrt{2}\pi} V_{tb} V_{ts}^*$ and $\mathcal{B}_\Omega$ being the branching fraction of the secondary decay $\Omega\rightarrow \Lambda K$.
The $q^2$-dependent angular coefficients appearing in Eq.~(\ref{eq:effs}) can be decomposed in terms of a set of trigonometric functions,
\begin{align}
a^A_{\pm}&= \frac{2}{3} m^2_\ell [10+6\cos2\theta_\Lambda\pm 5\alpha_\Omega\cos3\theta_\Lambda\pm\alpha_\Omega\cos\theta_\Lambda(11-16\cos2\phi\sin^2\theta_\Lambda)],\nonumber\\
b^A_{\pm}&=\frac{1}{6}q^2\beta^2_\ell[10+6\cos2\theta_\Lambda\pm 5\alpha_\Omega\cos3\theta_\Lambda\pm\alpha_\Omega\cos\theta_\Lambda(11-16\cos2\phi\sin^2\theta_\Lambda)]\sin^2\theta_\ell,\nonumber\\
c^A_{\pm}&=\frac{1}{24}q^2\beta^2_\ell (3+\cos2\theta_\ell) [10+6\cos2\theta_\Lambda\pm 5\alpha_\Omega\cos3\theta_\Lambda\pm\alpha_\Omega\cos\theta_\Lambda(11-16\cos2\phi\sin^2\theta_\Lambda)],\nonumber\\
d^A_{\pm}&=\frac{1}{2}q^2\beta^2_\ell(1\pm \alpha_\Omega\cos\theta_\Lambda)(3+\cos2\theta_\ell) \sin^2\theta_\Lambda,\nonumber\\
b^V_{\pm}&=\frac{1}{12}q^2(2-\beta^2_\ell-\beta^2_\ell\cos2\theta_\ell)[10+6\cos2\theta_\Lambda\pm 5\alpha_\Omega\cos3\theta_\Lambda\pm\alpha_\Omega\cos\theta_\Lambda(11-16\cos2\phi\sin^2\theta_\Lambda)],\nonumber\\
c^V_{\pm}&=\frac{1}{24}q^2(4-\beta^2_\ell+\beta^2_\ell\cos2\theta_\ell)[10+6\cos2\theta_\Lambda\pm 5\alpha_\Omega\cos3\theta_\Lambda\pm\alpha_\Omega\cos\theta_\Lambda(11-16\cos2\phi\sin^2\theta_\Lambda)],\nonumber\\
d^V_{\pm}&=\frac{1}{2}q^2(1\pm \alpha_\Omega\cos\theta_\Lambda)(4-\beta^2_\ell+\beta^2_\ell\cos2\theta_\ell)\sin^2\theta_\Lambda,\nonumber\\
e_{\pm}&=\pm\frac{1}{3\sqrt{2}}\alpha_\Omega q^2 \beta^2_\ell[9+7\cos2\theta_\Lambda-4\cos2\phi\sin^2\theta_\Lambda]\cos\phi\sin\theta_\Lambda\sin2\theta_\ell,\nonumber\\
f_{\pm}&=\frac{1}{\sqrt{6}} q^2 \beta^2_\ell[4\cos\theta_\Lambda\pm \alpha_\Omega \pm 3\alpha_\Omega\cos2\theta_\Lambda ]\cos\phi\sin\theta_\Lambda\sin2\theta_\ell,\nonumber\\
g_{\pm}&=\frac{2}{\sqrt{3}} q^2 \beta^2_\ell [-\cos2\phi\pm\alpha_\Omega\cos\theta_\Lambda(2+\cos2\phi)]\sin^2\theta_\ell\sin^2\theta_\Lambda,\nonumber\\
h_{\pm}&=\mp\frac{\sqrt{2}}{\sqrt{3}} q^2 \beta^2_\ell [4\cos\theta_\Lambda \pm \alpha_\Omega \pm 3 \alpha_\Omega \cos2\theta_\Lambda]\cos\phi\sin\theta_\Lambda\sin2\theta_\ell,\nonumber\\
j&=\frac{\sqrt{2}}{3}\alpha_\Omega q^2 \beta^2_\ell[9+7\cos2\theta_\Lambda-4\cos2\phi\sin^2\theta_\Lambda]\cos\phi\sin\theta_\Lambda\sin2\theta_\ell,\nonumber\\
k_{\pm}&= \mp \frac{1}{3} q^2\beta^2_\ell [10+6\cos2\theta_\Lambda\pm 5\alpha_\Omega\cos3\theta_\Lambda\pm\alpha_\Omega\cos\theta_\Lambda(11-16\cos2\phi\sin^2\theta_\Lambda)]\cos \theta_\ell,\nonumber\\
l_{\pm}&= \mp 4 q^2\beta^2_\ell (1\pm \alpha_\Omega \cos \theta_\Lambda)\cos \theta_\ell \sin^2\theta_\Lambda.
\end{align}
Here, $\mathcal M^{V,A}_{s_2s_V}$ are linear combinations of hadronic helicity amplitudes with the appropriate Wilson coefficients:
\begin{align}
\mathcal M^V_{s_2s_V}&=C_9(H^V_{s_2s_V}-H^A_{s_2s_V})-\frac{2m_b}{q^2}C_7(H^T_{s_2s_V}+H^{T5}_{s_2s_V}),\nonumber\\
\mathcal M^A_{s_2s_V}&=C_{10}(H^V_{s_2s_V}-H^A_{s_2s_V}).
\end{align}
If \(\theta_\Lambda\) and \(\phi\) are not measured, i.e., after integrating
over these two angles, one obtains the double differential branching fraction
for the three-body decay $\Omega_b\rightarrow \Omega \ell^+\ell^-$:
\begin{align}\label{eq:dcos}
&\frac{d^2\Gamma(\Omega_b\rightarrow \Omega \ell^+\ell^-)}{dq^2\,d\cos\theta_{\ell}}
= \int\frac{d^4\Gamma}{dq^2\,d\cos\theta_\Lambda\,d\cos\theta_\ell\,d\phi}
\,d\cos\theta_\Lambda\,d\phi
\nonumber\\
&\qquad
= \frac{|N|^2\beta_\ell\sqrt{\lambda(m_1^2,m_2^2,q^2)}}{2048 m_1^3\pi^3}
\,q^2
\Bigl[
4\bigl(H_0^V+H_-^V+H_+^V+H_t^A\bigr)
\nonumber\\
&\qquad\qquad
-\bigl(2H_0^V+H_-^V+H_+^V-2H_0^A-3H_-^A-3H_+^A+4H_t^A\bigr)\beta^2_\ell
\nonumber\\
&\qquad\qquad
+8\Re\bigl[
\mathcal{M}^V_{-\frac{3}{2}-1}\mathcal{M}^{A*}_{-\frac{3}{2}-1}
+\mathcal{M}^V_{\frac{3}{2}1}\mathcal{M}^{A*}_{\frac{3}{2}1}
\nonumber\\
&\qquad\qquad\qquad
+\mathcal{M}^V_{-\frac{1}{2}-1}\mathcal{M}^{A*}_{-\frac{1}{2}-1}
+\mathcal{M}^V_{\frac{1}{2}1}\mathcal{M}^{A*}_{\frac{1}{2}1}
\bigr]\beta_\ell\cos\theta_\ell
\nonumber\\
&\qquad\qquad
+\bigl(H_+^A+H_-^A+H_+^V+H_-^V-2H_0^A-2H_0^V\bigr)
\beta^2_\ell\cos 2\theta_\ell
\Bigr],
\end{align}
where the bilinear combinations of the helicity amplitudes
\begin{align}
 H_0^{A,V}&=|\mathcal{M}^{A,V}_{\frac{1}{2}0}|^2+|\mathcal{M}^{A,V}_{-\frac{1}{2}0}|^2, \nonumber\\
 H_t^{A,V}&=|\mathcal{M}^{A,V}_{\frac{1}{2}t}|^2+|\mathcal{M}^{A,V}_{-\frac{1}{2}t}|^2, \nonumber\\
 H_{\pm}^{A,V}&=|\mathcal{M}^{A,V}_{\pm\frac{1}{2}\pm1}|^2+|\mathcal{M}^{A,V}_{\pm\frac{3}{2}\pm1}|^2.
\end{align}
Further integrating over the angular variables $\theta_{\ell}$ yields the $q^2$-differential decay rate,
\begin{align}
\frac{d\Gamma(\Omega_b\rightarrow \Omega \ell^+\ell^-)}{dq^2 }&= \int\frac{d^2\Gamma}{dq^2 d \cos \theta_{\ell} }d\cos \theta_{\ell}=\frac{|N|^2\beta_\ell\sqrt{\lambda(m_1^2,m_2^2,q^2)} }{384 m_1^3\pi^3}
\nonumber\\&[(q^2+2m^2_\ell)(H_0^V+H_+^V+H_-^V)+q^2\beta^2_\ell(H_0^A+H_+^A+H_-^A)+6m_\ell^2H_t^A].
\end{align}
Lepton flavor universality can be probed with the ratios
\begin{align}
\mathcal R_{\mu,\tau}&=  \frac{\int_{q^2_{\text{min}}}^{q^2_{\text{max}}}\frac{d\Gamma}{dq^2 }|_{\ell=\mu,\tau}dq^2}{\int_{q^2_{\text{min}}}^{q^2_{\text{max}}}\frac{d\Gamma}{dq^2 }|_{\ell=e}dq^2},
\end{align}
where $q^2_{\text{min}}$ and $q^2_{\text{max}}$ can be chosen in bins or the full kinematically allowed region,
but necessarily need to be equal for different leptonic final states.

By partially integrating the differential distribution over the angle  various observables can be constructed.
The longitudinal fraction of the dilepton system, normalized to the differential rate, is defined as
\begin{align}\label{eq:FL}
\left( \frac{d\Gamma}{dq^2}\right) F_L&=  \int\frac{d^2\Gamma}{dq^2 d \cos \theta_{\ell} }(2-5\cos^2\theta_\ell)d\cos \theta_{\ell}= \frac{|N|^2\beta_\ell\sqrt{\lambda(m_1^2,m_2^2,q^2)} }{384 m_1^3\pi^3}\nonumber\\&
[q^2(H_0^V+H_0^A)+2m^2_\ell(H_t^A+H_+^V+H_-^V-H_0^V-2H_0^A)],
\end{align}
and the forward-backward asymmetry of the leptonic scattering angle reads,
\begin{align}\label{eq:AFBl}
\left( \frac{d\Gamma}{dq^2}\right)A_{FB}^\ell&= \left[\int_0^1-\int_{-1}^0\right]\frac{d^2\Gamma}{dq^2 d \cos \theta_{\ell} } d\cos \theta_{\ell}=
\frac{|N|^2\beta^2_\ell\sqrt{\lambda(m_1^2,m_2^2,q^2)} }{256m_1^3\pi^3}q^2 \nonumber\\&
\Re[\mathcal{M}^V_{-\frac{3}{2}-1}\mathcal{M}^{A*}_{-\frac{3}{2}-1}-\mathcal{M}^V_{\frac{3}{2}1}\mathcal{M}^{A*}_{\frac{3}{2}1}
     +\mathcal{M}^V_{-\frac{1}{2}-1}\mathcal{M}^{A*}_{-\frac{1}{2}-1}-\mathcal{M}^V_{\frac{1}{2}1}\mathcal{M}^{A*}_{\frac{1}{2}1}].
\end{align}

From the double differential distribution for the hadronic side, 
   one can obtain the hadronic 
forward-backward asymmetry,  $A_{FB}^\Lambda$,
\begin{align}
\left( \frac{d\Gamma}{dq^2}\right)A_{FB}^\Lambda
&= \left[\int_0^1-\int_{-1}^0\right]
\frac{d^2\Gamma}{dq^2 d \cos \theta_{\Lambda} }\, d\cos \theta_{\Lambda}
= \frac{3|N|^2\beta_\ell\sqrt{\lambda(m_1^2,m_2^2,q^2)}}{3072 m_1^3\pi^3}\,
\alpha_\Omega \nonumber\\[1ex]
&\quad \times \Bigl[
q^2\beta^2_\ell \Bigl(|\mathcal M^A_{\frac{1}{2}0}|^2
+|\mathcal M^A_{\frac{3}{2}1}|^2
+|\mathcal M^A_{\frac{1}{2}1}|^2 \nonumber\\
&\qquad\qquad
-|\mathcal M^A_{-\frac{1}{2}0}|^2
-|\mathcal M^A_{-\frac{3}{2}-1}|^2
-|\mathcal M^A_{-\frac{1}{2}-1}|^2\Bigr) \nonumber\\[1ex]
&\quad +(q^2+2m^2_\ell)\Bigl(
|\mathcal M^V_{\frac{1}{2}0}|^2
+|\mathcal M^V_{\frac{3}{2}1}|^2
+|\mathcal M^V_{\frac{1}{2}1}|^2 \nonumber\\
&\qquad\qquad
-|\mathcal M^V_{-\frac{1}{2}0}|^2
-|\mathcal M^V_{-\frac{3}{2}-1}|^2
-|\mathcal M^V_{-\frac{1}{2}-1}|^2\Bigr) \nonumber\\[1ex]
&\quad +6 m^2_\ell
\Bigl(|\mathcal M^A_{\frac{1}{2}t}|^2
-|\mathcal M^A_{-\frac{1}{2}t}|^2\Bigr) \nonumber\\[1ex]
&\quad +\frac{2}{\sqrt{3}}q^2\beta^2_\ell
\Re\Bigl[
\mathcal{M}^V_{-\frac{3}{2}-1}\mathcal{M}^{V*}_{\frac{1}{2}1}
+\mathcal{M}^A_{-\frac{3}{2}-1}\mathcal{M}^{A*}_{\frac{1}{2}1} \nonumber\\
&\qquad\qquad
-\mathcal{M}^V_{\frac{3}{2}1}\mathcal{M}^{V*}_{-\frac{1}{2}-1}
-\mathcal{M}^A_{\frac{3}{2}1}\mathcal{M}^{A*}_{-\frac{1}{2}-1}
\Bigr]\Bigr].
\end{align}
Finally, a combined forward-backward asymmetry is obtained by integrating over both angular variables,
\begin{align}\label{eq:AFBhl}
\left( \frac{d\Gamma}{dq^2}\right)A_{FB}^{\Lambda\ell}
&= \left[\int_0^1-\int_{-1}^0\right]
   \left[\int_0^1-\int_{-1}^0\right]
   \frac{d^3\Gamma}{dq^2\,d\cos\theta_{\Lambda}\,d\cos\theta_{\ell}}
   \,d\cos\theta_{\Lambda}\,d\cos\theta_{\ell} \notag\\
&= -\frac{3|N|^2\beta^2_\ell
   \sqrt{\lambda(m_1^2,m_2^2,q^2)}}{2048 m_1^3\pi^3}
   \alpha_\Omega q^2 \notag\\
&\quad \times \Re\Bigl[
   \mathcal{M}^V_{-\frac{3}{2}-1}\mathcal{M}^{A*}_{-\frac{3}{2}-1}
   +\mathcal{M}^V_{\frac{3}{2}1}\mathcal{M}^{A*}_{\frac{3}{2}1} \notag\\
&\qquad\qquad
   +\mathcal{M}^V_{-\frac{1}{2}-1}\mathcal{M}^{A*}_{-\frac{1}{2}-1}
   +\mathcal{M}^V_{\frac{1}{2}1}\mathcal{M}^{A*}_{\frac{1}{2}1}
   \Bigr].
\end{align}

\section{Phenomenological applications} \label{sec:app}
In this section, we calculate the \(\Omega_b\to\Omega\) transition form factors within the PQCD factorization. In this framework, the hadronic matrix elements are factorized into perturbatively calculable hard-scattering kernels and nonperturbative light-cone distribution amplitudes
(LCDAs) of the participating baryons. This allows us to systematically evaluate the vector, axial-vector, tensor, and pseudotensor form factors, which serve as
the essential inputs for the helicity amplitudes
\(H^{V,A,T,T5}_{s_2s_V}\) defined in the previous section. Using these
form factors, we then perform phenomenological studies of the decay
\(\Omega_b\to \Omega \ell^+\ell^-\), including predictions for a variety of differential and
integrated observables.

 For the purposes of the PQCD analysis, it is convenient to parametrize the matrix element of $\Omega_b\rightarrow\Omega$ transition by the following set of invariant form factors:
\begin{align}\label{eq:FGFG}
\langle \Omega | \bar{s} \gamma^\mu b | \Omega_b \rangle
&= \bar{u}_2^\alpha
\Bigl[ \frac{p_{1\alpha}}{m_1}
\Bigl( \gamma_\mu F_1 + \frac{p_{1\mu}}{m_1} F_2
+ \frac{p_{2\mu}}{m_2} F_3 \Bigr)
+ F_4 g_{\mu\alpha} \Bigr]
\gamma_5 u_1 \nonumber\\[1ex]
\langle \Omega | \bar{s} \gamma^\mu\gamma_5 b | \Omega_b \rangle
&= \bar{u}_2^\alpha
\Bigl[ \frac{p_{1\alpha}}{m_1}
\Bigl( \gamma_\mu G_1 + \frac{p_{1\mu}}{m_1} G_2
+ \frac{p_{2\mu}}{m_2} G_3 \Bigr)
+ G_4 s_- g_{\mu\alpha} \Bigr]
u_1, \nonumber\\[1ex]
\langle \Omega| \bar{s} i \sigma^{\mu\nu}q_\nu b | \Omega_b \rangle
&= \bar{u}_2^\alpha
\Bigl[ \frac{p_{1\alpha}}{m_1}
\Bigl( \gamma_\mu F_1^T + \frac{p_{1\mu}}{m_1} F_2^T
+ \frac{p_{2\mu}}{m_2} F_3^T \Bigr)
+ F_4^T g_{\mu\alpha} \Bigr]
\gamma_5 u_1 \nonumber\\[1ex]
\langle \Omega| \bar{s} i \sigma^{\mu\nu}q_\nu\gamma_5 b | \Omega_b\rangle
&= \bar{u}_2^\alpha
\Bigl[ \frac{p_{1\alpha}}{m_1}
\Bigl( \gamma_\mu G_1^T + \frac{p_{1\mu}}{m_1} G_2^T
+ \frac{p_{2\mu}}{m_2} G_3^T \Bigr)
+ G_4^T s_- g_{\mu\alpha} \Bigr]
u_1,
\end{align}
where the momentum and spin variables are suppressed in the formulas for brevity.
Note that for the tensor and pseudotensor currents, one form factor in each case is not independent and can be eliminated by using the equations of motion~\cite{Rui:2025ajk};
consequently, there are in fact 14 independent form factors in total, matching
the number of independent form factors in the helicity basis.
The two bases are related by the following conversion formulas,
\begin{align}\label{eq:re1}
f_0^V&=\frac{F_1}{m_1}-\frac{s_-}{2m_1(m_1-m_2)}\left(\frac{F_2}{m_1}+\frac{F_3}{m_2}\right)-\frac{F_4(m_1^2-m_2^2-q^2)}{(m_1-m_2)s_+},\nonumber\\
f_t^V&=\frac{F_1}{m_1}-\frac{1}{2m_1(m_1+m_2)}\left(F_2\frac{m_1^2-m_2^2+q^2}{m_1}+F_3\frac{m_1^2-m_2^2-q^2}{m_2}\right)-\frac{F_4}{m_1+m_2},\nonumber\\
f_\bot^V&=\frac{F_1}{m_1}-\frac{F_4m_2}{s_+},\nonumber\\ f_g^V&=-F_4,
\end{align}
\begin{align}\label{eq:re2}
f_0^A&=\frac{G_1}{m_1}+\frac{s_+}{2m_1(m_1+m_2)}\left(\frac{G_2}{m_1}+\frac{G_3}{m_2}\right)+\frac{G_4(m_1^2-m_2^2-q^2)}{(m_1+m_2)},\nonumber\\
f_t^A&=\frac{G_1}{m_1}+\frac{1}{2m_1(m_1-m_2)}\left(G_2\frac{m_1^2-m_2^2+q^2}{M}+G_3\frac{m_1^2-m_2^2-q^2}{m_2}\right)+\frac{G_4}{m_1-m_2},\nonumber\\
f_\bot^A&=\frac{G_1}{m_1}-G_4m_2,\nonumber\\ f_g^A&=G_4 s_-,
\end{align}
\begin{align}\label{eq:re3}
f_\bot^T&=\frac{F^T_1}{m_1(m_1-m_2)}-\frac{F^T_4m_2}{(m_1-m_2)s_+}, \nonumber\\
f_0^T&=\frac{1}{m_1^2-m_2^2-q^2}\left( \frac{2m_2}{m_1}F_1^T +  \frac{s_-}{m_1^2}F_2^T - \frac{4m_2^2}{s_+}F_4^T \right),\nonumber\\
f_g^T&=-F^T_4,
\end{align}
\begin{align}\label{eq:re4}
f_\bot^{T5}&=-\frac{G^T_1}{m_1(m_1+m_2)}+\frac{G^T_4m_2}{(m_1+m_2)}, \nonumber\\
f_0^{T5}&=\frac{1}{m_1^2-m_2^2-q^2}\left( \frac{2m_2}{m_1}G_1^T +  \frac{s_+}{m_1^2}G_2^T -4m_2^2 G_4^T \right),\nonumber\\
f_g^{T5}&=-G^T_4 s_-.
\end{align}

\begin{figure}[htbp]
	\begin{center}
        \includegraphics[width=15cm]{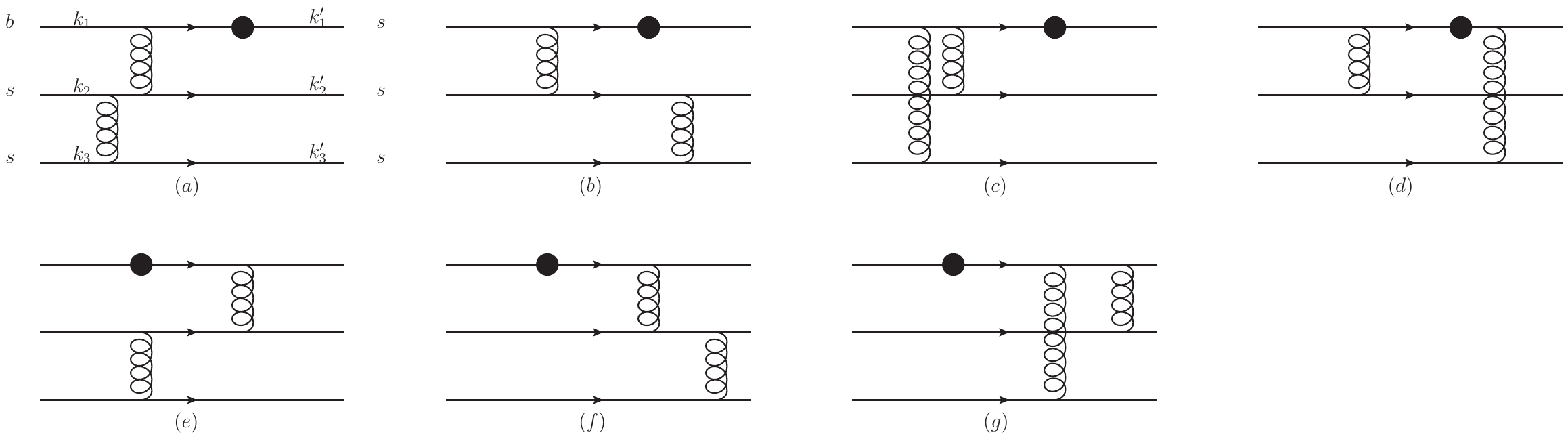}
     \vspace{0.5cm}
     \caption{
Lowest-order diagrams for the $\Omega_b\to \Omega$ transition in PQCD.
The labels from (a)-(g) represent seven independent gluon connections between the incoming and outgoing quarks.
The symbol $\bullet$ denotes the electroweak vertex, from which the lepton pair emerges.}
		\label{fig:C}
	\end{center}
\end{figure}

The factorization formulas of the form factors in Eq.~(\ref{eq:FGFG}) can be written within the PQCD framework as
\begin{eqnarray}\label{eq:FG}
\mathcal F_j =\frac{8f_{\Omega_b}  \pi^2 G_F}{81\sqrt{2}}\sum_\xi
\int\mathcal{D}x\mathcal{D}b
\alpha_s^2(t_\xi)e^{-S_{\Omega}-S_{\Omega_b}}\Omega_\xi(b_i,b^\prime_i) H^{\mathcal F_j}_\xi(x_i,x^\prime_i),
\end{eqnarray}
with the pole residue $f_{\Omega_b}=0.123\pm0.020$ GeV$^3$~\cite{Shi:2019hbf}.
Here, $x_i^{(\prime)}$ ($i=1,2,3$) denote the longitudinal momentum fractions carried by the valence quarks inside the initial (final) baryon, while $b_i^{(\prime)}$ are the conjugate variables to the corresponding transverse momenta $k_{iT}^{(\prime)}$ in impact-parameter space.
 The summation runs over all contributing Feynman diagrams, labeled by $\xi$, as shown in Fig.~\ref{fig:C}.
 The hard scales $t_\xi$  are chosen as the maxima of the virtualities of the internal particles involved in the hard amplitudes and of the factorization scales~\cite{Lu:2009cm}:
\begin{equation}\label{eq:ttt}
t_\xi=\max\left(\sqrt{|t_A|},\sqrt{|t_B|},\sqrt{|t_C|},\sqrt{|t_D|},w,w',1/b_q\right).
\end{equation}
Here \(t_A\) and \(t_B\) are associated with the two virtual quarks, whereas \(t_C\) and \(t_D\) are associated with the two hard gluons. The corresponding expressions for each diagram, together with the functions \(\Omega_\xi(b_i,b'_i)\) and \(H^{\mathcal F}_\xi(x_i,x^\prime_i)\), are collected in Appendix~\ref{sec:PQCD}.
The infrared cutoff, denoted by \(w\) (or \(w'\)), is chosen as the smallest inverse of the typical transverse distances among the three valence quarks in the baryon~\cite{Shih:1998pb}. 
 The integration measures are given by;
\begin{eqnarray}
\mathcal{D}x&=&dx_1dx_2dx_3\delta(1-x_1-x_2-x_3)dx^\prime_1dx^\prime_2dx^\prime_3\delta(1-x^\prime_1-x^\prime_2-x^\prime_3),\nonumber\\
\mathcal{D}b&=& d^2\textbf{b}_2d^2\textbf{b}_3d^2\textbf{b}^\prime_2d^2\textbf{b}^\prime_3.
\end{eqnarray}
The Sudakov exponents associated with the initial and final states in Eq.~(\ref{eq:FG}) are written as
\begin{align*}
S_{\Omega_b} &= \sum_{l=2}^{3} s\left(\frac{m_1}{\sqrt{2}}x_l, w\right) + \frac{8}{3} \int_{w}^{t} d\bar{\mu} \frac{\gamma(\alpha_s(\bar{\mu}))}{\bar{\mu}}, \\
S_{\Omega} &= \sum_{l=1}^{3} s\left(\frac{m_1}{\sqrt{2}}x_l^\prime, w^\prime\right) + 3 \int_{w'}^{t} d\bar{\mu} \frac{\gamma(\alpha_s(\bar{\mu}))}{\bar{\mu}},
\end{align*}
with the quark anomalous dimension $\gamma(\alpha_s(\bar{\mu}))=-\alpha_s(\bar{\mu})/\pi$.
The function $s(Q, b)$ is expressed as
\begin{equation*}
s(Q, b) = \frac{A^{(1)}}{2\beta_1} \hat{q} \ln\left(\frac{\hat{q}}{\hat{b}}\right) - \frac{A^{(1)}}{2\beta_1} (\hat{q} - \hat{b}) + \frac{A^{(2)}}{4\beta_1^2} \hat{q} \ln\left(\frac{\hat{q}}{\hat{b}} - 1\right) - \left[ \frac{A^{(2)}}{4\beta_1^2} - \frac{A^{(1)}}{4\beta_1} \ln\left(\frac{e^{2\gamma_E - 1}}{2}\right) \right] \ln\left(\frac{\hat{q}}{\hat{b}}\right),
\end{equation*}
where
\begin{equation*}
\hat{q} = \ln \frac{Q}{\sqrt{2}\Lambda_{\text{QCD}}} , \qquad \hat{b} = \ln \frac{1}{b\Lambda_{\text{QCD}}} , \qquad \beta_1 = \frac{33 - 2n_f}{12} , \qquad \beta_2 = \frac{153 - 19n_f}{24} ,
\end{equation*}
\begin{equation*}
A^{(1)} = \frac{4}{3} , \qquad A^{(2)} = \frac{67}{9} - \frac{\pi^2}{3} - \frac{10}{27}n_f + \frac{8}{3}\beta_1 \ln\left(\frac{1}{2}e^{\gamma_E}\right),
\end{equation*}
with $n_f$ being the number of the quark flavor, and $\gamma_E$ the Eular constant. 
The numerical results for these form factors in the PQCD formalism will be presented in the following section.

\section{Numerical analysis}\label{sec:results}

\begin{table}[htbp]
\centering
\caption{The parametrization of the vector,  axial-vector, tensor, and pseudotensor  form factors of the \(\Omega_b \to \Omega\) transition for PQCD.}
\label{tab:FFs}
\renewcommand{\arraystretch}{1.2}
\begin{tabular}{l c c c c}
\hline
& \(F_1(q^2)\) & \(F_2(q^2)\) & \(F_3(q^2)\) & \(F_4(q^2)\) \\
\hline
\(q^2=0\)                & $0.123\pm0.032$ & $-0.199^{+0.055}_{-0.045}$ & $0.268^{+0.072}_{-0.068}$          & $-0.006\pm 0.002$          \\
\(q^2=q^2_{\text{max}}\) & $1.778^{+0.466}_{-0.414}$ & $-7.931^{+2.280}_{-1.821}$ & $10.338^{+2.597}_{-2.523}$ & $-0.071\pm0.022$ \\
\(a_0\)                 & $0.293(2)$                & $-0.911(11)$                & $1.215(16)$                & $-0.013(0)$                \\
\(a_1\)                 & $-5.428(158)$                & $27.854(857)$                & $-36.217\pm 1.212$               & $0.202(8)$               \\
\(a_2\)                 & $39.071\pm 2.702$                & $-271.116\pm 14.650$                & $343.386\pm 20.730$               & $-1.342(140)$               \\
\hline
& \(G_1(q^2)\) & \(G_2(q^2)\) & \(G_3(q^2)\) & \(G_4(q^2)\) \\
\hline
\(q^2=0\)              & $0.199^{+0.050}_{-0.053}$ & $-0.060^{+0.015}_{-0.016}$ & $-0.136\pm 0.035$          & $-0.000\pm 0.000$          \\
\(q^2=q^2_{\text{max}}\) & $3.827^{+1.036}_{-1.081}$ & $-1.074^{+0.294}_{-0.269}$ & $-3.220^{+0.789}_{-0.934}$ & $-0.003\pm 0.001$ \\
\(a_0\)                 & $0.644(6)$                & $-0.189(2)$                & $-0.515(4)$                & $0.000(0)$                \\
\(a_1\)                 & $-15.854(479)$                & $4.402(156)$                & $13.669(340)$               & $0.012(1)$               \\
\(a_2\)                 & $136.905\pm 8.153$                & $-35.886\pm 2.655$                & $-120.206\pm 5.794$               & $-0.105(9)$               \\
\hline
& \(F_1^T(q^2)\) & \(F_2^T(q^2)\) & \(F_3^T(q^2)\) & \(F_4^T(q^2)\) \\
\hline
\(q^2=0\)             & $-1.365^{+0.334}_{-0.366}$ & $4.072^{+1.076}_{-1.039}$ & $-1.993^{+0.526}_{-0.541}$          & $-0.397^{+0.096}_{-0.098}$          \\
\(q^2=q^2_{\text{max}}\) & $-18.435^{+4.424}_{-4.606}$ & $116.849^{+32.444}_{-27.392}$ & $-89.809^{+25.501}_{-22.852}$ & $-1.935^{+0.484}_{-0.540}$ \\
\(a_0\)                 & $-3.314(24)$                & $14.942(165)$                & $-10.234(158)$                & $-0.515(3)$                \\
\(a_1\)                 & $55.319\pm 1.866$                & $-398.469\pm 12.660$                & $318.136\pm 12.190$               & $3.160(193)$               \\
\(a_2\)                 & $-383.344\pm 31.920$                & $3579.83\pm 216.600$                & $-3049.270\pm 208.500$               & $-14.493\pm 3.296$               \\
\hline
& \(G_1^T(q^2)\) & \(G_2^T(q^2)\) & \(G_3^T(q^2)\) & \(G_4^T(q^2)\) \\
\hline
\(q^2=0\)                & $2.199^{+0.577}_{-0.599}$ & $0.542^{+0.141}_{-0.139}$ & $-0.976^{+0.244}_{-0.289}$          & $-0.012\pm 0.003$          \\
\(q^2=q^2_{\text{max}}\) & $38.815^{+11.210}_{-9.419}$ & $2.509^{+0.848}_{-0.693}$ & $-27.287^{+6.545}_{-8.916}$ & $-0.121^{+0.028}_{-0.030}$ \\
\(a_0\)                 & $6.788(58)$                & $0.810(9)$                & $-4.253(66)$                & $-0.026(0)$                \\
\(a_1\)                 & $-158.993\pm 4.449$                & $-6.091(675)$                & $117.689\pm 5.014$               & $0.442(7)$               \\
\(a_2\)                 & $1317.590\pm 75.730$                & $10.467\pm 11.480$                & $-1028.380\pm 85.340$               & $-3.179(125)$               \\
\hline
\end{tabular}
\end{table}
 
In this section, we discuss the applications of the above angular distributions to the FCNC semileptonic \(\Omega_b \to \Omega \ell^+\ell^-\) decays in the SM. To this end we begin by performing a numerical analysis of the form factors that describe the \(\Omega_b \to \Omega\) transition within the PQCD formalism. Using these form factors, we then estimate the decay branching fractions and various angular observables. Note that the PQCD approach is applicable to the form factors in the low-\(q^2\) region. To describe their behavior over the entire kinematically allowed range, we employ a \(z\)-expansion parametrization to extrapolate the low-\(q^2\) results to high \(q^2\). 
Following Ref.~\cite{Li:2022nim}, we parametrize the form factors in Eq.~(\ref{eq:FGFG}) via a \(z\)-expansion as
\begin{eqnarray}
\mathcal{F}(q^2)&=& \frac{a_0+a_1z(q^2)+a_2z^2(q^2)}{1-q^2/M^2_{\text{pole}}},
\end{eqnarray}
where the variable \(z(q^2)\) is defined as
\begin{eqnarray}
z(q^2)&=&\frac{\sqrt{t^2_+-q^2}-\sqrt{t^2_+-t^2_0}}{\sqrt{t^2_+-q^2}+\sqrt{t^2_+-t^2_0}},
\end{eqnarray}
with \(t^2_0=t^2_+(1-\sqrt{1-\frac{t^2_-}{t^2_+}})\) and \(t_{\pm}=m_B\pm m_K\). Here, \(t_0^2\) is set equal to the threshold of two-particle states \(BK\) for the \(b\to s\) transition. 
For the pole masses, we adopt $5.415~\text{GeV}$ for the vector and tensor form factors, and $5.828~\text{GeV}$ for the axial-vector and pseudotensor form factors.

The form factors are evaluated at ten \(q^2\) points in the low-\(q^2\) region, \(q^2 \in [0,8]\) GeV$^2$, where the PQCD approach is reliable.
The masses of the involved baryons are taken from~\cite{ParticleDataGroup:2026mpi}: $m_{\Omega_b} = 6.045$ GeV  $m_{\Omega} = 1.672$ GeV, and $m_\tau=1.777$ GeV.    For the mass of the $b$-quark, we adopt the $\overline{\text{MS}}$ scheme value $m_b(\bar{m}_b)=4.18$ GeV~\cite{ParticleDataGroup:2026mpi}.
 The lifetimes of the $\Omega_b$ baryons are taken as $\tau_{\Omega_b^-}=1.64$ ps~\cite{ParticleDataGroup:2026mpi}. The CKM matrix elements entering the effective Hamiltonian are taken from the PDG: $|V_{tb}|=0.999$, $|V_{ts}|=0.041$~\cite{ParticleDataGroup:2026mpi}.

The fitted values of the parameters $a_{0,1,2}$, together with the values of the form factors at $q^2=0$ and at zero recoil $q^2=q^2_{\text{max}}=(m_1-m_2)^2$, are given in Table~\ref{tab:FFs}.  For the \(z\)-series parameters $a_{0,1,2}$, the uncertainties quoted in parentheses correspond to the standard error from the fitting procedure. The quoted uncertainties for the form factors arise from the combined effect of the non-perturbative parameter \(A=0.5\pm0.2\) in the \(\Omega_b\) LCDAs, the \(\Omega\)-baryon decay constants given in Eq.~(\ref{eq:ddd}), and the variation of the hard scale \(t\) in Eq.~(\ref{eq:ttt}) from \(0.8t\) to \(1.2t\). The above error estimate does not account for the uncertainties associated with the \(\Omega\)-baryon LCDAs, which cannot yet be quantified owing to the currently limited theoretical understanding of these distributions. In particular, higher-twist contributions may be important, motivating further study once these LCDAs become better known.

 \begin{figure}[htbp]
\begin{center}
\setlength{\abovecaptionskip}{0pt}
\centerline{
\subfigure{\epsfxsize=8cm \epsffile{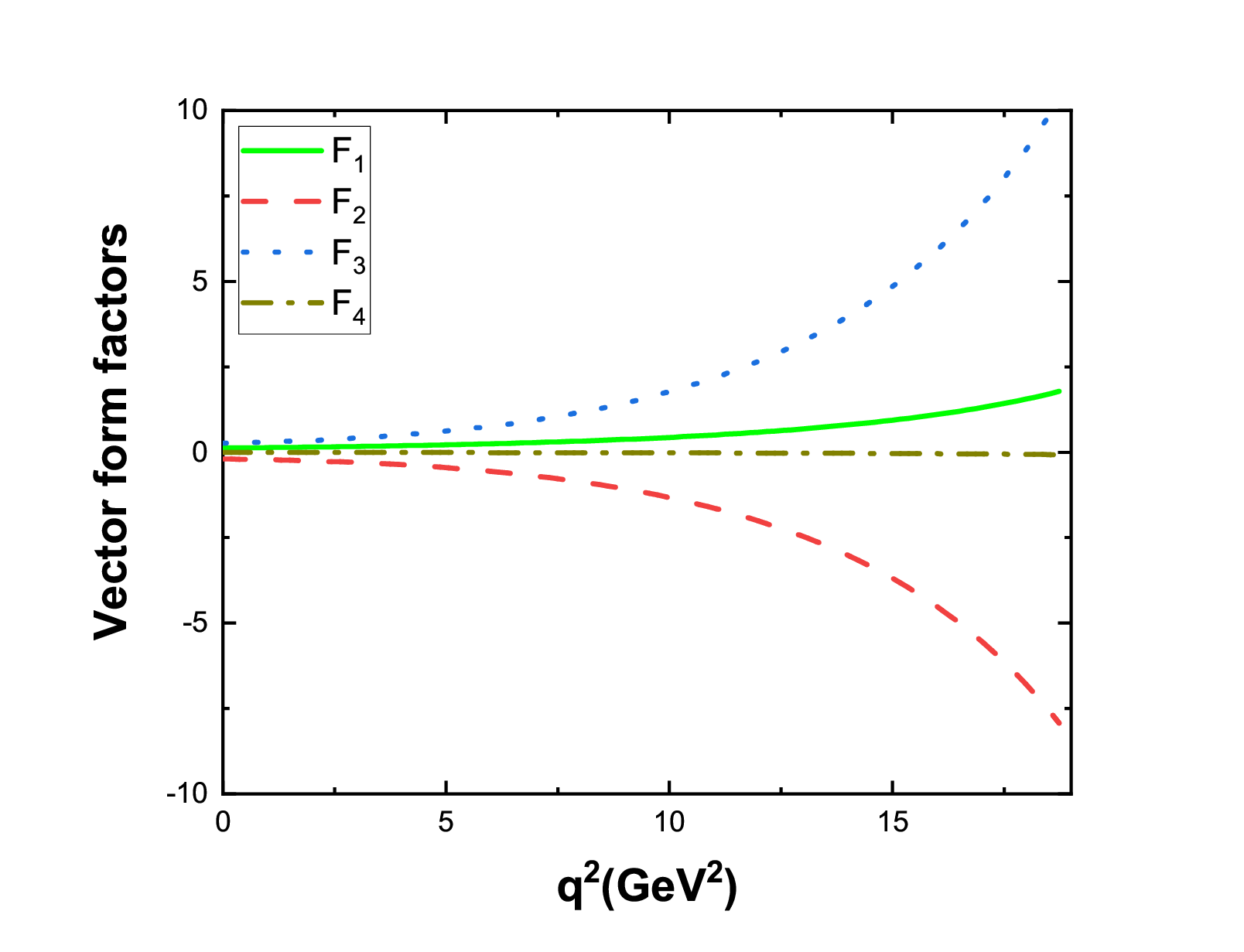} }
\hspace{-1.5cm}\subfigure{\epsfxsize=8cm \epsffile{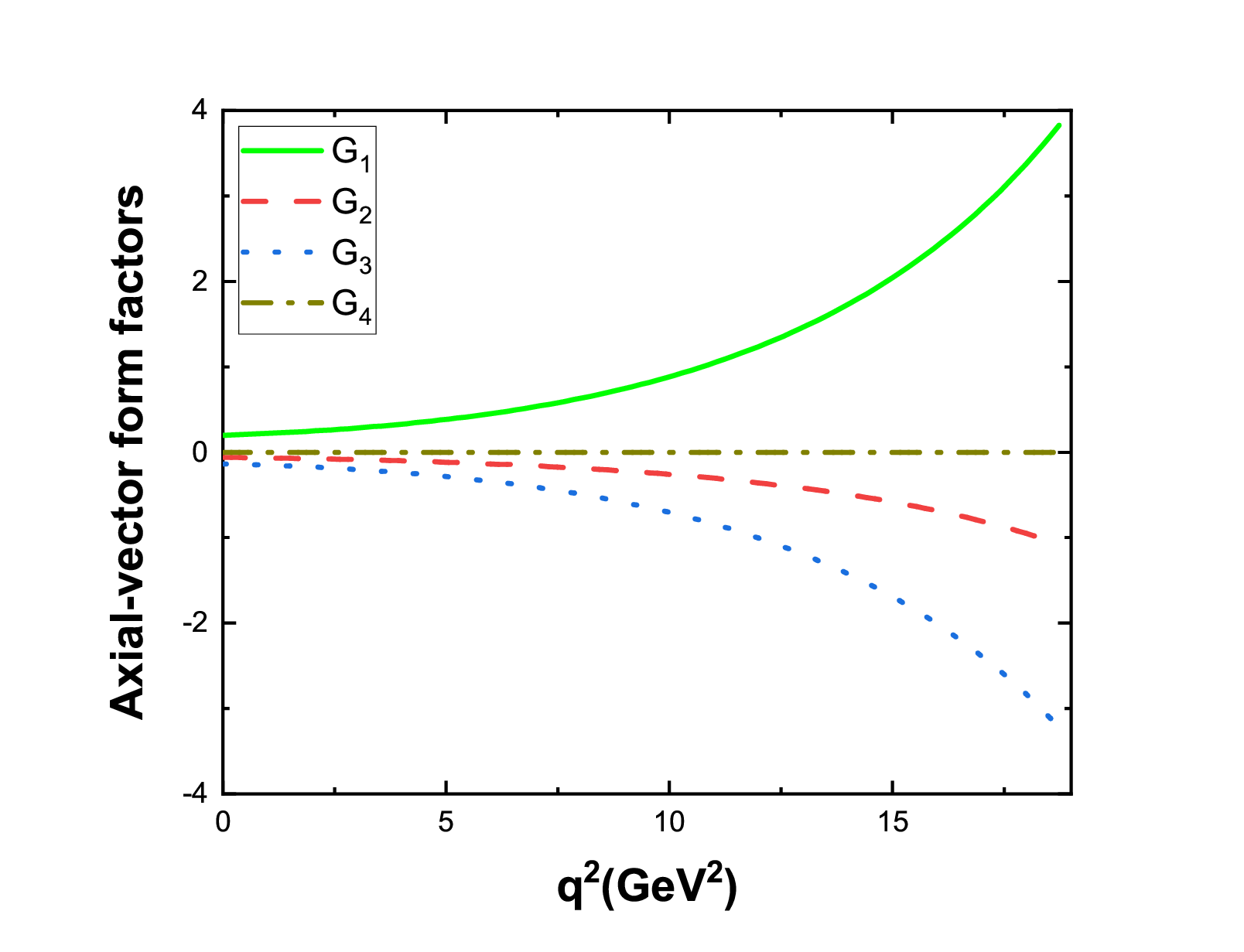} }}
\centerline{
\subfigure{\epsfxsize=8cm \epsffile{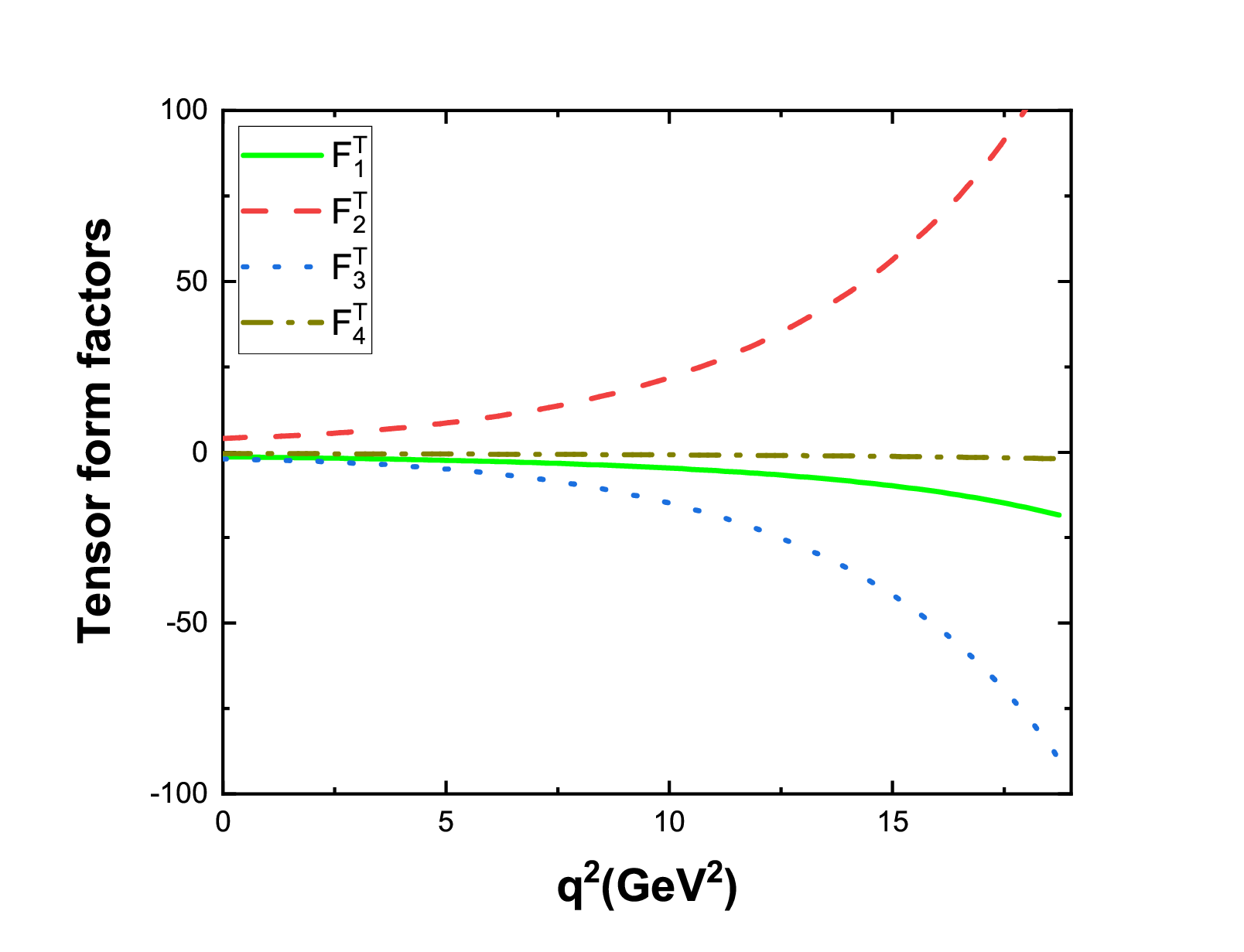} }
\hspace{-1.5cm}\subfigure{\epsfxsize=8cm \epsffile{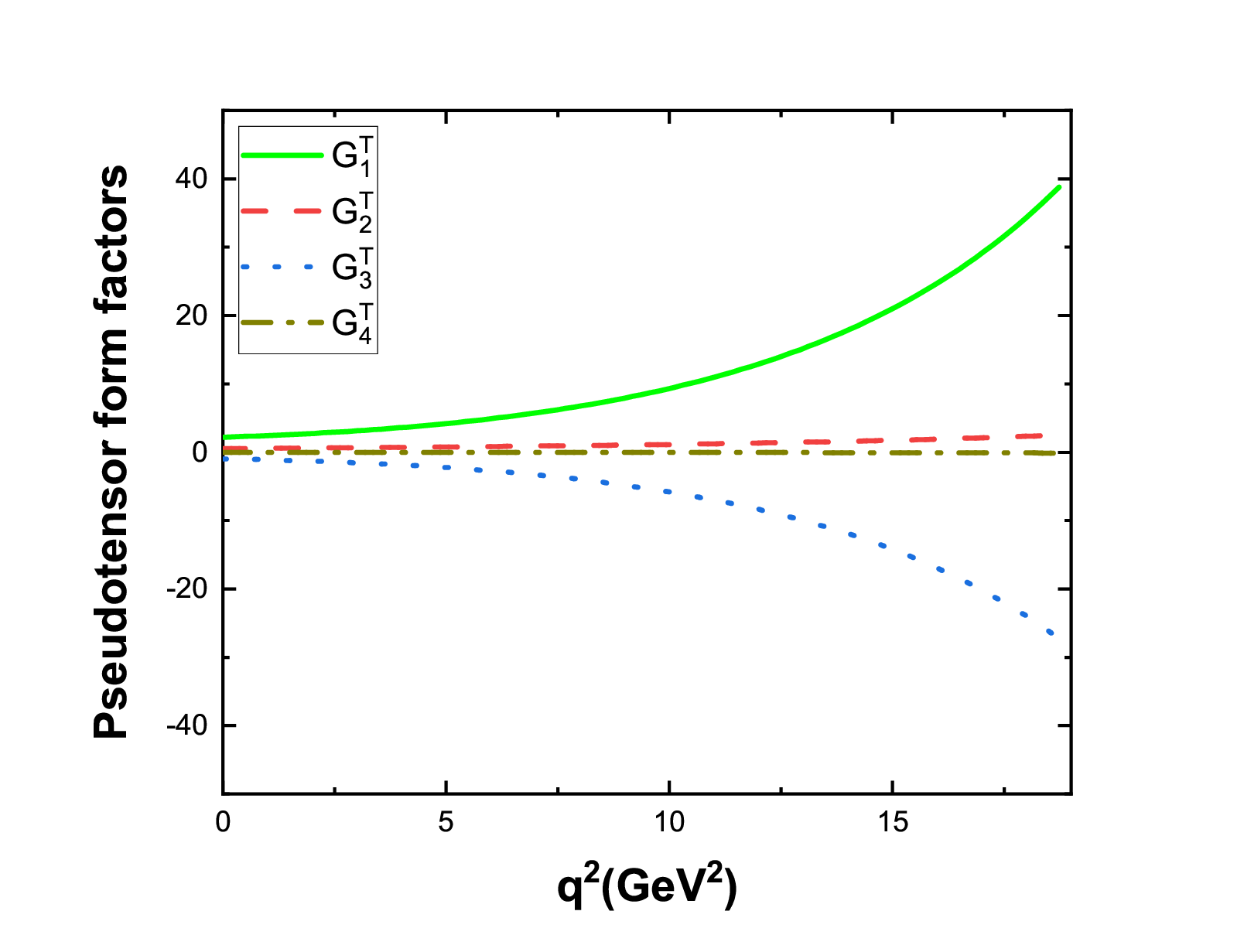} }}
\vspace{0.5cm}
\caption{\(q^2\) dependence of the vector, axial-vector, tensor, and pseudotensor form factors for the \(\Omega_b \to \Omega\) transition.}
 \label{fig:FFs}
\end{center}
\end{figure}

Figure~\ref{fig:FFs} displays the form factors as a function of \(q^2\), where the top-left, top-right, bottom-left, and bottom-right panels correspond to the vector, axial-vector, tensor, and pseudotensor form factors, respectively.  Here, the uncertainties in these curves are not shown for clarity.
In general, all the magnitudes of these form factors tend to increases as \(q^2\) increases.
We observe that the four form factors \(F_4\), \(G_4\), \(F_4^T\), and \(G_4^{T}\), which are absent in the \(\Lambda_b\rightarrow \Lambda\) and \(\Xi_b\rightarrow \Xi\) transitions, exhibit weak \(q^2\) dependence and remain numerically small over the entire kinematic region compared with other from factors.

\begin{table}[htbp]
\centering
\caption{PQCD predictions for the helicity form factors of the \(\Omega_b \to \Omega\) transition.}
\label{tab:FFsH}
\renewcommand{\arraystretch}{1.2}
\begin{tabular}{l c c c c}
\hline
& \(f_0^V(q^2)\) & \(f_t^V(q^2)\) & \(f_\perp^V(q^2)\) & \(f_g^V(q^2)\) \\
\hline
\(f(0)\)                & $-0.025^{+0.006}_{-0.007}$ & $-0.025^{+0.006}_{-0.007}$ & $0.021\pm 0.005$          & $0.006\pm 0.002$          \\
\(f(q^2_{\text{max}})\) & $0.302^{+0.079}_{-0.070}$ & $0.079^{+0.020}_{-0.086}$ & $0.299^{+0.078}_{-0.069}$ & $0.071^{+0.022}_{-0.022}$ \\ 
\hline
& \(f_0^A(q^2)\) & \(f_t^A(q^2)\) & \(f_\perp^A(q^2)\) & \(f_g^A(q^2)\) \\
\hline
\(f(0)\)                & $-0.025\pm 0.007$ & $-0.025^{+0.007}_{-0.008}$ & $0.032^{+0.008}_{-0.009}$          & $-0.003\pm 0.001$          \\
\(f(q^2_{\text{max}})\) & $-0.285^{+0.048}_{-0.103}$ & $-0.079^{+0.009}_{-0.044}$ & $0.642^{+0.174}_{-0.181}$ & $-0.000^{+0.000}_{-0.000}$ \\          
\hline
& \(f_\perp^T(q^2)\) & \(f_0^T(q^2)\) & \(f_g^T(q^2)\) &\\
\hline
\(f(0)\)                & $-0.050\pm 0.012$          & $0.041\pm 0.011$          & $0.396^{+0.099}_{-0.096}$ & \\
\(f(q^2_{\text{max}})\) & $-0.691^{+0.166}_{-0.172}$ & $-0.672^{+0.161}_{-0.168}$ & $1.935^{+0.540}_{-0.484}$ & \\
\hline
& \(f_\perp^{T5}(q^2)\) & \(f_0^{T5}(q^2)\) & \(f_g^{T5}(q^2)\) & \\
\hline
\(f(0)\)                & $-0.050\pm 0.012$          & $0.065\pm 0.017$          & $0.224^{+0.055}_{-0.053}$ &\\
\(f(q^2_{\text{max}})\) & $-0.869^{+0.210}_{-0.249}$ & $1.781^{+0.494}_{-0.430}$ & $0.000^{+0.000}_{-0.000}$ &\\
\hline
\end{tabular}
\end{table}

The vector and axial-vector form factors for the \(\Omega_b \to \Omega \ell^+\ell^-\) transition were calculated in the light-front quark model~\cite{Wang:2024mjw}:
\begin{align}\label{eq:FGre}
F_1(0)&=0.377\pm 0.015,  & G_1(0)&=0.394\pm 0.027, \nonumber\\
F_2(0)&=-0.108\pm 0.004, & G_2(0)&=-0.062\pm 0.010, \nonumber\\
F_3(0)&=0.061\pm 0.004,  & G_3(0)&=-0.145\pm 0.028, \nonumber\\
F_4(0)&=0.682\pm 0.035,  & G_4(0)&=-0.018\pm 0.002.\footnotemark
\end{align}
\footnotetext{The definition of \(G_4\) in Ref.~\cite{Wang:2024mjw} differs from ours by a kinematic factor, and the quoted value has been rescaled accordingly.}
In general, the signs of our form factors are the same as those in Ref.~\cite{Wang:2024mjw} except for \(F_4\). We find that our results are in relatively good agreement with theirs only for the two vector form factors \(G_2\) and \(G_3\), whereas the remaining form factors exhibit substantial discrepancies. Note that the tensor and pseudotensor form factors were not calculated in Ref.~\cite{Wang:2024mjw}. We expect that further theoretical work on this transition will help improve our understanding of these form factors.

The helicity form factors obtained by applying the conversion formulas in Eqs.~(\ref{eq:re1})--(\ref{eq:re4}) are shown in Table~\ref{tab:FFsH}. 
We observe that the PQCD predictions nicely reproduce the endpoint relations among form factors at $q^2=0$ and \(q^2_{\text{max}}=(m_1-m_2)^2\) given in Eqs.~(\ref{eq:rela}) and~(\ref{eq:rela1}).

\begin{figure}[htbp]
\begin{center}
\setlength{\abovecaptionskip}{0pt}
\centerline{
\subfigure{\epsfxsize=10cm \epsffile{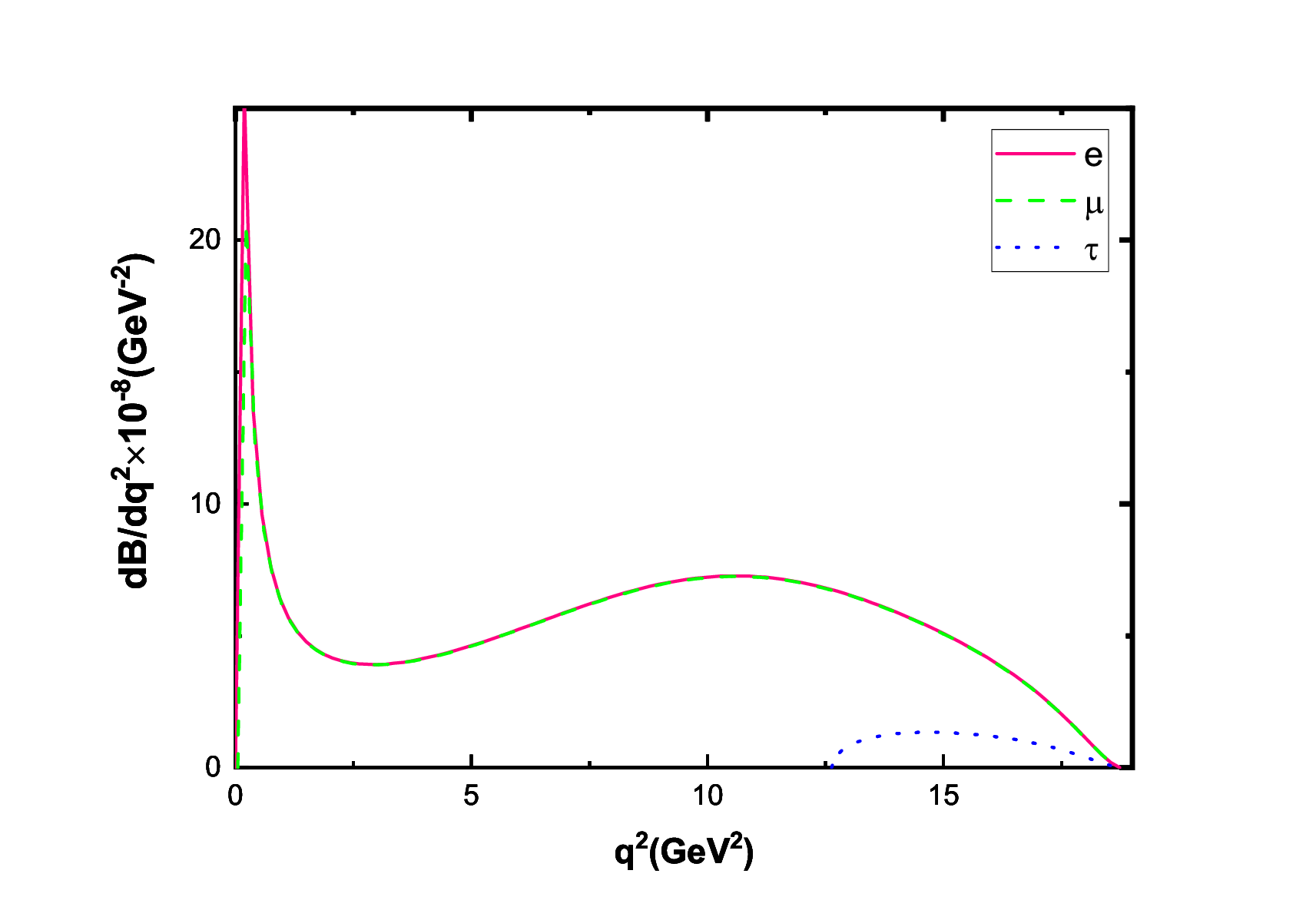} } }
\vspace{0.5cm}
\caption{ The dependence of the differential branching ratio for the $\Omega_b\rightarrow \Omega \ell^+\ell^-$  decays on $q^2$.} 
 \label{fig:dBq}
\end{center}
\end{figure}

Having these transition form factors at hand, we can now calculate the differential branching fractions of the  considered decays.
Figure~\ref{fig:dBq} illustrates the dependence of the differential branching fractions (\(\text{dB}/\text{d}q^2\)) for the \(\Omega_b \to \Omega \ell^+ \ell^-\) decays on the momentum transfer squared \(q^2\), comparing the electron (\(e\)), muon (\(\mu\)), and tau (\(\tau\)) channels.
The \(e\) (pink solid line) and \(\mu\) (green dashed line) curves almost completely overlap across the entire kinematic region. This is expected because the lepton masses (\(m_e, m_\mu\)) are negligible compared to the heavy baryon mass scale. Consequently, the differential decay rates for these two channels are essentially governed by the same helicity form factors. It is also worth noting that at very low \(q^2\) (near \(q^2 \to 4m_\ell^2\)), the differential branching ratios of the electron and muon channels rise extremely sharply, reaching maxima of approximately \(25 \times 10^{-8} \text{ GeV}^{-2}\) and \(20 \times 10^{-8} \text{ GeV}^{-2}\), respectively. This sharp peak is typical for \(b \to s \ell^+ \ell^-\) transitions with $\ell=e,\mu$ and is primarily driven by the photon-pole (bremsstrahlung) contribution, where the virtual photon is nearly on-shell. 
The sharp peak,  however, is entirely absent in the \(\tau\) (blue dotted line) channel, where the differential branching fraction is instead severely suppressed. This suppression is primarily driven by the substantial reduction of the available phase space due to the large tau lepton mass (\(m_\tau\)), which pushes the kinematic threshold for the \(\tau\) channel to much higher \(q^2\) values. 
This significant disparity between light and heavy leptons highlights the critical importance of lepton flavor universality tests and establishes these differential distributions as powerful probes for potential NP, such as contributions from scalar or tensor operators.  

Performing the integration over the full kinematically accessible range \([4m_\ell^2, (m_1-m_2)^2]\), we obtain the branching fractions for the \(\Omega_b \to \Omega \ell^+ \ell^-\) decays:
\begin{align}\label{eq:BR}
\mathcal B(\Omega_b \to \Omega e^+ e^-)&= (1.5^{+0.9}_{-0.7})\times 10^{-6}, \nonumber\\
\mathcal B(\Omega_b \to \Omega \mu^+ \mu^-)&= (1.1^{+0.6}_{-0.5})\times 10^{-6}, \nonumber\\
\mathcal B(\Omega_b \to \Omega \tau^+ \tau^-)&= (5.8^{+3.6}_{-2.2})\times 10^{-8},
\end{align}
where the quoted uncertainties arise from the same sources as discussed previously. Comparing the electron and muon channels, the total branching fraction of the former exceeds that of the latter. This difference is primarily driven by the higher peak in the electron channel at low \(q^2\), an enhancement stemming from the smaller electron mass, which leads to less phase-space suppression near the photon pole. Consequently, the branching fractions for both the \(e\) and \(\mu\) channels are of order \(10^{-6}\), rendering them potentially measurable at LHCb. By contrast, the branching fraction for the \(\tau\) channel is, as expected, strongly suppressed by phase space, lying only at the \(10^{-8}\) level.

Notably, our predicted branching fraction for the \(\Omega_b \to \Omega \mu^+ \mu^-\) channel is close to the PQCD prediction for the analogous \(\Lambda_b \to \Lambda \mu^+ \mu^-\) process, \((1.08^{+0.15}_{-0.14}) \times 10^{-6}\)~\cite{Yang:2025yaw}. Experimentally, substantial progress has recently been made on the analogous \(b \to s \mu^+ \mu^-\) baryonic modes. The \(\Lambda_b \to \Lambda \mu^+ \mu^-\) branching fraction has a PDG average of \((1.08 \pm 0.28) \times 10^{-6}\)~\cite{ParticleDataGroup:2026mpi}, in excellent agreement with the PQCD prediction. The latest LHCb measurement of \(\Xi_b \to \Xi \mu^+ \mu^-\) gives \((118 \pm 24\,(\text{stat}) \pm 7\,(\text{syst}) \pm 38\,(\text{norm})) \times 10^{-8}\)~\cite{LHCb:2026ymd}, a value of the same order as, and numerically quite close to, the measured \(\Lambda_b \to \Lambda \mu^+ \mu^-\) branching fraction. Given this progress, a first measurement of the \(\Omega_b \to \Omega \mu^+ \mu^-\) branching fraction appears well within reach in the near future.

We further provide predictions for the integrated lepton flavor universality (LFU) ratios: \(R_\mu  = 0.99 \pm 0.00\) and \(R_\tau = 0.23^{+0.02}_{-0.00}\). The former is very close to unity, reflecting the near-degeneracy of the electron and muon channels. The latter is notably smaller than the corresponding value of \(0.6\) predicted for the \(\Lambda_b\) and \(\Xi_b\) decays, indicating a stronger phase-space suppression in the semitauonic decay of \(\Omega_b\).
We look forward to future experimental tests of our predictions for the \(\Omega_b\) decays.

\begin{figure}[htbp]
\begin{center}
\setlength{\abovecaptionskip}{0pt}
\centerline{
\subfigure{\epsfxsize=8cm \epsffile{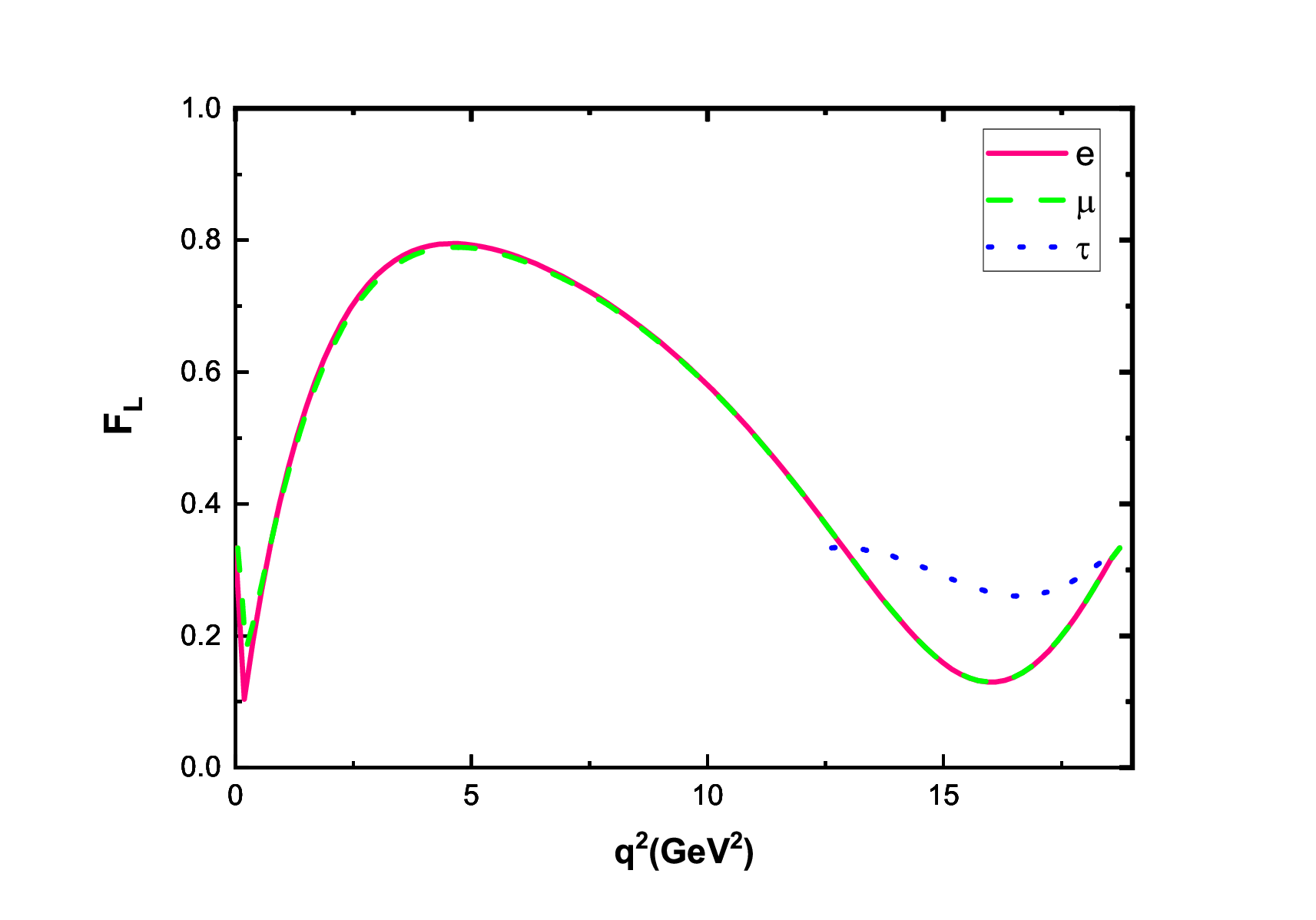} }
\hspace{-1.5cm}\subfigure{\epsfxsize=8cm \epsffile{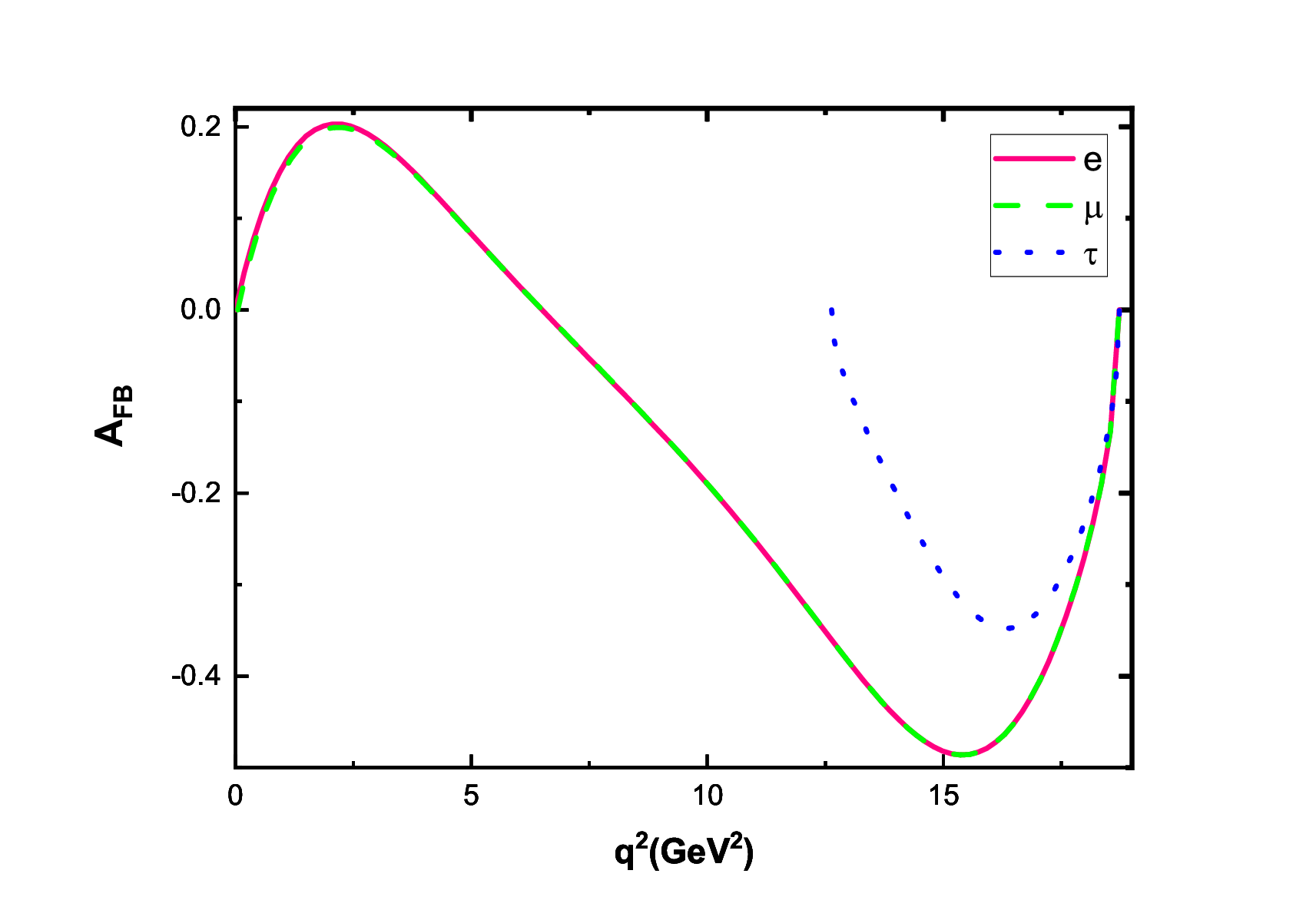} }}
\centerline{
\subfigure{\epsfxsize=8cm \epsffile{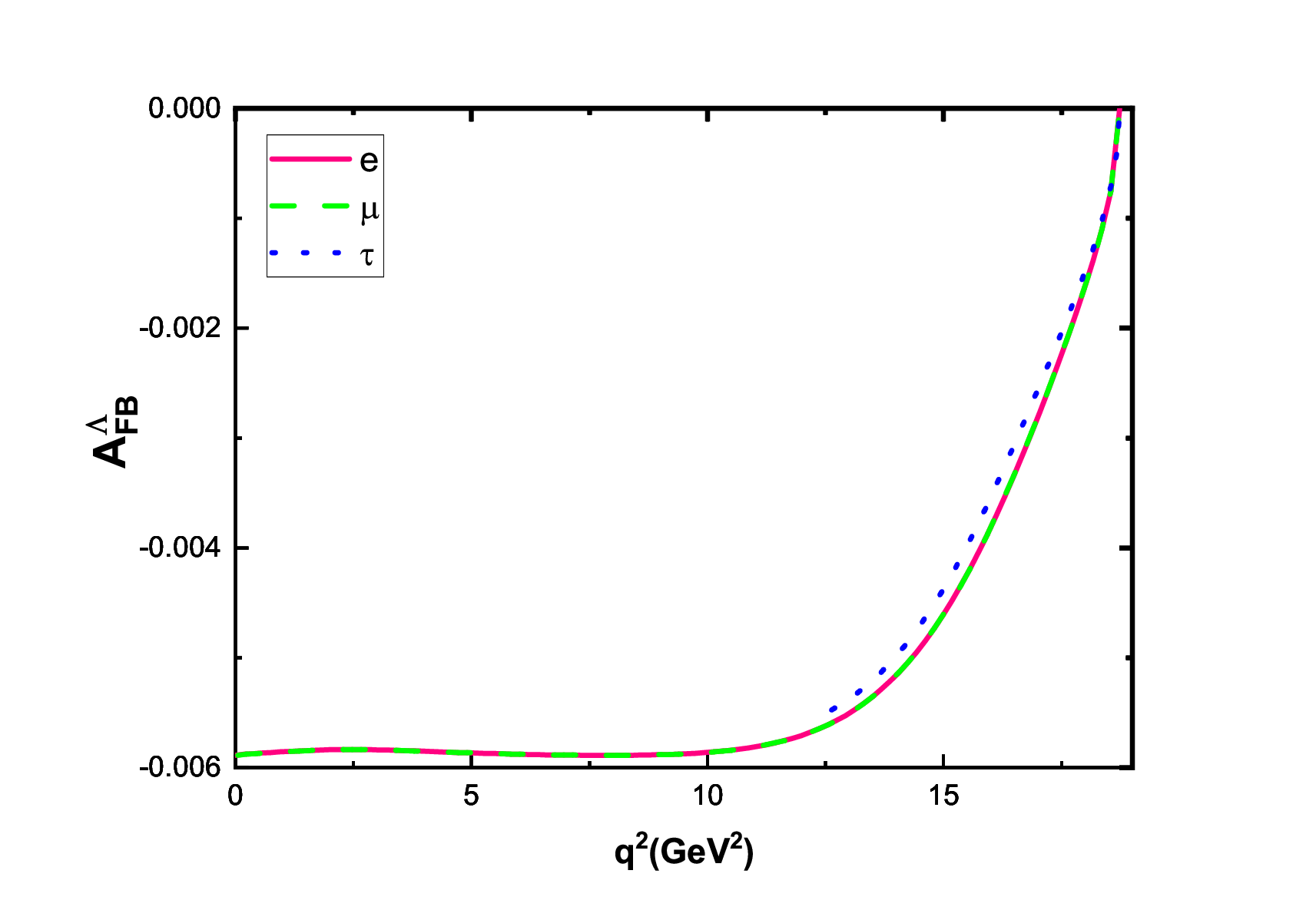} }
\hspace{-1.5cm}\subfigure{\epsfxsize=8cm \epsffile{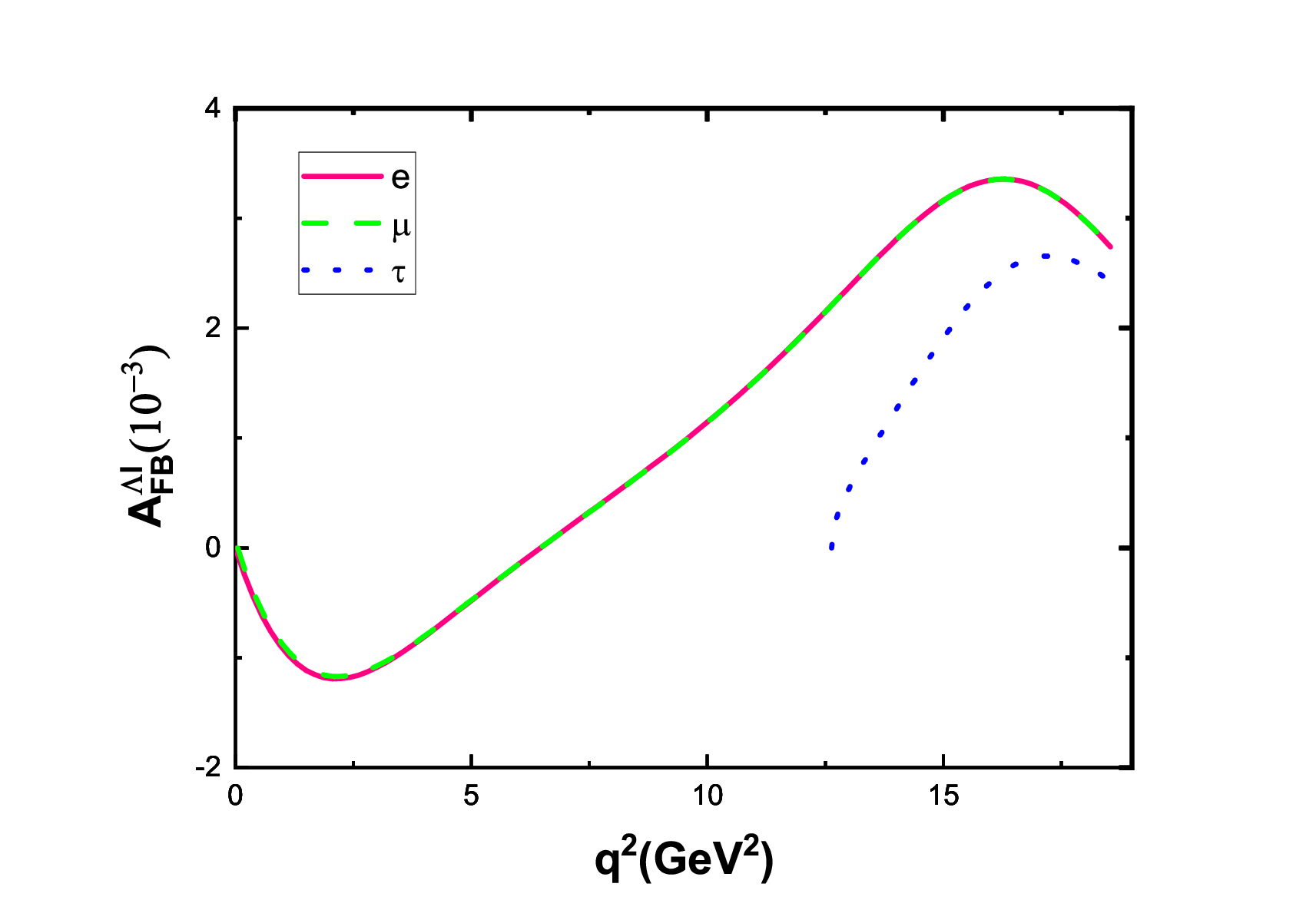} }}
\vspace{0.5cm}
\caption{$q^2$-distributions of various angular observables for the concerned decays.}
 \label{fig:obe}
\end{center}
\end{figure}
The $q^2$ distributions of the longitudinal polarization fraction $F_L$, and three angular asymmetries $A^{\ell,\Lambda,\Lambda\ell}_{FB}$  are shown in Fig.~\ref{fig:obe}.
We obtain the following observables:
\begin{itemize}

  \item  The longitudinal polarization fraction \(F_L\) exhibits the same threshold behavior for all lepton flavors, namely, \(F_L(4m_\ell^2) = F_L(q_{\max}^2) = \frac{1}{3}\). 
  This is a model-independent kinematic feature, and it is also found in the  \(\Lambda_b \to \Lambda\) and \(\Xi_b \to \Xi\)  transitions, reflecting a general kinematic consequence of the helicity structure at these limits, where the longitudinal and transverse amplitudes become comparable.
  Beyond that, we observe a complex peak-and-valley structure for the light lepton channels, reflecting distinct underlying dynamics. The curve starts at \(1/3\) at the threshold \(q^2 = 4m_\ell^2\) and then drops sharply to the first valley. Notably, the position of this first valley coincides exactly with the sharp peak in the differential branching ratio (see Fig.~\ref{fig:dBq}). After the valley, the curve rises sharply to a primary peak around \(q^2 \sim 4.5\ \mathrm{GeV}^2\), then decreases to another valley near \(16\ \mathrm{GeV}^2\) before beginning to rise again toward the zero-recoil endpoint. In contrast, the corresponding distribution for the tau channel is nearly flat, exhibiting a much weaker sensitivity to variations in \(q^2\).

  \item 
  As observed in the top-right panel, the forward-backward asymmetry \(A^\ell_{FB}\) for the \(\Omega_b\) decays exhibits a behavior remarkably similar to that of the \(\Xi_b\) decays. For all channels, the asymmetry vanishes at the kinematic endpoints (\(q^2=0\) and \(q^2=q^2_{\text{max}}\)), a general requirement dictated by the phase space. For the \(e\) and \(\mu\) channels, there exists a zero crossing (\(q^2_0\)) within the physical region, where the asymmetry transitions from positive to negative. Solving Eq.~\eqref{eq:AFBl}, we obtain
\begin{align}
q^2_0= \frac{C_7m_b}{C_9} \times \frac{f_\perp^Af_\perp^T(m_1-m_2)+f_\perp^Vf_\perp^{T5}(m_1+m_2) +\delta (f_g^Af_g^T+f_g^Vf_g^{T5}) }{ f_\perp^Af_\perp^V + \delta f_g^Af_g^V},
\end{align}
with the suppression factor \(\delta = 3m_2^2/(s_+s_-)\). It is evident that while the helicity-\(\frac{3}{2}\) form factors also contribute, their effects are dynamically suppressed. Neglecting these suppressed terms, the above expression reduces formally to that for the \(\Xi_b\) decay (see Eq.~(35) in Ref.~\cite{Rui:2025ajk}). 
Nevertheless, this dynamical suppression does not imply that the zero-crossing values for the two processes are close. As shown in the figure, the zero crossing for the \(\Omega_b\) decay occurs around \(6.5 \text{ GeV}^2\), whereas for the \(\Xi_b\) decay it is around \(4.0 \text{ GeV}^2\). This pronounced shift originates from the different non-perturbative hadronic matrix elements and transition form factors governing the two processes, which are highly sensitive to the distinct spin-parity structures of the final-state baryons. 
 It follows that the precise location of the zero crossing in \(A^\ell_{FB}\) serves as a highly sensitive observable for testing non-perturbative QCD. Furthermore, by comparing the corresponding zero-crossing positions and shapes among different lepton channels, one can potentially probe Lepton Flavor Universality Violation (LFUV) or NP effects that might couple differently to these heavy baryon systems.

  \item  The combined forward-backward asymmetry \(A^{\Lambda\ell}_{FB}\) for light leptons, shown in the bottom-right panel, also exhibits a non-endpoint zero-crossing, which is given by Eq.~\eqref{eq:AFBhl} as
\begin{align}
q^2_0= \frac{C_7m_b}{C_9} \times \frac{f_\perp^Vf_\perp^T(m_1-m_2) s_++f_\perp^Af_\perp^{T5}(m_1+m_2)s_- +\delta (f_g^Vf_g^Ts_-+f_g^Af_g^{T5}s_+) }
{ |f_\perp^A|^2s_-+|f_\perp^V|^2s_+ + \delta (|f_g^V|^2s_-+|f_g^A|^2s_+)}.
\end{align}
Numerically, we estimate the zero crossing is nearly identical to that of \(A^{\ell}_{FB}\) as displayed  in Fig.~\ref{fig:obe}. A similar pattern has also been observed in the \(\Xi_b\rightarrow\Xi \ell^+\ell^-\) decay~\cite{Rui:2025ajk}. Consequently, any significant deviation between the zero-crossing positions of these two observables (\(A^{\ell}_{FB}\) and \(A^{\Lambda\ell}_{FB}\)) within a single decay process could serve as a sensitive probe of new-physics effects.

\item 
The hadron-side forward-backward asymmetry, \(A_{FB}^\Lambda\), is highly suppressed, with magnitudes on the order of \(10^{-3}\), as shown in Fig.~\ref{fig:obe}. For both \(e\) and \(\mu\), \(A_{FB}^\Lambda\) takes a small negative value at \(q^2=0\) and remains stable against variations of \(q^2\) in the low-\(q^2\) region. As the zero-recoil endpoint is approached, however, these curves rise rapidly and tend toward zero. The \(\tau\) curve essentially overlaps with the light-lepton curves, exhibiting only minor deviations around the \(4m^2_\tau\) region.
Overall, this asymmetry is insensitive to lepton flavor: the three curves exhibit similar behavior and overlap to a large extent in most regions, with differences arising mainly from the available phase space. This feature motivates a test of lepton flavor universality (LFU) through the ratio
\begin{equation}
\mathcal{R}(A^\Lambda_{FB}) = \frac{A^\Lambda_{FB}(\ell=\tau)}{A^\Lambda_{FB}(\ell=\mu)},
\end{equation}
in which the dependence on the parity-violating parameter \(\alpha_\Omega\) cancels exactly. Because the predicted values of \(\mathcal{R}(A_{FB}^\Lambda)\) are close to unity and depend only weakly on \(q^2\), we do not show their \(q^2\) distributions. Any significant deviation from unity would thus constitute a clear signal of new physics.
\end{itemize}

\begin{table}[htbh]
	\caption{Angular observables integrated over the entire kinematic region for the $\Omega_b\to \Omega \ell^+ \ell^-$ decays with different lepton flavors.}
	\label{tab:Observables}
    \centering
	\begin{tabular}[t]{lccc}
	\hline\hline
 Observable             &  $\Omega_b\to\Omega e^+e^-$   & $\Omega_b\to\Omega \mu^+\mu^-$     &  $\Omega_b\to\Omega \tau^+\tau^-$    \\ \hline
$\langle F_L \rangle $&$0.327^{+0.013}_{-0.002}$                 &$0.482^{+0.016}_{-0.003}$                      &$0.293^{+0.012}_{-0.001}$ \\
$\langle A_{\text{FB}} \rangle$   &$-0.090^{+0.005}_{-0.002}$         &$-0.134^{+0.008}_{-0.002}$     &$-0.260^{+0.039}_{-0.002}$  \\
$\langle A^\Lambda_{\text{FB}} \rangle (10^{-3})$ &$-5.6^{+0.1}_{-0.0}$   &$-5.5^{+0.1}_{-0.1}$  &$-4.0^{+0.5}_{-0.4}$  \\
$\langle A^{\Lambda\ell}_{\text{FB}} \rangle (10^{-3})$             &$0.6^{+0.0}_{-0.0}$   &$0.9^{+0.0}_{-0.1}$  &$1.9^{+0.0}_{-0.2}$  \\
  \hline\hline
	\end{tabular}
\end{table}
Integrating over the full \(q^2\) range yields the integrated angular observables for all lepton channels, which are collected in Table~\ref{tab:Observables}, with the quoted uncertainties combined in quadrature. Owing to the cancellation between the numerator and denominator, the theoretical uncertainties on these integrated quantities are substantially reduced relative to those on the branching fractions. Longitudinal polarization fraction and lepton-side asymmetries exhibit characteristic differences among the electron, muon, and tau modes, driven by sizable lepton-mass effects and the corresponding mass-dependent phase space. The particularly small values of \(\langle A^\Lambda_{\text{FB}} \rangle\) and \(\langle A^{\Lambda\ell}_{\text{FB}} \rangle\) can be attributed to the suppression induced by the parity-violating parameter \(\alpha_\Omega\). 
To date, these integrated results remain the only theoretical predictions available, and they can be tested in future experimental measurements.

Since the experimental detection efficiency, background level, and signal significance vary significantly across different \(q^2\) regions, and the \(J/\psi\) and \(\psi(2S)\) charmonium resonances contaminate the nonresonant signal, we exclude the charmonium-contaminated regions and provide separate predictions in three intervals within the nonresonant \(q^2\) range: the low-\(q^2\) region \(q^2\in[0.1,8.0]\,\mathrm{GeV}^2\), the middle-\(q^2\) region \(q^2\in[11.0,12.5]\,\mathrm{GeV}^2\), and the high-\(q^2\) region \(q^2\in[15.0,q^2_{\text{max}}]\,\mathrm{GeV}^2\). This binning is chosen to be identical to that employed in the experimental analysis of \(\Xi_b \to \Xi \mu^+\mu^-\)~\cite{LHCb:2026ymd}, since both processes are subject to the same contamination from charmonium resonances and their resolution tails. The common binning avoids the influence of these resonances and allows the theoretical predictions to be confronted directly, bin by bin, with future experimental measurements.

The binned predictions for the \(\Omega_b \to \Omega \mu^+\mu^-\) decay in the three dimuon invariant-mass regions are summarised in Table~\ref{tab:Observables1}. It can be seen that both the branching fraction and the longitudinal polarization \(\langle F_L\rangle\) are dominated by the low-\(q^2\) region and decrease substantially at high \(q^2\). We also observe that both the lepton-side forward-backward asymmetry \(\langle A_{\mathrm{FB}}\rangle\) and the combined asymmetry \(\langle A_{\mathrm{FB}}^{\Lambda\ell}\rangle\) flip sign across the different \(q^2\) intervals. This sign flip causes their contributions to largely cancel when integrated over the full kinematic region, which provides an additional explanation for why the values of \(\langle A_{\mathrm{FB}}\rangle\) for $e$ and $\mu$ in Table~\ref{tab:Observables} amount to only $10\%$. In contrast, \(\langle A_{\mathrm{FB}}^{\Lambda}\rangle\) remains negative in all three intervals without changing sign, although its magnitude decreases with increasing \(q^2\). These distinct \(q^2\) behaviours provide sensitive probes of the underlying dynamics and will facilitate direct bin-by-bin comparisons.
\begin{table}[htbh]
	\caption{Binned results of the $\Omega_b\to \Omega \mu^+ \mu^-$  decay obtained in three different $q^2$
intervals.}
	\label{tab:Observables1}
    \centering
	\begin{tabular}[t]{lccc}
	\hline\hline
 Observable             &  $q^2\in [0.1,8.0]$ GeV$^2$  & $q^2\in [11.0,12.5]$ GeV$^2$     &   $q^2\in [15.0,q^2_{\text{max}}]$ GeV$^2$   \\ \hline
$\mathcal B(10^{-7})$    &$4.5_{-2.0}^{+2.6} $      &$1.1_{-0.4}^{+0.6}$       &$1.0_{-0.4}^{+0.6}$ \\
$\langle F_L \rangle $&$0.596_{-0.001}^{+0.005}$       &$0.439_{-0.004}^{+0.032}$                      &$0.155_{-0.005}^{+0.034}$ \\
$\langle A_{\text{FB}} \rangle$   &$0.077_{-0.003}^{+0.001}$         &$-0.300_{-0.002}^{+0.021}$     &$-0.439_{-0.004}^{+0.033}$  \\
$\langle A^\Lambda_{\text{FB}} \rangle (10^{-3})$ &$-5.8^{+0.0}_{-0.0}$   &$-5.7^{+0.0}_{-0.1}$  &$-3.4^{+0.4}_{-0.2}$  \\
$\langle A^{\Lambda\ell}_{\text{FB}} \rangle (10^{-3})$    &$-0.4^{+0.0}_{-0.0}$   &$1.8^{+0.0}_{-0.1}$  &$3.2^{+0.1}_{-0.0}$  \\
  \hline\hline
	\end{tabular}
\end{table}

\section{Conclusion}\label{sec:sum}
In this work, we have performed a comprehensive study of the rare flavor-changing neutral current decays \(\Omega_b \to \Omega(\to \Lambda K)\ell^+\ell^-\), which involve a spin-\(\frac{1}{2} \to \frac{3}{2}\) baryon transition. Working in the helicity basis and retaining lepton masses, we derive for the first time the full four-fold angular distribution of this four-body decay, expressed in terms of the complete set of angular coefficients. We then obtain analytic expressions for a number of key angular observables, including the forward-backward asymmetries \(A_{FB}^{\ell}\), \(A_{FB}^{\Lambda}\), and the combined asymmetry \(A_{FB}^{\Lambda\ell}\), as well as the longitudinal polarization fraction \(F_L\). These model-independent expressions are therefore applicable to a wide range of phenomenological studies.

Using the perturbative QCD approach, we calculate the form factors for the \(\Omega_b \to \Omega\) transition, covering the vector, axial-vector, tensor, and pseudotensor structures. The four form factors associated with the helicity-\(\frac{3}{2}\) component, \(F_4, G_4, F_4^T, G_4^T\), which are absent in the spin-\(\frac{1}{2} \to \frac{1}{2}\) transition, exhibit weak \(q^2\) dependence and small values. Consequently, the considered transition is dominated by the helicity-\(\frac{1}{2}\) component. After applying the conversion formulas, we obtain the helicity form factors and observe that they nicely reproduce the endpoint relations.

We provide the first theoretical predictions for the differential and integrated branching fractions and angular observables in these channels. The predicted branching fractions for the light lepton flavors can reach the order of \(10^{-6}\), making them potentially accessible at LHCb and its future upgrades. We analyze the \(q^2\) distributions of the longitudinal polarization fraction and the three forward-backward asymmetries, and identify several characteristic features. In particular, the zero-crossing of the lepton-side forward-backward asymmetry differs significantly from the corresponding value in \(\Xi_b \to \Xi \ell^+ \ell^-\) decays, making it a highly sensitive observable for testing non-perturbative QCD. We also discuss the lepton-flavor-universality ratios \(\mathcal{R}_{\mu,\tau}\) and \(\mathcal{R}(A_{FB}^{\Lambda})\), which are sensitive to new physics effects.
We also present three binned predictions that are free from the influence of charmonium resonances and allow direct bin-by-bin comparison with future measurements.

Compared with the well-studied \(\Lambda_b \to \Lambda\) and \(\Xi_b \to \Xi\) baryonic transitions, the \(\Omega_b \to \Omega\) channel exhibits richer angular structures and additional form factors arising from the spin-\(\frac{3}{2}\) nature of the final-state baryon. These features provide complementary information on the underlying \(b \to s\ell^+ \ell^-\) short-distance physics and offer new opportunities to probe right-handed currents, tensor operators, and other possible new-physics structures. Our results fill the current gap in the study of \(\Omega_b\) FCNC decays and provide a benchmark for future experimental searches and theoretical investigations of spin-\(\frac{3}{2}\) baryon transitions in the era of precision flavor physics.


\section*{Acknowledgments}
This work is supported in part by the National Science Foundation of China under the Grants Nos. 12675124, 12375089, and 12435004, and the Natural Science Foundation of Shandong province under the Grant No. ZR2022ZD26 and ZR2022MA035.

\begin{appendix}
\section{Polarization conventions}\label{sec:pol}
In the rest frame of the $\ell^+\ell^-$ system, the polarization four-vectors of the virtual gauge boson that decays to dilepton pair is
\begin{align}
\epsilon^{\mu}(t) &= (1,0,0,0), \nonumber\\
\epsilon^{\mu}(0) &= (0,0,0,1), \nonumber\\
\epsilon^{\mu}(\pm) &= \frac{1}{\sqrt{2}}(0, \pm 1, -i, 0).
\end{align}
Using a boost along $z$, one obtains the longitudinal and time like polarizations  in the $\Omega_b$ rest frame
\begin{align}
\left(
\begin{array}{c}
\epsilon^{\mu}(t) \\
\epsilon^{\mu}(0)
\end{array}
\right)_{\Omega_b}=
\left(
\begin{array}{cc}
\gamma & \gamma\beta \\
\gamma\beta & \gamma
\end{array}
\right)
\left(
\begin{array}{c}
\epsilon^{\mu}(t) \\
\epsilon^{\mu}(0)
\end{array}
\right),
\end{align}
with $\beta=-\frac{P_2}{q^0}$ and $\gamma=\frac{q^0}{ \sqrt{q^2}}$.
The transversity polarizations of virtual gauge boson remain unchanged under that boost.
We can also easily define the scalar and time-like vectors in a general way as
\begin{align}
\epsilon^{\mu}(t) = \frac{q^{\mu}}{\sqrt{q^2}}, \quad \epsilon^{\mu}(0) = \frac{e^{\mu}}{\sqrt{|e^2|}}.
\end{align}
The polarization vectors satisfy the following orthonormality
and completeness relations 
\begin{align}\label{eq:ee}
\epsilon^{*\mu}(\lambda)\epsilon_{\mu}(\lambda') = g_{\lambda\lambda'},
\sum_{\lambda, \lambda' = t, 0, +,-} \epsilon^{*\mu}(\lambda)\epsilon^{\nu}(\lambda') g_{\lambda\lambda'}= g^{\mu\nu}.
\end{align}
where \( \mu, \nu \in \{t, \pm, 0\}   \)
and \( g^{\mu\nu} = \operatorname{diag}(+1, -1, -1, -1). \)
Another set of polarization vectors $\eta^\mu$ is needed for the $\frac{3}{2}$-spinor.
Their explicit forms in the $\Omega_b$ rest frame are~\cite{Boer:2018vpx}
\begin{align}
\eta^\mu(t)=\frac{1}{m_2}(E_2,0,0,P_2),\quad \eta^\mu(0)=\frac{1}{m_2}(P_2,0,0,E_2),\quad \eta^\mu(\pm)=\epsilon^{\mu}(\mp),
\end{align}
which we adapt here to match the spinor conventions in appendix~\ref{sec:spinor}.

\section{Spinors representations}\label{sec:spinor}
In this section we summarize the explicit forms for the spinors for spin-$\frac{1}{2}$  and spin-$\frac{3}{2}$ particles.
The spinors for a spin-$\frac{1}{2}$ fermions, moving into the $z$-direction, in Dirac representation are~\cite{Haber:1994pe}
\begin{align}
u(p,\pm\frac{1}{2})=\left(
\begin{array}{c}
\sqrt{E+m} \xi_{\pm} \\
 \pm \sqrt{E-m}\xi_{\pm}
\end{array}
\right),\quad \xi_+=\left(\begin{array}{c}1 \\0\end{array} \right), \quad \xi_-=\left(\begin{array}{c}0 \\1 \end{array} \right),
\end{align}
where $E$ and $m$ denote its energy and mass, respectively.
$\xi_{\pm}$ are the two component Pauli spinors along with $z$-direction.
When the particle momentum is pointing in the direction specified by polar and azimuthal angles $(\theta,\phi)$
 with respect to a fixed $z$-axis,
then the two-component spinors can be constructed by employing the rotation operator
\begin{align}
\xi_{\pm}(\theta,\phi)= \exp(-i\frac{\phi}{2}\sigma_3)\exp(-i\frac{\theta}{2}\sigma_2)\xi_{\pm},
\end{align}
where the $\sigma_i$ are the usual Pauli matrices.
The spinors for anti-fermions can be obtained by $v=C\bar u^T$ where $C$ is the charge conjugation matrix.
 Using these definitions and conventions,
the explicit expressions of the spinor for the $\Omega_b$  baryon in its rest frame are
\begin{align}
u_{1}(\frac{1}{2})&=(\sqrt{2m_1},0,0,0)^T,\quad u_{1}(-\frac{1}{2})=(0,\sqrt{2m_1},0,0)^T.
\end{align}
The spinors for  $\ell^-$ and $\ell^+$ in the  dilepton rest frame  are
\begin{align}
u_{\ell^-}(\frac{1}{2})&=(\sqrt{E_\ell+m_\ell}\cos\frac{\theta_\ell}{2},\sqrt{E_\ell+m_\ell}\sin\frac{\theta_\ell}{2},
                            \sqrt{E_\ell-m_\ell}\cos\frac{\theta_\ell}{2},\sqrt{E_\ell-m_\ell}\sin\frac{\theta_\ell}{2})^T, \nonumber\\
u_{\ell^-}(-\frac{1}{2})&=(-\sqrt{E_\ell+m_\ell}\sin\frac{\theta_\ell}{2},\sqrt{E_\ell+m_\ell}\cos \frac{\theta_\ell}{2},
                            \sqrt{E_\ell-m_\ell}\sin\frac{\theta_\ell}{2},-\sqrt{E_\ell-m_\ell}\cos \frac{\theta_\ell}{2})^T, \nonumber\\
v_{\ell^+}(\frac{1}{2})&=(\sqrt{E_\ell-m_\ell}\cos\frac{\theta_\ell}{2},\sqrt{E_\ell-m_\ell}\sin\frac{\theta_\ell}{2},
                            -\sqrt{E_\ell+m_\ell}\cos\frac{\theta_\ell}{2},-\sqrt{E_\ell+m_\ell}\sin\frac{\theta_\ell}{2})^T, \nonumber\\
v_{\ell^+}(-\frac{1}{2})&=(\sqrt{E_\ell-m_\ell}\sin\frac{\theta_\ell}{2},-\sqrt{E_\ell-m_\ell}\cos \frac{\theta_\ell}{2},
                            \sqrt{E_\ell+m_\ell}\sin\frac{\theta_\ell}{2},-\sqrt{E_\ell+m_\ell}\cos \frac{\theta_\ell}{2})^T.
\end{align}

Following Ref.~\cite{Huang:2003ym}, the Rarita-Schwinger spinor \(u^\alpha(s)\) for a spin-\(\frac{3}{2}\) baryon can be constructed from a spin-1 polarization vector and a spin-\(\frac{1}{2}\) spinor using the Clebsch-Gordan coefficients,
\begin{align}
u^\alpha(s^\prime) = \sum_{\lambda,\, s} \Big\langle 1\,\lambda;\, \tfrac{1}{2}\, s \,\Big|\, \tfrac{3}{2}\, s^\prime \Big\rangle \eta^\alpha(\lambda)\, u(s).
\end{align}
In particular, the \(J=\frac{3}{2}\) spinors with helicities \(\pm\frac{3}{2}\) and \(\pm\frac{1}{2}\) read~\cite{Faessler:2009xn}
\begin{align}
u^\alpha_{\Omega}\!\left(\pm\tfrac{3}{2}\right) &= \eta^\alpha(\pm)\, u\!\left(\pm\tfrac{1}{2}\right), \nonumber\\
u^\alpha_{\Omega}\!\left(\pm\tfrac{1}{2}\right) &= \frac{1}{\sqrt{3}}\,\eta^\alpha(\pm)\, u\!\left(\mp\tfrac{1}{2}\right)
+ \sqrt{\frac{2}{3}}\,\eta^\alpha(0)\, u\!\left(\pm\tfrac{1}{2}\right).
\end{align}
The solutions in the $\Omega_b$ rest frame are
\begin{align}
u^\alpha_{\Omega} \left( -\frac{3}{2} \right) &= \frac{1}{\sqrt{2}}
\begin{pmatrix}
0 & 0 & 0 & 0 \\
0 & \sqrt{E_2+m_2} & 0 & -\sqrt{E_2-m_2} \\
0 & -i\sqrt{E_2+m_2} & 0 & i\sqrt{E_2-m_2} \\
0 & 0 & 0 & 0
\end{pmatrix} ,\nonumber\\
u^\alpha_{\Omega} \left( + \frac{3}{2} \right) &= -\frac{1}{\sqrt{2}}
\begin{pmatrix}
0 & 0 & 0 & 0 \\
\sqrt{E_2+m_2} & 0 &\sqrt{E_2-m_2} & 0 \\
i \sqrt{E_2+m_2} & 0 & i\sqrt{E_2-m_2} & 0 \\
0 & 0 & 0 & 0
\end{pmatrix},\nonumber\\
u^\alpha_{\Omega} \left( -\frac{1}{2} \right) &= \frac{\sqrt{2}}{\sqrt{3}}
\begin{pmatrix}
0 &   \sqrt{E_2+m_2}\frac{P_2}{m_2} & 0 & - \frac{P_2^2}{m_2  \sqrt{E_2+m_2}} \\
\frac{ \sqrt{E_2+m_2}}{2} & 0 & \frac{ \sqrt{E_2-m_2}}{2} & 0 \\
-i \frac{ \sqrt{E_2+m_2}}{2} & 0 & -i\frac{ \sqrt{E_2-m_2}}{2} & 0 \\
0 & \frac{E_2}{m_2}\sqrt{E_2+m_2} & 0 & -\frac{E_2}{m_2}\sqrt{E_2-m_2}
\end{pmatrix},\nonumber\\
u^\alpha_{\Omega}\left(+\frac{1}{2}\right) &= \frac{\sqrt{2}}{\sqrt{3}}
\begin{pmatrix}
\frac{P_2}{m_2}\sqrt{E_2+m_2} & 0 & \frac{P^2_2}{m_2\sqrt{E_2+m_2}} & 0 \\
0 & - \frac{\sqrt{E_2+m_2}}{2} & 0 & \frac{\sqrt{E_2-m_2}}{2} \\
0 & -i \frac{\sqrt{E_2+m_2}}{2} & 0 & i\frac{\sqrt{E_2-m_2}}{2} \\
 \frac{E_2}{m_2}\sqrt{E_2+m_2} & 0 & \frac{E_2}{m_2}\sqrt{E_2-m_2} & 0
\end{pmatrix}.
\end{align}
The corresponding expressions in the $\Omega$ rest frame can be obtained by setting $P_2=0$ and $E_2=m_2$.

\section{Phase spaces}\label{sec:phase}
The \(n\)-body phase space is given by
\begin{align}
d\Phi_n(P; p_1, \dots, p_n) = (2\pi)^4 \delta^{(4)}\!\left(P - \sum_i p_i\right) \prod_i \frac{d^3p_i}{(2\pi)^3 2E_i}.
\end{align}
For the special case \(n=2\), integrating out the overall momentum-conserving delta function reduces the above expression to the well-known two-body phase-space measures
\begin{align}
 d\Phi_2(p_2; p_3, p_4)
&= \frac{1}{32\pi^2} \frac{\sqrt{\lambda(m_2^2, m_3^2, m_4^2)}}{m_2^2}
    d\cos\theta_{\Lambda}  d\phi, \\
  d\Phi_2(q; q_1, q_2)
&= \frac{1}{16\pi} \frac{\sqrt{\lambda(q^2, m^2_\ell, m^2_\ell)}}{q^2}
     d\cos\theta_{\ell} , \\
  d\Phi_2(p_1; p_2, q)
&= \frac{1}{8\pi} \frac{\sqrt{\lambda(m_1^2, m_2^2, q^2)}}{m_1^2}.
\end{align}
The four-body phase space can then be decomposed iteratively into these two-body building blocks as
\begin{align}
 d\Phi_4(p_1; p_3, p_4,q_1,q_2)= \frac{dq^2}{(2\pi)^2} \frac{dp_2^2}{(2\pi)^2} d\Phi_2(p_1; p_2, q)\,d\Phi_2(p_2; p_3, p_4)\, d\Phi_2(q; q_1, q_2).
\end{align}
Note that the integration variable \(p_2^2\) is introduced artificially through the insertion of the intermediate state \(\Omega\). In the narrow-width limit, this integration is performed as
\begin{align}
\int dp_2^2 \frac{m_2 \Gamma \left( \Omega \rightarrow \Lambda K \right)}{\pi} \frac{1}{(p_2^2 - m_2^2)^2 + m_2^2 \Gamma_2^2}
&= \mathcal B \left( \Omega \rightarrow \Lambda K \right),
\end{align}
where \(\Gamma ( \Omega \rightarrow \Lambda K )\) and \( \mathcal B ( \Omega \rightarrow \Lambda K )\) are the total width and the branching fraction of the subprocess \(\Omega \rightarrow \Lambda K\), respectively.

\section{PQCD  factorization formulas}\label{sec:PQCD}
The PQCD calculations are performed in the \(\Omega_b\) rest frame, with the
daughter baryon \(\Omega\) moving in the plus direction. We adopt light-cone
coordinates and choose the momenta \(p_1\) and \(p_2\) as
\begin{eqnarray}
p_1=\frac{m_1}{\sqrt{2}}\left(1,1,\textbf{0}_{T}\right), \quad p_2=\frac{m_1}{\sqrt{2}}\left(f^+,f^-,\textbf{0}_{T}\right),
\end{eqnarray}
where the factors \(f^{\pm} = \left(f \pm \sqrt{f^2 - 1}\right) r\), with \(r = \frac{m_2}{m_1}\), are defined in terms of the velocity transfer \(f = v_1 \cdot v_2\) with \(v_i = \frac{p_i}{m_i}\).
The partonic momenta inside baryons are parametrized as
\begin{eqnarray}
k_{2,3}=\left(0,\frac{m_1}{\sqrt{2}}x_{2,3},\textbf{k}_{iT}\right), \quad k_1=p-k_2-k_3, \quad
  k'_i&=&\left(\frac{m_1}{\sqrt{2}}f^+x'_i,0,\textbf{k}'_{iT}\right).
\end{eqnarray}
Here, only $b$ quark is considered to be massive, and other light quarks are treated as massless.
The virtuality of internal particles in Eq.~(\ref{eq:FG}) are given in Table~\ref{tab:tt}.
The   expressions of $\Omega_\xi$ are presented in Table~\ref{tab:ome},
where the auxiliary functions $h_l$ are defined as~\cite{Zhang:2022iun}
\begin{align}
h_1(\mathbf{b},A,B)
&= \frac{1}{16\pi^3}\int_0^1 dz\, \frac{\sqrt{\zeta_1}}{\sqrt{\eta_1}}
\Bigl\{K_1(\sqrt{\zeta_1\eta_1})\theta(\eta_1) \notag\\
&\qquad +\frac{\pi}{2}\bigl[N_1(\sqrt{-\zeta_1\eta_1})
-i J_1(\sqrt{-\zeta_1\eta_1})\bigr]\theta(-\eta_1)\Bigr\}, \notag\\[1ex]
\zeta_1(\mathbf{b}) &= |\mathbf{b}|^2, \notag\\[1ex]
\eta_1(A,B) &= Az+B\bar{z}, \notag\\[2ex]
h_2(\mathbf{b}_A,\mathbf{b}_B,A,B,C)
&= \frac{1}{32\pi^3}\int_0^1\frac{dz_1\,dz_2}{z_1\bar{z}_1}
\frac{\sqrt{\zeta_2}}{\sqrt{\eta_2}}
\Bigl\{K_1(\sqrt{\zeta_2\eta_2})\theta(\eta_2) \notag\\
&\qquad +\frac{\pi}{2}\bigl[N_1(\sqrt{-\zeta_2\eta_2})
-i J_1(\sqrt{-\zeta_2\eta_2})\bigr]\theta(-\eta_2)\Bigr\}, \notag\\[1ex]
\zeta_2(\mathbf{b}_A,\mathbf{b}_B)
&= |\mathbf{b}_A-z_1\mathbf{b}_B|^2
+\frac{z_1\bar{z}_1}{z_2}|\mathbf{b}_B|^2, \notag\\[1ex]
\eta_2(A,B,C)
&= A\bar{z}_2+\frac{z_2}{z_1\bar{z}_1}\bigl[B\bar{z}_1+Cz_1\bigr],
\end{align}
with the Bessel functions $K_{0,1}$, $N_1$, and $J_1$ and the Feynman parameters $z_l$ and $\bar {z}_l=1-z_l$.
\begin{table}[htbp]
\centering
\caption{The internal gluon \(t_{A,B}\) and quark \(t_{C,D}\) for each diagram in Eq.~(\ref{eq:FG}).}
\label{tab:tt}
\renewcommand{\arraystretch}{1.4}
\begin{tabular}{lcccc}
\hline
\(\xi\) & \(t_A\) & \(t_B\) & \(t_C\) & \(t_D\) \\ \hline
\(a\) & \(x_3 x'_3 f^+ m_1^2\) & \((1 - x_1)(1 - x'_1) f^+ m_1^2\) & \((1 - x_1) x'_3 f^+ m_1^2\) & \((1 - x'_1) f^+ m_1^2\) \\
\(b\) & \(x_3 x'_3 f^+ m_1^2\) & \((1 - x_1)(1 - x'_1) f^+ m_1^2\) & \((1 - x'_1) x_3 f^+ m_1^2\) & \((1 - x'_1) f^+ m_1^2\) \\
\(c\) & \(x_3 x'_3 f^+ m_1^2\) & \(x_2 x'_2 f^+ m_1^2\) & \([x_2 + (1 - x_2) x'_3 f^+] m_1^2\) & \((1 - x'_1) f^+ m_1^2\) \\
\(d\) & \(x_3 x'_3 f^+ m_1^2\) & \(x_2 x'_2 f^+ m_1^2\) & \(x_3 (1 - x'_2) f^+ m_1^2\) & \([x_3 + x'_2 (1 - x_3) f^+] m_1^2\) \\
\(e\) & \(x_3 x'_3 f^+ m_1^2\) & \((1 - x_1)(1 - x'_1) f^+ m_1^2\) & \((1 - x_1) x'_3 f^+ m_1^2\) & \((1 - x_1) f^+ m_1^2\) \\
\(f\) & \(x_3 x'_3 f^+ m_1^2\) & \((1 - x_1)(1 - x'_1) f^+ m_1^2\) & \((1 - x'_1) x_3 f^+ m_1^2\) & \((1 - x_1) f^+ m_1^2\) \\
\(g\) & \(x_3 x'_3 f^+ m_1^2\) & \(x_2 x'_2 f^+ m_1^2\) & \( (1 - x_1) f^+ m_1^2\) & \((1 - x'_3) x_2 f^+ m_1^2\) \\
\hline
\end{tabular}
\end{table}

\begin{table}[htbp]
\centering
\caption{The expressions of \(\Omega_\xi\) in Eq.~(\ref{eq:FG}).}
\label{tab:ome}
\renewcommand{\arraystretch}{1.4}
\begin{tabular}{lc}
\hline
\(\xi\) & \(\Omega_\xi\) \\
\hline
\(a\) & \(K_0(\sqrt{t_A}|\mathbf{b}_2 - \mathbf{b}_3|)K_0(\sqrt{t_B}|\mathbf{b}_3 - \mathbf{b}'_2 + \mathbf{b}'_3|)K_0(\sqrt{t_C}|\mathbf{b}_2 - \mathbf{b}_3 + \mathbf{b}'_2 - \mathbf{b}'_3|)K_0(\sqrt{t_D}|\mathbf{b}_3 + \mathbf{b}'_3|)\) \\
\(b\) & \(K_0(\sqrt{t_A}|\mathbf{b}'_2 - \mathbf{b}'_3|)K_0(\sqrt{t_B}|\mathbf{b}_2|)K_0(\sqrt{t_C}|\mathbf{b}_2 - \mathbf{b}_3 + \mathbf{b}'_2 - \mathbf{b}'_3|)K_0(\sqrt{t_D}|\mathbf{b}_3 + \mathbf{b}'_3|)\) \\
\(c\) & \(K_0(\sqrt{t_A}|\mathbf{b}_3|)h_2(|\mathbf{b}'_2|,|\mathbf{b}_2 + \mathbf{b}'_2|,t_B,t_C,t_D)\delta^2(\mathbf{b}_2 - \mathbf{b}_3 + \mathbf{b}'_2 - \mathbf{b}'_3)\) \\
\(d\) & \(K_0(\sqrt{t_A}|\mathbf{b}_3 - \mathbf{b}_2 - \mathbf{b}'_2|)K_0(\sqrt{t_B}|\mathbf{b}_2|)h_1(|\mathbf{b}_2 + \mathbf{b}'_2|,t_C,t_D)\delta^2(\mathbf{b}_2 - \mathbf{b}_3 + \mathbf{b}'_2 - \mathbf{b}'_3)\) \\
\(e\) & \(K_0(\sqrt{t_A}|\mathbf{b}_2 - \mathbf{b}_3|)K_0(\sqrt{t_B}|\mathbf{b}'_2|)K_0(\sqrt{t_C}|\mathbf{b}_2 - \mathbf{b}_3 + \mathbf{b}'_2 - \mathbf{b}'_3|)K_0(\sqrt{t_D}|\mathbf{b}_3 + \mathbf{b}'_3|)\) \\
\(f\) & \(K_0(\sqrt{t_A}|\mathbf{b}'_2 - \mathbf{b}'_3|)K_0(\sqrt{t_B}|\mathbf{b}_2 - \mathbf{b}_3 - \mathbf{b}'_3|)K_0(\sqrt{t_C}|\mathbf{b}_2 - \mathbf{b}_3 + \mathbf{b}'_2 - \mathbf{b}'_3|)K_0(\sqrt{t_D}|\mathbf{b}_3 + \mathbf{b}'_3|)\) \\
\(g\) & \(K_0(\sqrt{t_B}|\mathbf{b}'_2|)h_2(|\mathbf{b}_3|,|\mathbf{b}_2 + \mathbf{b}'_2|,t_A,t_C,t_D)\delta^2(\mathbf{b}_2 - \mathbf{b}_3 + \mathbf{b}'_2 - \mathbf{b}'_3)\) \\
\hline
\end{tabular}
\end{table}

The formulas of $ H^{\mathcal F_j}_\xi(x_i,x'_i)$ for the vector and tensor form factors from the Feynman diagrams $\xi=a-g$ are as follows:
\begin{align*}
H^{F_1}_a(x_i,x'_i)&= \frac{2 m_1^2}{(r-1)(r+1)^2} \Big( 2 m_1 r^4 \mathcal{Y} \phi_{3 s} (x'_1-1) x'_3 \\
& \quad + r^3 \Big( (x_1-1) x'_1 \big( \phi_2 (-(-\mathcal{A}+\mathcal{T}+\mathcal{V})) - 2 M \mathcal{Y} \phi_{3 s} \big) + 2 M \mathcal{Y} \phi_{3 s} x'_3 \Big) \\
& \quad + r^2 \Big( 2 M \mathcal{Y} \phi_{3 s} (-x'_3+x_1-1) + (x_1-1) x'_1 \big( \mathcal{V} (\phi_2-2 \phi_{3 s}) - \mathcal{A} (2 \phi_{3 s}+\phi_2) \big) \\
& \quad\qquad + 2 \mathcal{A} \phi_{3 s} x'_3 + 2 \mathcal{V} \phi_{3 s} x'_3 - \mathcal{T} \phi_4 x'_3 x'_1 + \mathcal{T} \big( \phi_4 x'_3+(x_1-1) \phi_2 \big) \Big) \\
& \quad - r x'_3 \big( \mathcal{A} (2 \phi_{3 s}-\phi_4) + \mathcal{V} (2 \phi_{3 s}+\phi_4) + \mathcal{T} \phi_4 \big) \\
& \quad + 2 r (x_1-1) (\mathcal{A}+\mathcal{V}) \phi_{3 s} x'_1 + \phi_4 x'_3 (-\mathcal{A}+\mathcal{T}+\mathcal{V}) \Big),
\end{align*}
\begin{align*}
H^{F_2}_a(x_i,x'_i)&= 0,
\end{align*}
\begin{align*}
H^{F_3}_a(x_i,x'_i)&=  -\frac{4m_1^2r}{(r^2-1)^2} \Bigg(  2m_1r^4\mathcal{Y}\phi_{3s}(x'_1-1)x'_3 \\
& + r^2 \bigg( x'_1 \Big( \mathcal{T}((x_1-1)\phi_2-\phi_4x'_3) - 2(x_1-1)(\mathcal{A}\phi_2 - M\mathcal{Y}\phi_{3s} - \mathcal{V}\phi_2) \Big) \\
& \qquad + 2M\mathcal{Y}\phi_{3s}(-2x'_3+x_1-1) + \mathcal{T}(\phi_4x'_3+(x_1-1)\phi_2) \bigg) \\
& + 4r(\mathcal{A}+\mathcal{V})\phi_{3s}((x_1-1)x'_1-x'_3) + 2\phi_4x'_3(-\mathcal{A}+\mathcal{T}+\mathcal{V}) \Bigg),
\end{align*}
\begin{align*}
H^{F_4}_a(x_i,x'_i)&= \frac{2 m_1^2 \left(x'_1-1\right)}{r-1} \left( 2 m_1 r^3 \mathcal{Y} \phi_{3 s} x'_3 - r \mathcal{T} \phi_4 x'_3  - r \left(x_1-1\right) \phi_2 (\mathcal{A}-\mathcal{V}) + 2 \left(x_1-1\right) (\mathcal{A}+\mathcal{V}) \phi_{3 s} \right),
\end{align*}
\begin{align*}
H^{F^T_1}_a(x_i,x'_i)&= \frac{2 m_1^3}{r+1} \Bigg( r^2 \bigg( x'_1 \Big( 2 m_1 (x_1-1) \mathcal{Y} \phi_{3s} + \mathcal{A} (-2 \phi_{3s} x'_3 - x_1 \phi_2 + \phi_2) \\
& \qquad + \mathcal{V} ((x_1-1) \phi_2 - 2 \phi_{3s} x'_3) + \mathcal{T} (x_1-1) \phi_2 \Big) + 2 \phi_{3s} x'_3 (\mathcal{A} - m_1 \mathcal{Y} + \mathcal{V}) \bigg) \\
& \qquad + r \bigg( -2 m_1 (x_1-1) \mathcal{Y} \phi_{3s} (x'_1-1) \\
& \qquad + \mathcal{A} \Big( 2 (x_1-1) \phi_{3s} x'_1 + (\phi_4 - 2 \phi_{3s}) x'_3 - \phi_4 x'_3 x'_1 \Big) \\
& \qquad + \mathcal{V} \Big( 2 (x_1-1) \phi_{3s} x'_1 - 2 \phi_{3s} x'_3 + \phi_4 (x'_1-1) x'_3 \Big) - \mathcal{T} (x_1-1) \phi_2 (x'_1-1) \bigg) \\
& \qquad + \phi_4 x'_3 (-\mathcal{A} + \mathcal{T} + \mathcal{V}) \Bigg),
\end{align*}
\begin{align*}
H^{F^T_2}_a(x_i,x'_i)&=  \frac{2 m_1^3}{(r-1)^2 (r+1)} \Bigg(
 \quad r^3 \Big( x'_1 \big( -2 m_1 (x_1-1) \mathcal{Y} \phi_{3s} + \mathcal{A} ((x_1-1)\phi_2 - 2\phi_{3s} x'_3) \\
& \qquad + \mathcal{V} (-2\phi_{3s} x'_3 - x_1\phi_2 + \phi_2) - \mathcal{T} (x_1-1)\phi_2 \big)  + 2\phi_{3s} x'_3 (\mathcal{A} + m_1 \mathcal{Y} + \mathcal{V}) \Big) \\
& \quad + r^2 \Big( -2 m_1 \mathcal{Y} \phi_{3s} ((x_1-1)x'_1 - x'_3) \\
& \qquad + \mathcal{A} (2\phi_{3s} (-x_1 x'_1 + x'_1 + x'_3) - \phi_4 (x'_1-1)x'_3 + (x_1-1)\phi_2) \\
& \qquad + \mathcal{V} (-2 x_1 \phi_{3s} x'_1 + 2 \phi_{3s} x'_1 + 2 \phi_{3s} x'_3 + \phi_4 (x'_1-1)x'_3 - x_1 \phi_2 + \phi_2) \\
& \qquad - \mathcal{T} (x_1-1)\phi_2 x'_1 \Big)+ r \Big( \mathcal{A} (2\phi_{3s} (x'_3 - x_1 + 1) + \phi_4 x'_3) \\
& \quad + \mathcal{V} (2\phi_{3s} (x'_3 - x_1 + 1) - \phi_4 x'_3) - \mathcal{T} \phi_4 x'_3 \Big) - \phi_4 x'_3 (-\mathcal{A} + \mathcal{T} + \mathcal{V}) \Bigg),
\end{align*}
\begin{align*}
H^{F^T_3}_a(x_i,x'_i)&=-\frac{2 m_1^3 r}{(r-1)^2 (r+1)} \Bigg[ r^3 \bigg( x'_1 \Big( 2 m_1 (x_1-1) \mathcal{Y} \phi _{3 s} + \mathcal{A} \big(-2 \phi _{3 s} x'_3 - x_1 \phi _2 + \phi _2\big) \\
&\qquad + \mathcal{V} \big((x_1-1) \phi _2 - 2 \phi _{3 s} x'_3\big) + \mathcal{T} (x_1-1) \phi _2 \Big) + 2 \phi _{3 s} x'_3 \big(\mathcal{A} - m_1 \mathcal{Y} + \mathcal{V}\big) \bigg) \\
&\qquad + r^2 \bigg( -6 m_1 \mathcal{Y} \phi _{3 s} \big((x_1-1) x'_1 - x'_3\big) + \mathcal{A} \Big(-6 \phi _{3 s} x'_3 + 2 \phi _{3 s} x'_1 (2 x'_3 + x_1 - 1) \\
&\qquad + (x_1-1) \phi _2 (2 x'_1+1) - \phi _4 (x'_1-1) x'_3\Big) + \mathcal{V} \Big(-6 \phi _{3 s} x'_3 + 2 \phi _{3 s} x'_1 (2 x'_3 + x_1 - 1) \\
&\qquad - (x_1-1) \phi _2 (2 x'_1+1) + \phi _4 (x'_1-1) x'_3\Big) - 3 \mathcal{T} (x_1-1) \phi _2 x'_1 \bigg) \\
&\qquad + r \bigg( 4 m_1 (x_1-1) \mathcal{Y} \phi _{3 s} (x'_1-1) + \mathcal{A} \Big(\phi _4 (2 x'_1-3) x'_3 - 2 \phi _{3 s} \big((x_1-1) (2 x'_1+1) \\
&\qquad + (2 x'_1-5) x'_3\big)\Big) + \mathcal{V} \Big(\phi _4 (3-2 x'_1) x'_3 - 2 \phi _{3 s} \big((x_1-1) (2 x'_1+1) + (2 x'_1-5) x'_3\big)\Big) \\
&\qquad + \mathcal{T} \big(2 (x_1-1) \phi _2 (x'_1-1) + \phi _4 x'_3\big) \bigg) - 4 m_1 (x_1-1) \mathcal{Y} \phi _{3 s} (x'_1-1) \\
&\qquad - \mathcal{A} \phi _4 (2 x'_1-5) x'_3 + \mathcal{T} \big(-2 (x_1-1) \phi _2 (x'_1-1) - 3 \phi _4 x'_3\big) \\
&\qquad + \mathcal{V} \phi _4 (2 x'_1-5) x'_3 \Bigg],
\end{align*}
\begin{align*}
H^{F^T_4}_a(x_i,x'_i)&=-2 m_1^3 (r+1) (x'_1-1) \Big( 2 m_1 (x_1-1) \mathcal{Y} \phi_{3s} + \mathcal{A} x'_3 (2 r \phi_{3s} + \phi_4) \\
&\qquad + \mathcal{V} x'_3 (2 r \phi_{3s} - \phi_4) + \mathcal{T} (x_1-1) \phi_2 \Big),
\end{align*}
\begin{align*}
H^{F_1}_b(x_i,x'_i)&=\frac{2 m_1^2}{(r-1)(r+1)^2}
\Bigl[ r^3 \phi_2 (x'_1-1) (-(-\mathcal{A}+\mathcal{T}+\mathcal{V})) \\
&\qquad + r^2 (x'_1-1)
\bigl(-\mathcal{A}(\phi_4(x'_1-1)+\phi_2)
+\mathcal{V}(\phi_4(x'_1-1)+\phi_2)
-\mathcal{T}(x_3-1)\phi_2\bigr) \\
&\qquad - r x_3 \phi_4 x'_1 (-\mathcal{A}+\mathcal{T}+\mathcal{V})
+x_3 \phi_4 (-\mathcal{A}+\mathcal{T}+\mathcal{V}) \Bigr],
\end{align*}
\begin{align*}
H^{F_2}_b(x_i,x'_i)=0,
\end{align*}
\begin{align*}
H^{F_3}_b(x_i,x'_i)&= \frac{4 m_1^2 r}{\left(r^2-1\right)^2}
\Bigl[
  r^2 \left(x'_1-1\right)
  \Bigl(
    \mathcal{A} \left(\phi_4 \left(x'_1-1\right)+2\phi_2\right)
    + \mathcal{V} \left(-\phi_4 x'_1-2\phi_2+\phi_4\right)
    + \mathcal{T} \left(x_3-2\right)\phi_2
  \Bigr) \\
&\qquad
  - x_3 \phi_4 \left(x'_1+1\right)
  \left(-\mathcal{A}+\mathcal{T}+\mathcal{V}\right)
\Bigr],
\end{align*}
\begin{align*}
H^{F_4}_b(x_i,x'_i)&=
-\frac{2 m_1^2 r \left(x'_1-1\right) \left(\phi _4 (\mathcal{A}-\mathcal{V}) \left(x'_1-1\right)+\mathcal{T} x_3 \phi _2\right)}{r-1},
\end{align*}
\begin{align*}
H^{F^T_1}_b(x_i,x'_i)&=
\frac{2 m_1^3}{r+1}\Bigl(r^2 \phi_2 (x'_1-1)(-\mathcal{A}+\mathcal{T}+\mathcal{V})
+ r (x'_1-1)\bigl(x_3 \phi_2 (\mathcal{V}-\mathcal{A})-\mathcal{T} \phi_4 (x'_1-1)\bigr)\\
&+ x_3 \phi_4 x'_1 (-\mathcal{A}+\mathcal{T}+\mathcal{V})\Bigr),
\end{align*}
\begin{align*}
H^{F^T_2}_b(x_i,x'_i)&=
\frac{2 m_1^3}{(r-1)^2 (r+1)}\Bigl(
r^3 \phi_2 (x'_1-1)\bigl(-(-\mathcal{A}+\mathcal{T}+\mathcal{V})\bigr)\\
& - r^2 (x'_1-1)\Bigl(\mathcal{T}\bigl(\phi_4 (x'_1-1)+\phi_2\bigr)
+ (x_3-1)\phi_2(\mathcal{A}-\mathcal{V})\Bigr)\\
& - r x_3 \phi_4 x'_1 (-\mathcal{A}+\mathcal{T}+\mathcal{V})
- x_3 \phi_4 (-\mathcal{A}+\mathcal{T}+\mathcal{V})\Bigr),
\end{align*}
\begin{align*}
H^{F^T_3}_b(x_i,x'_i)&=
\frac{2 m_1^3 r}{(r-1)^2(r+1)}\Bigl(
 r^3 \phi_2 (x'_1-1)\bigl(-(-\mathcal{A}+\mathcal{T}+\mathcal{V})\bigr)\\
&+ r^2 (x'_1-1)\Bigl(\mathcal{T}\bigl(\phi_4(x'_1-1)+3\phi_2\bigr)+(x_3-3)\phi_2(\mathcal{A}-\mathcal{V})\Bigr)\\
&- r x_3(\mathcal{A}-\mathcal{V})\bigl(2\phi_2(x'_1-1)-\phi_4 x'_1\bigr)
- r\mathcal{T}\phi_4\bigl(x'_1(2x'_1+x_3-4)+2\bigr)\\
&+ x_3(\mathcal{A}-\mathcal{V})\bigl(2\phi_2(x'_1-1)-\phi_4(2x'_1+1)\bigr)
+ \mathcal{T}\phi_4\bigl(2x'_1(x'_1+x_3-2)+x_3+2\bigr)\Bigr),
\end{align*}
\begin{align*}
H^{F^T_4}_b(x_i,x'_i)&=
-2 m_1^3 (r+1) \left(1-x'_1\right) \left(x_3 \phi _2 (\mathcal{V}-\mathcal{A})-\mathcal{T} \phi _4 \left(x'_1-1\right)\right),
\end{align*}
\begin{align*}
H^{F_1}_c(x_i,x'_i)&=-\frac{2 m_1^2}{(r-1)(r+1)^2}\Bigl(
m_1 r^4 \mathcal{Y}\Bigl(\phi_{3a}(x'_1-1)(x'_3-1)+\phi_{3s}(x'_3 x'_1+x'_1+x'_3-1)\Bigr)\\
&+ r^3\Bigl(x'_1\bigl(m_1(-\mathcal{Y})\bigl((x_1+x_3)(\phi_{3a}-\phi_{3s})+2\phi_{3s}\bigr)
-\mathcal{A}\phi_4(x'_3-1)\\
&\qquad\qquad+\mathcal{T}\bigl(\phi_4(x'_3-1)+(x_1+x_3-1)\phi_2\bigr)+\mathcal{V}\phi_4(x'_3-1)\bigr)\\
&\qquad\qquad+m_1\mathcal{Y}(x'_3-1)(\phi_{3a}-\phi_{3s})-\mathcal{T}\phi_2 x'_3\Bigr)\\
&- r^2\Bigl(x'_3\bigl(m_1\mathcal{Y}(\phi_{3a}+\phi_{3s})+\mathcal{A}(-\phi_{3a}+\phi_{3s}+\phi_2)-\mathcal{V}(\phi_{3a}-\phi_{3s}+\phi_2)+\mathcal{T}\phi_4(x'_1+1)\bigr)\\
&\qquad\qquad+m_1(-\mathcal{Y})\bigl((x_1+x_3+1)\phi_{3a}+(x_1+x_3-1)\phi_{3s}\bigr)\\
&\qquad\qquad+\mathcal{A}\bigl((x_1+x_3)\phi_{3a}x'_1+\phi_{3a}+\phi_{3s}((x_1+x_3)x'_1-1)+\phi_4 x'_1\bigr)\\
&\qquad\qquad+\mathcal{V}\bigl((x_1+x_3)\phi_{3a}x'_1+\phi_{3a}+\phi_{3s}((x_1+x_3)x'_1-1)-\phi_4 x'_1\bigr)\\
&\qquad\qquad+\mathcal{T}\bigl(\phi_2((x_1+x_3)x'_1-1)-\phi_4\bigr)\Bigr)\\
&+ r\Bigl(\mathcal{A}\bigl(\phi_{3a}((x_1+x_3)x'_1-x'_3+1)+\phi_{3s}((x_1+x_3)x'_1+x'_3-1)-(x_1+x_3-1)\phi_4 x'_1+\phi_2\bigr)\\
&\qquad\qquad+\mathcal{V}\bigl(\phi_{3a}((x_1+x_3)x'_1-x'_3+1)+\phi_{3s}((x_1+x_3)x'_1+x'_3-1)+(x_1+x_3-1)\phi_4 x'_1\\
&\qquad\qquad-\phi_2\bigr)-2m_1(x_1+x_3-1)\mathcal{Y}\phi_{3s}+\mathcal{T}(-\phi_4 x'_3-2x_1\phi_2-2x_3\phi_2+\phi_2)\Bigr)\\
&+ \mathcal{T}\phi_4+\mathcal{T}\phi_4 x'_3-\mathcal{A}x_1\phi_2-\mathcal{A}x_3\phi_2+\mathcal{T}x_1\phi_2+\mathcal{T}x_3\phi_2-\mathcal{T}x_1\phi_4-\mathcal{T}x_3\phi_4+\mathcal{V}(x_1+x_3)\phi_2\Bigr),
\end{align*}
\begin{align*}
H^{F_2}_c(x_i,x'_i)&=0,
\end{align*}
\begin{align*}
H^{F_3}_c(x_i,x'_i)&=\frac{4 m_1^2 r}{(r^2-1)^2}\Bigl(
 m_1 \mathcal{Y}\Bigl(r^4\bigl(\phi_{3a}(x'_1-1)(x'_3-1)+\phi_{3s}(x'_3 x'_1+x'_1+x'_3-1)\bigr)\\
&\qquad\qquad +r^2\bigl((x_2+1)\phi_{3s}(x'_1-1)-\phi_{3a}((x_2-1)x'_1+2x'_3+x_2-3)\bigr)
-2x_2\phi_{3s}\Bigr)\\
&+ \mathcal{A}\Bigl(-2r\phi_{3a}\bigl((x_2-1)x'_1+x'_3-1\bigr)
+\phi_4 x'_1\bigl(r^2(x'_3-2)-x_2\bigr)
+\phi_2\bigl(r^2(-x'_3)+x_2-2\bigr)\\
&\qquad\qquad +2r\phi_{3s}\bigl(-x_2 x'_1+x'_1+x'_3-1\bigr)\Bigr)\\
&+ \mathcal{V}\Bigl(-2r\phi_{3a}\bigl((x_2-1)x'_1+x'_3-1\bigr)
+\phi_4 x'_1\bigl(x_2-r^2(x'_3-2)\bigr)
+\phi_2\bigl(r^2 x'_3-x_2+2\bigr)\\
&\qquad\qquad +2r\phi_{3s}\bigl(-x_2 x'_1+x'_1+x'_3-1\bigr)\Bigr)\\
&+ \mathcal{T}\Bigl(\phi_2\bigl(r^2(2x_2 x'_1-x'_1+x'_3+1)-3x_2+2\bigr)
+\phi_4\bigl(r^2(-2x'_3 x'_1+x'_1-x'_3+1)+2x'_3+x_2\bigr)\Bigr)\Bigr),
\end{align*}
\begin{align*}
H^{F_4}_c(x_i,x'_i)&=-\frac{2 m_1^2}{r-1}\Bigl(
 -\mathcal{A}\phi_{3a}
+m_1 r^3\mathcal{Y}\bigl(\phi_{3a}(x'_1-1)(x'_3-1)+\phi_{3s}(x'_3 x'_1+x'_1+x'_3-1)\bigr)\\
&- x_2\Bigl(\mathcal{A}\bigl(\phi_{3a}(x'_1-1)-(r+1)\phi_2+\phi_{3s}x'_1+\phi_{3s}\bigr)
+\mathcal{V}\bigl(\phi_{3a}x'_1-\phi_{3a}+r\phi_2+\phi_{3s}x'_1+\phi_{3s}+\phi_2\bigr)\\
&\qquad\qquad -2m_1\mathcal{Y}\phi_{3s}-\mathcal{T}\phi_2(r x'_1+1)\Bigr)\\
&- \mathcal{V}\phi_{3a}+\mathcal{A}\phi_{3a}x'_1+\mathcal{V}\phi_{3a}x'_1
+r\Bigl(-\mathcal{A}\bigl(2\phi_{3s}x'_3+\phi_4(x'_1+x'_3-1)\bigr)\\
&\qquad\qquad +\mathcal{V}\bigl(\phi_4(x'_1+x'_3-1)-2\phi_{3s}x'_3\bigr)
-\mathcal{T}\bigl(\phi_2(x'_1-1)+\phi_4 x'_1 x'_3\bigr)\Bigr)\\
&- \mathcal{A}\phi_{3s}-\mathcal{V}\phi_{3s}+\mathcal{A}\phi_{3s}x'_1+\mathcal{V}\phi_{3s}x'_1
-\mathcal{A}\phi_4 x'_3-\mathcal{T}\phi_4 x'_3+\mathcal{V}\phi_4 x'_3\Bigr)
\end{align*}
\begin{align*}
H^{F^T_1}_c(x_i,x'_i)&=\frac{2 m_1^3}{r+1}\Bigl(
 m_1 r \mathcal{Y}\Bigl(
\phi_{3a}\bigl(r((x_2-1)x'_1+x'_3-1)+x_2(-x'_1)+x'_1+x_2-1\bigr)\\
&\qquad\qquad
+\phi_{3s}\bigl(r((x_2-1)x'_1+x'_3+1)+x'_1-x_2(x'_1+1)-1\bigr)\Bigr)\\
&+ \mathcal{A}\Bigl(
r\Bigl(\phi_{3a}\bigl(r(x'_1-1)(x'_3-1)+(x_2-1)x'_1+x'_3-1\bigr)\\
&\qquad\qquad
+\phi_{3s}\bigl(r(x'_3 x'_1+x'_1+x'_3-1)-(x_2+1)x'_1-x'_3+1\bigr)
+\phi_4 x'_1(r(-x'_3)+r+x'_3)\Bigr)\\
&\qquad\qquad
+r\phi_2\bigl((r-1)x_2 x'_1+r x'_3+x'_1-1\bigr)-x_2\phi_2+\phi_2\Bigr)\\
&- \mathcal{V}\Bigl(
r\Bigl(-\phi_{3a}\bigl(r(x'_1-1)(x'_3-1)+(x_2-1)x'_1+x'_3-1\bigr)\\
&\qquad\qquad
+\phi_{3s}\bigl(-r(x'_3 x'_1+x'_1+x'_3-1)+x_2 x'_1+x'_1+x'_3-1\bigr)
+\phi_4 x'_1(r(-x'_3)+r+x'_3)\Bigr)\\
&\qquad\qquad
+r\phi_2\bigl((r-1)x_2 x'_1+r x'_3+x'_1-1\bigr)-x_2\phi_2+\phi_2\Bigr)\\
&- \mathcal{T}\Bigl(
\phi_4\bigl(r^2(x'_1-x'_1 x'_3)-r(x'_1+x'_3-1)+x_2 x'_1+x'_3\bigr)
+(r-1)x_2\phi_2+\phi_2\Bigr)\Bigr),
\end{align*}
\begin{align*}
H^{F^T_2}_c(x_i,x'_i)&=-\frac{2 m_1^3}{(r-1)^2(r+1)}\Bigl(
 m_1(r+1)r^2\mathcal{Y}\Bigl(
\phi_{3a}\bigl((x_2-1)x'_1+x'_3-1\bigr)
+\phi_{3s}\bigl((x_2-1)x'_1-x'_3+1\bigr)\Bigr)\\
&+ \mathcal{A}\Bigl(
r^3\Bigl(-\bigl(\phi_{3a}(x'_1-1)(x'_3-1)+\phi_{3s}(x'_3 x'_1+x'_1+x'_3-1)+\phi_4 x'_1(x'_3-1)\bigr)\Bigr)\\
&\qquad
+r^2\Bigl(\phi_{3a}\bigl((x_2-1)x'_1+x'_3-1\bigr)-\phi_{3s}(x_2 x'_1+x'_1+x'_3)+\phi_{3s}
+\phi_4(-(x'_1+1))x'_3+\phi_4\Bigr)\\
&\qquad
+r\bigl(\phi_{3a}(x'_3+x_2-2)+\phi_{3s}(x'_3+x_2)+\phi_4 x'_3\bigr)
+\phi_2\bigl(r(r((r x_2+x_2-1)x'_1+r x'_3+1)\\
&\qquad -2x_2+1)-x_2+1\bigr)
+2x_2\phi_{3s}+\phi_4(x'_3+x_2)\Bigr)\\
&- \mathcal{V}\Bigl(
r^3\bigl(\phi_{3a}(x'_1-1)(x'_3-1)+\phi_{3s}(x'_3 x'_1+x'_1+x'_3-1)-\phi_4 x'_1(x'_3-1)\bigr)\\
&\qquad
+r^2\bigl(\phi_{3a}(-x_2 x'_1+x'_1-x'_3+1)+\phi_{3s}(x_2 x'_1+x'_1+x'_3-1)+\phi_4(-(x'_1+1))x'_3+\phi_4\bigr)\\
&\qquad
-r\bigl(\phi_{3a}(x'_3+x_2-2)+\phi_{3s}(x'_3+x_2)-\phi_4 x'_3\bigr)
+\phi_2\bigl(r(r((r x_2+x_2-1)x'_1+r x'_3+1)\\
&\qquad -2x_2+1) -x_2+1\bigr)
-2x_2\phi_{3s}+\phi_4(x'_3+x_2)\Bigr)\\
&- \mathcal{T}\Bigl(
\phi_2(r^2 x'_3+r-x_2+1)+r\phi_4 x'_1\bigl(r(r(-x'_3)+r+1)+x_2\bigr)\Bigr)\Bigr),
\end{align*}
\begin{align*}
H^{F^T_3}_c(x_i,x'_i)&=-\frac{2 r m_1^3}{(r-1)^2(r+1)}\Bigl(
\mathcal{Y} m_1\Bigl(
\phi_{3a}\Bigl(((x_2-1)x'_1+x'_3-1)r^3-3((x_2-1)x'_1+x'_3-1)r^2
\\
&\qquad\qquad +2(x_2-1)(x'_1-1)r
+2(-x'_1 x_2+x_2+x'_1-1)\Bigr)
+\phi_{3s}\Bigl(((x_2-1)x'_1+3x'_3+1)r^3\\
&\qquad\qquad
-(3(x_2-1)x'_1+x'_3+3)r^2+2(x_2+(x_2-1)x'_1+1)r
-2(x_2+(x_2-1)x'_1+1)\Bigr)\Bigr)\\
&+ \mathcal{T}\Bigl(
\phi_4\bigl(x'_1(x'_3-1)r^3+x'_1(3-2x'_3)r^2-((x_2+2)x'_1+4x'_3-2)r\\
&\qquad\qquad
+2(x_2 x'_1+x'_1+2x'_3-1)\bigr)
+\phi_2\bigl(-5x_2+r(4x_2+r x'_3-1)+3\bigr)\Bigr)\\
&+ \mathcal{A}\Bigl(
\bigl(\phi_{3a}(x'_1-1)(x'_3-1)-\phi_4 x'_1(x'_3-1)+\phi_{3s}(x'_3 x'_1+x'_1+x'_3-1)\bigr)r^3\\
&\qquad
+\bigl(\phi_{3a}(x_2 x'_1-2x'_3 x'_1+x'_1+3x'_3-3)+\phi_4(3x'_3 x'_1-2x'_1+x'_3-1)\\
&\qquad\qquad
-\phi_{3s}(3(x'_3-1)+x'_1(x_2+2x'_3+3))\bigr)r^2\\
&\qquad
-\bigl(\phi_4(2x'_1+1)x'_3+\phi_{3a}(2x'_1 x_2+x_2-2x'_1 x'_3+5x'_3-6)\\
&\qquad\qquad
+\phi_{3s}(x_2-3x'_3-2x'_1(x_2+x'_3+2)+4)\bigr)r-2x_2\phi_{3s}\\
&\qquad
-\phi_4(x_2-2x'_1 x'_3+x'_3)
+\phi_2\bigl((x_2 x'_1+x'_3)r^3+(-3x_2 x'_1+x'_1-2x'_3-1)r^2\\
&\qquad\qquad
+(2(x_2-1)x'_1+3)r+3x_2-2x_2 x'_1+2x'_1-5\bigr)\Bigr)\\
&+ \mathcal{V}\Bigl(
\bigl(\phi_{3a}(x'_1-1)(x'_3-1)+\phi_4 x'_1(x'_3-1)+\phi_{3s}(x'_3 x'_1+x'_1+x'_3-1)\bigr)r^3\\
&\qquad
+\bigl(-(3x'_3 x'_1-2x'_1+x'_3)\phi_4+\phi_4+\phi_{3a}(x_2 x'_1-2x'_3 x'_1+x'_1+3x'_3-3)\\
&\qquad\qquad
-\phi_{3s}(3(x'_3-1)+x'_1(x_2+2x'_3+3))\bigr)r^2\\
&\qquad
+\bigl(\phi_4(2x'_1+1)x'_3-\phi_{3a}(2x'_1 x_2+x_2-2x'_1 x'_3+5x'_3-6)\\
&\qquad\qquad
+\phi_{3s}(-x_2+3x'_3+2x'_1(x_2+x'_3+2)-4)\bigr)r-2x_2\phi_{3s}\\
&\qquad
+\phi_4(x_2-2x'_1 x'_3+x'_3)
-\phi_2\bigl((x_2 x'_1+x'_3)r^3+(-3x_2 x'_1+x'_1-2x'_3-1)r^2\\
&\qquad\qquad
+(2(x_2-1)x'_1+3)r+3x_2-2x_2 x'_1+2x'_1-5\bigr)\Bigr)\Bigr),
\end{align*}
\begin{align*}
H^{F^T_4}_c(x_i,x'_i)&=-2 m_1^3 (r+1)\Bigl(
m_1 \mathcal{Y}\Bigl((x_2-1)\phi_{3a}(x'_1-1)+\phi_{3s}\bigl((x_2-1)x'_1+x_2+1\bigr)\Bigr)\\
&
+\mathcal{A}\Bigl(-r\bigl(\phi_{3a}(x'_1-1)(x'_3-1)+\phi_{3s}(x'_3 x'_1+x'_1+x'_3-1)\bigr)
+(x_2-1)\phi_2 x'_1-\phi_4 x'_1 x'_3+\phi_2\Bigr)\\
&
-\mathcal{V}\Bigl(r\phi_{3a}(x'_1-1)(x'_3-1)+r\phi_{3s}(x'_3 x'_1+x'_1+x'_3-1)
+(x_2-1)\phi_2 x'_1-\phi_4 x'_1 x'_3+\phi_2\Bigr)\\
&
+\mathcal{T}\Bigl(x_2\phi_2-\phi_4(x'_1+x'_3-1)\Bigr)\Bigr),
\end{align*}
\begin{align*}
H^{F_1}_d(x_i,x'_i)&=-\frac{2 m_1^2}{(r-1)(r+1)^2}\Bigl(
(\mathcal{A}+\mathcal{V}) \Bigl[
  \phi_{3a} \Bigl(r^3 (x'_1+x'_3)+2 r^2 x_3 (x'_1+x'_3)\\
&\qquad + r (-2 x_3 x'_1-2 x_3 x'_3+x'_1+x'_3+x_3)+x_3\Bigr)
  +(r-1)\phi_{3s}\bigl(r(r+1)(x'_1+x'_3)+x_3\bigr)\Bigr]\\
& + r \mathcal{T} \Bigl[
  r \phi_2 (x'_1+x'_3-x_3)+r \phi_4 (x'_1+x'_3)+x_3 \phi_2
\Bigr]\Bigr),
\end{align*}
\begin{align*}
H^{F_2}_d(x_i,x'_i)&=\frac{4 m_1^2 \left(r^2(x'_1+x'_3)+x_3\right)}{(r-1)^3(r+1)^2}
\Bigl( (r+1)(\mathcal{A}+\mathcal{V})
\Bigl[ \phi_{3a}\left(r^2(x'_1+x'_3)-x_3+1\right)\\
&\qquad\qquad\qquad\qquad\qquad\qquad
+ \phi_{3s}\left(r^2(x'_1+x'_3)+x_3-1\right) \Bigr] \\
&\qquad + \mathcal{T}
\Bigl[ r \phi_2\left(r^2\bigl(-(x'_1+x'_3-1)\bigr)+r-x_3+1\right)
+ \phi_4\left(r^2(x'_1+x'_3)+r+x_3\right) \Bigr] \Bigr),
\end{align*}
\begin{align*}
H^{F_3}_d(x_i,x'_i)&=-\frac{4 m_1^2 r}{(r-1)^3 (r+1)^2}\Bigl(
 r^3 \Bigl( (x')_1^2 \bigl( \mathcal{A}(\phi_{3a}+\phi_{3s})+\mathcal{V}(\phi_{3a}+\phi_{3s})-\mathcal{T}\phi_2 \bigr) \\
&\quad + x'_1 \bigl( \mathcal{A}(2\phi_{3a}x'_3-x_3\phi_{3a}+\phi_{3a}+2\phi_{3s}x'_3+x_3\phi_{3s}+\phi_{3s}) \\
&\qquad\qquad + \mathcal{V}(2\phi_{3a}x'_3-x_3\phi_{3a}+\phi_{3a}+2\phi_{3s}x'_3+x_3\phi_{3s}+\phi_{3s}) \\
&\qquad\qquad - \mathcal{T}\phi_2(2x'_3+x_3-1) \bigr) \\
&\quad + x_3 \bigl( -\mathcal{A}x'_3(\phi_{3a}-\phi_{3s})-\mathcal{V}x'_3(\phi_{3a}-\phi_{3s})-\mathcal{T}\phi_2(x'_3-1) \bigr) \\
&\quad + x'_3 \bigl( \mathcal{A}(x'_3+1)(\phi_{3a}+\phi_{3s})+\mathcal{V}(x'_3+1)(\phi_{3a}+\phi_{3s})-\mathcal{T}\phi_2(x'_3-1) \bigr) \Bigr) \\
&+ r^2 \Bigl( (\mathcal{A}+\mathcal{V})(x'_1+x'_3)\bigl(\phi_{3a}(x'_1+x'_3+3x_3-1)+\phi_{3s}(x'_1+x'_3+x_3-1)\bigr) \\
&\qquad + \mathcal{T}\bigl(\phi_4(x'_1+x'_3)(x'_1+x'_3+x_3+1)+\phi_2(2x'_1+2x'_3-x_3)\bigr) \Bigr) \\
&+ r \Bigl( x_3\bigl(\mathcal{T}(\phi_4-\phi_2(x'_1+x'_3-3))-(\mathcal{A}+\mathcal{V})(\phi_{3a}(3x'_1+3x'_3-1)-\phi_{3s}(x'_1+x'_3+1))\bigr) \\
&\qquad + 2(\mathcal{A}+\mathcal{V})(x'_1+x'_3)(\phi_{3a}-\phi_{3s})
+ x_3^2\bigl(-(\mathcal{A}(\phi_{3a}-\phi_{3s})+\mathcal{V}(\phi_{3a}-\phi_{3s})+\mathcal{T}\phi_2)\bigr) \Bigr) \\
&+ x_3\bigl((\mathcal{A}+\mathcal{V})(\phi_{3a}(x'_1+x'_3-x_3+1)+\phi_{3s}(x'_1+x'_3+x_3-3))+\mathcal{T}\phi_4(x'_1+x'_3+x_3)\bigr)
\Bigr),
\end{align*}
\begin{align*}
H^{F_4}_d(x_i,x'_i)&=-\frac{2 m_1^2 x_3}{r-1}\Bigl(
 r\Bigl(\mathcal{A}(x'_1+x'_3)(\phi_{3a}-\phi_{3s})
       +\mathcal{V}(x'_1+x'_3)(\phi_{3a}-\phi_{3s})\\
&\qquad +\mathcal{T}\phi_2(x'_1+x'_3-1)\Bigr)\\
&-(\mathcal{A}+\mathcal{V})(x'_1+x'_3-1)(\phi_{3a}+\phi_{3s})
 -\mathcal{T}\phi_4(x'_1+x'_3)\Bigr),
\end{align*}
\begin{align*}
H^{F^T_1}_d(x_i,x'_i)&=-\frac{4 m_1^3 r (x'_1+x'_3)}{r+1}\Bigl(
 r^2 (\mathcal{A}+\mathcal{V})(x'_1+x'_3)(\phi_{3a}+\phi_{3s})\\
&+ r (\mathcal{A}+\mathcal{V})(x'_1+x'_3-1)(\phi_{3a}-\phi_{3s})
+ (\mathcal{A}+\mathcal{V})(\phi_{3a}-\phi_{3s})\\
&+ r \mathcal{T}\bigl(\phi_4(x'_1+x'_3)+\phi_2\bigr)
- \mathcal{T}\phi_4(x'_1+x'_3-1)\Bigr),
\end{align*}
\begin{align*}
H^{F^T_2}_d(x_i,x'_i)&=\frac{4 m_1^3}{(r-1)^2(r+1)}\Bigl(
2 r^4(\mathcal{A}+\mathcal{V})(x'_1+x'_3)^2(\phi_{3a}+\phi_{3s})+ r^3(x'_1+x'_3)\\
&\Bigl(\mathcal{T}\bigl(2\phi_4(x'_1+x'_3)-(x_3-2)\phi_2\bigr)
-(\mathcal{A}+\mathcal{V})\bigl(\phi_{3a}(2x'_1+2x'_3-3)-2\phi_{3s}(x'_1+x'_3)+\phi_{3s}\bigr)\Bigr)\\
&+ r^2(x'_1+x'_3)\Bigl(2(\mathcal{A}+\mathcal{V})\bigl((x_3+1)\phi_{3a}+(x_3-1)\phi_{3s}\bigr)
+\mathcal{T}\bigl(\phi_4(2x'_1+2x'_3-1)-x_3\phi_2+\phi_2\bigr)\Bigr)\\
&- r(\mathcal{A}+\mathcal{V})\bigl((2x_3-1)x'_1-x'_3+x_3(2x'_3-1)\bigr)(\phi_{3a}-\phi_{3s})
+x_3(\mathcal{A}+\mathcal{V})(\phi_{3a}-\phi_{3s})\\
&+ r\mathcal{T}x_3\bigl(\phi_4(x'_1+x'_3)+\phi_2\bigr)
+\mathcal{T}x_3\phi_4(x'_1+x'_3-1)\Bigr),
\end{align*}
\begin{align*}
H^{F^T_3}_d(x_i,x'_i)&=\frac{4 m_1^3 r}{(r-1)^2(r+1)}\Bigl(
r^3(x'_1+x'_3)\Bigl(\mathcal{T}x_3\phi_2
-(\mathcal{A}+\mathcal{V})\bigl(3\phi_{3a}+\phi_{3s}(4x'_1+4x'_3-1)\bigr)\Bigr)\\
&+ r^2(x'_1+x'_3)\Bigl(\mathcal{T}\bigl(-4\phi_4 x'_1-4\phi_4 x'_3+(x_3-3)\phi_2+\phi_4\bigr)\\
&\qquad -2(\mathcal{A}+\mathcal{V})\bigl(\phi_{3a}(x'_1+x'_3+x_3-1)
+\phi_{3s}\bigl(-(x'_1+x'_3-x_3)\bigr)+\phi_{3s}\bigr)\Bigr)\\
&+ r\Bigl((x'_1+x'_3)\bigl((\mathcal{A}+\mathcal{V})(2x'_1+2x'_3-5)(\phi_{3a}-\phi_{3s})
+2\mathcal{T}\phi_4(x'_1+x'_3-1)\bigr)\\
&\qquad +x_3(\mathcal{A}+\mathcal{V})(2x'_1+2x'_3-1)(\phi_{3a}-\phi_{3s})
-\mathcal{T}x_3\bigl(\phi_4(x'_1+x'_3)+\phi_2\bigr)\Bigr)\\
&- x_3(\mathcal{A}+\mathcal{V})(\phi_{3a}-\phi_{3s})
-\mathcal{T}\phi_4(x'_1+x'_3-1)(2x'_1+2x'_3+x_3)\Bigr),
\end{align*}
\begin{align*}
H^{F^T_4}_d(x_i,x'_i)&=
-4 m_1^3 (r+1) \left(x'_1+x'_3-1\right) \left(x'_1+x'_3\right) \left(r (\mathcal{A}+\mathcal{V}) \left(\phi _{3 a}-\phi _{3 s}\right)-\mathcal{T} \phi _4\right),
\end{align*}
\begin{align*}
H^{F_1}_e(x_i,x'_i)&=-\frac{2 m_1^2 (r-x_1+1)}{(r-1)(r+1)^2}
\Bigl(2 r^2(\mathcal{A}+\mathcal{V})\phi_{3s} x'_3
+r(\mathcal{A}-\mathcal{V})\bigl(\phi_4 x'_3+(x_1-1)\phi_2\bigr)\\
&\qquad\qquad
-2(x_1-1)(\mathcal{A}+\mathcal{V})\phi_{3s}\Bigr),
\end{align*}
\begin{align*}
H^{F_2}_e(x_i,x'_i)&=\frac{4 m_1^2(r^2-x_1+1)}{(r-1)^3(r+1)}
\Bigl(2r^2(\mathcal{A}+\mathcal{V})\phi_{3s}x'_3
+r(\mathcal{A}-\mathcal{V})\bigl(\phi_4 x'_3+(x_1-1)\phi_2\bigr)\\
&\quad -2(x_1-1)(\mathcal{A}+\mathcal{V})\phi_{3s}\Bigr),
\end{align*}
\begin{align*}
H^{F_3}_e(x_i,x'_i)&=-\frac{8 m_1^2 r (r-x_1+1)}{(r-1)^3(r+1)^2}\Bigl(
 2 r^2(\mathcal{A}+\mathcal{V})\phi_{3s} x'_3
+r(\mathcal{A}-\mathcal{V})\bigl(\phi_4 x'_3+(x_1-1)\phi_2\bigr)\\
&-2(x_1-1)(\mathcal{A}+\mathcal{V})\phi_{3s}\Bigr),
\end{align*}
\begin{align*}
H^{F_4}_e(x_i,x'_i)&=0,
\end{align*}
\begin{align*}
H^{F^T_1}_e(x_i,x'_i)&= -\frac{4 m_1^3 r}{r+1}\Bigl(
 2 r^2(\mathcal{A}+\mathcal{V})\phi_{3s} x'_3
+r(\mathcal{A}-\mathcal{V})\bigl(\phi_4 x'_3+(x_1-1)\phi_2\bigr)\\
&-2(x_1-1)(\mathcal{A}+\mathcal{V})\phi_{3s}\Bigr),
\end{align*}
\begin{align*}
H^{F^T_2}_e(x_i,x'_i)&= \frac{4 m_1^3 (2r^2+r-x_1+1)}{(r-1)^2(r+1)}\Bigl(
2 r^2(\mathcal{A}+\mathcal{V})\phi_{3s} x'_3
+r(\mathcal{A}-\mathcal{V})\bigl(\phi_4 x'_3+(x_1-1)\phi_2\bigr)\\
&-2(x_1-1)(\mathcal{A}+\mathcal{V})\phi_{3s}\Bigr),
\end{align*}
\begin{align*}
H^{F^T_3}_e(x_i,x'_i)&=-\frac{4 m_1^3 r (3r-x_1+1)}{(r-1)^2(r+1)}\Bigl(
 2 r^2(\mathcal{A}+\mathcal{V})\phi_{3s} x'_3
+r(\mathcal{A}-\mathcal{V})\bigl(\phi_4 x'_3+(x_1-1)\phi_2\bigr)\\
&-2(x_1-1)(\mathcal{A}+\mathcal{V})\phi_{3s}\Bigr),
\end{align*}
\begin{align*}
H^{F^T_4}_e(x_i,x'_i)&=0,
\end{align*}
\begin{align*}
H^{F_1}_f(x_i,x'_i)&=\frac{2 m_1^2}{(r-1)(r+1)^2}\Bigl(
 r^3(x_1-1)\phi_2(x'_1-1)\bigl(-(-\mathcal{A}+\mathcal{T}+\mathcal{V})\bigr)\\
&
+r^2\bigl(x_3\phi_2(\mathcal{V}-\mathcal{A})-\mathcal{T}\phi_4(x'_1-1)\bigr)+ r(x_1-1)\bigl(\phi_4(\mathcal{A}-\mathcal{V})(x'_1-1)+\mathcal{T} x_3\phi_2\bigr)\\
&+ x_3\phi_4(-\mathcal{A}+\mathcal{T}+\mathcal{V})\Bigr),
\end{align*}
\begin{align*}
H^{F_2}_f(x_i,x'_i)&=-\frac{4 m_1^2 r}{(r-1)^3(r+1)}\Bigl(
 (\mathcal{A}-\mathcal{V})\bigl(r^2\phi_2+\phi_4\bigr)\\
&\qquad \times\bigl((x_1-1)(x'_1-1)-x_3\bigr)
+\mathcal{T}\bigl((x_1-1)\phi_2+\phi_4\bigr)\\
&\qquad \times\bigl(x_3-r^2(x'_1-1)\bigr)\Bigr),
\end{align*}
\begin{align*}
H^{F_3}_f(x_i,x'_i)&=\frac{8 m_1^2 r}{(r-1)^3(r+1)^2}\Bigl(
  r^3(x_1-1)\phi_2(x'_1-1)\bigl(-(-\mathcal{A}+\mathcal{T}+\mathcal{V})\bigr)\\
&\qquad
+r^2\bigl(x_3\phi_2(\mathcal{V}-\mathcal{A})-\mathcal{T}\phi_4(x'_1-1)\bigr)
+r(x_1-1)\bigl(\phi_4(\mathcal{A}-\mathcal{V})(x'_1-1)+\mathcal{T}x_3\phi_2\bigr)\\
&\qquad
+x_3\phi_4(-\mathcal{A}+\mathcal{T}+\mathcal{V})\Bigr),
\end{align*}
\begin{align*}
H^{F_4}_f(x_i,x'_i)&=0,
\end{align*}
\begin{align*}
H^{F^T_1}_f(x_i,x'_i)&=
\frac{4 m_1^3 \left(x_3 (-(\mathcal{A}-\mathcal{V})) \left(r^2 \phi _2+\phi _4\right)-\mathcal{T} \phi _4 \left(r^2 \left(x'_1-1\right)-x_3\right)\right)}{r+1},
\end{align*}
\begin{align*}
H^{F^T_2}_f(x_i,x'_i)&=-\frac{4 m_1^3}{(r-1)^2(r+1)}\Bigl(
 r^3\Bigl(\phi_2(\mathcal{A}-\mathcal{V})\bigl((x_1-1)(x'_1-1)-2x_3\bigr)
\\
&\qquad -\mathcal{T}\bigl((x_1-1)\phi_2+2\phi_4\bigr)(x'_1-1)\Bigr)
+r^2\bigl(x_3\phi_2(\mathcal{V}-\mathcal{A})-\mathcal{T}\phi_4(x'_1-1)\bigr)\\
&\qquad
+r\Bigl(\phi_4(\mathcal{A}-\mathcal{V})\bigl((x_1-1)(x'_1-1)-2x_3\bigr)
+\mathcal{T}x_3\bigl((x_1-1)\phi_2+2\phi_4\bigr)\Bigr)\\
&\qquad
+x_3\phi_4(-\mathcal{A}+\mathcal{T}+\mathcal{V})\Bigr),
\end{align*}
\begin{align*}
H^{F^T_3}_f(x_i,x'_i)&=\frac{4 m_1^3 r}{(r-1)^2(r+1)}\Bigl(
 r^3(x_1-1)\phi_2(x'_1-1)\bigl(-(-\mathcal{A}+\mathcal{T}+\mathcal{V})\bigr)
\\
&\qquad-3r^2\bigl(\mathcal{T}\phi_4(x'_1-1)+x_3\phi_2(\mathcal{A}-\mathcal{V})\bigr)
+r(x_1-1)\bigl(\phi_4(\mathcal{A}-\mathcal{V})(x'_1-1)+\mathcal{T}x_3\phi_2\bigr)\\
&\qquad
+3x_3\phi_4(-\mathcal{A}+\mathcal{T}+\mathcal{V})\Bigr),
\end{align*}
\begin{align*}
H^{F^T_4}_f(x_i,x'_i)&=0,
\end{align*}
\begin{align*}
H^{F_1}_g(x_i,x'_i)&= -\frac{2 m_1^2}{(r-1)(r+1)^2}\Bigl(
 r^3(x'_3-1)\Bigl(\mathcal{A}\bigl(-\phi_{3a}+\phi_{3s}+(x_1-1)\phi_2\bigr)
+\mathcal{V}\bigl(-\phi_{3a}+\phi_{3s}-x_1\phi_2+\phi_2\bigr)\Bigr)\\
&\qquad
+r^2(x'_3-1)\Bigl(\mathcal{A}\bigl((x_1-1)(\phi_{3a}-\phi_{3s})+\phi_4\bigr)
+\mathcal{V}\bigl((x_1-1)(\phi_{3a}-\phi_{3s})-\phi_4\bigr)\Bigr)\\
&\qquad
+r(x_1+x_3-1)\Bigl(\mathcal{A}\bigl(\phi_{3a}+\phi_{3s}+(x_1-1)\phi_2\bigr)\\
&\qquad\qquad
+\mathcal{V}\bigl(\phi_{3a}+\phi_{3s}-x_1\phi_2+\phi_2\bigr)\Bigr)\\
&\qquad
-(x_1+x_3-1)\Bigl(\mathcal{A}\bigl((x_1-1)(\phi_{3a}+\phi_{3s})-\phi_4\bigr)\\
&\qquad\qquad
+\mathcal{V}\bigl((x_1-1)(\phi_{3a}+\phi_{3s})+\phi_4\bigr)\Bigr)\Bigr),
\end{align*}
\begin{align*}
H^{F_2}_g(x_i,x'_i)&= -\frac{4 m_1^2}{(r-1)^3(r+1)}\Bigl(
 r^4(\mathcal{A}+\mathcal{V})(x'_3-1)(\phi_{3a}-\phi_{3s})\\
&\qquad
-r^2(\mathcal{A}+\mathcal{V})\Bigl((x_1-1)\bigl(\phi_{3a}x'_3+\phi_{3s}(-x'_3)+2\phi_{3s}\bigr)
+x_3(\phi_{3a}+\phi_{3s})\Bigr)\\
&\qquad
+(x_1-1)(x_1+x_3-1)(\mathcal{A}+\mathcal{V})(\phi_{3a}+\phi_{3s})
-r^3(\mathcal{A}-\mathcal{V})\bigl((x_1-1)\phi_2+\phi_4\bigr)(x'_3-1)\\
&\qquad
-r(x_1+x_3-1)(\mathcal{A}-\mathcal{V})\bigl((x_1-1)\phi_2+\phi_4\bigr)\Bigr),
\end{align*}
\begin{align*}
H^{F_3}_g(x_i,x'_i)&= -\frac{8 m_1^2 r}{(r-1)^3(r+1)^2}\Bigl(
 r^3(x'_3-1)\Bigl(\mathcal{A}\bigl(-\phi_{3a}+\phi_{3s}+(x_1-1)\phi_2\bigr)
+\mathcal{V}\bigl(-\phi_{3a}+\phi_{3s}-x_1\phi_2+\phi_2\bigr)\Bigr)\\
&\qquad
+r^2(x'_3-1)\Bigl(\mathcal{A}\bigl((x_1-1)(\phi_{3a}-\phi_{3s})+\phi_4\bigr)
+\mathcal{V}\bigl((x_1-1)(\phi_{3a}-\phi_{3s})-\phi_4\bigr)\Bigr)\\
&\qquad
+r(x_1+x_3-1)\Bigl(\mathcal{A}\bigl(\phi_{3a}+\phi_{3s}+(x_1-1)\phi_2\bigr)\\
&\qquad\qquad
+\mathcal{V}\bigl(\phi_{3a}+\phi_{3s}-x_1\phi_2+\phi_2\bigr)\Bigr)\\
&\qquad
-(x_1+x_3-1)\Bigl(\mathcal{A}\bigl((x_1-1)(\phi_{3a}+\phi_{3s})-\phi_4\bigr)\\
&\qquad\qquad
+\mathcal{V}\bigl((x_1-1)(\phi_{3a}+\phi_{3s})+\phi_4\bigr)\Bigr)\Bigr),
\end{align*}
\begin{align*}
H^{F_4}_g(x_i,x'_i)&=0,
\end{align*}
\begin{align*}
H^{F^T_1}_g(x_i,x'_i)&=\frac{4 m_1^3}{r+1}\Bigl(
 r^3(\mathcal{A}+\mathcal{V})(x'_3-1)(\phi_{3a}-\phi_{3s})
-r(x_1+x_3-1)(\mathcal{A}+\mathcal{V})\\
&\qquad \times(\phi_{3a}+\phi_{3s})
-r^2\phi_4(\mathcal{A}-\mathcal{V})(x'_3-1)\\
&\qquad
-\bigl(x_1+x_3-1\bigr)\phi_4(\mathcal{A}-\mathcal{V})\Bigr)
\end{align*}
\begin{align*}
H^{F^T_2}_g(x_i,x'_i)&= -\frac{4 m_1^3}{(r-1)^2(r+1)}\Bigl(
2 r^4(\mathcal{A}+\mathcal{V})(x'_3-1)(\phi_{3a}-\phi_{3s})\\
&\qquad
-r^3(x'_3-1)\Bigl(\mathcal{A}\bigl(-\phi_{3a}+\phi_{3s}+(x_1-1)\phi_2+2\phi_4\bigr)
+\mathcal{V}\bigl(-\phi_{3a}+\phi_{3s}-x_1\phi_2+\phi_2-2\phi_4\bigr)\Bigr)\\
&\qquad
-r^2\Bigl(\mathcal{A}\bigl(\phi_{3a}((x_1-1)x'_3+x_1+2x_3-1)
+\phi_{3s}(x_1(-x'_3)+x'_3+3x_1+2x_3-3)\\
&\qquad\qquad
+\phi_4(x'_3-1)\bigr)
+\mathcal{V}\bigl(\phi_{3a}((x_1-1)x'_3+x_1+2x_3-1)\\
&\qquad\qquad
+\phi_{3s}(x_1(-x'_3)+x'_3+3x_1+2x_3-3)-\phi_4 x'_3+\phi_4\bigr)\Bigr)\\
&\qquad
-r(x_1+x_3-1)\Bigl(\mathcal{A}\bigl(\phi_{3a}+\phi_{3s}+(x_1-1)\phi_2+2\phi_4\bigr)
+\mathcal{V}\bigl(\phi_{3a}+\phi_{3s}-x_1\phi_2+\phi_2-2\phi_4\bigr)\Bigr)\\
&\qquad
+(x_1+x_3-1)\Bigl(\mathcal{A}\bigl((x_1-1)(\phi_{3a}+\phi_{3s})-\phi_4\bigr)
+\mathcal{V}\bigl((x_1-1)(\phi_{3a}+\phi_{3s})+\phi_4\bigr)\Bigr)\Bigr),
\end{align*}
\begin{align*}
H^{F^T_3}_g(x_i,x'_i)&= -\frac{4 m_1^3 r}{(r-1)^2(r+1)}\Bigl(
 r^3(x'_3-1)\Bigl(\mathcal{A}\bigl(-3\phi_{3a}+3\phi_{3s}+(x_1-1)\phi_2\bigr)
\\
&\qquad +\mathcal{V}\bigl(-3\phi_{3a}+3\phi_{3s}-x_1\phi_2+\phi_2\bigr)\Bigr)\\
&\qquad
+r^2(x'_3-1)\Bigl(\mathcal{A}\bigl((x_1-1)(\phi_{3a}-\phi_{3s})+3\phi_4\bigr)
+\mathcal{V}\bigl((x_1-1)(\phi_{3a}-\phi_{3s})-3\phi_4\bigr)\Bigr)\\
&\qquad
+r(x_1+x_3-1)\Bigl(\mathcal{A}\bigl(3(\phi_{3a}+\phi_{3s})+(x_1-1)\phi_2\bigr)\\
&\qquad\qquad
+\mathcal{V}\bigl(3(\phi_{3a}+\phi_{3s})-x_1\phi_2+\phi_2\bigr)\Bigr)\\
&\qquad
-(x_1+x_3-1)\Bigl(\mathcal{A}\bigl((x_1-1)(\phi_{3a}+\phi_{3s})-3\phi_4\bigr)\\
&\qquad\qquad
+\mathcal{V}\bigl((x_1-1)(\phi_{3a}+\phi_{3s})+3\phi_4\bigr)\Bigr)\Bigr),
\end{align*}
\begin{align*}
H^{F^T_4}_g(x_i,x'_i)&=0.
\end{align*}
The expressions for the baryonic LCDAs entering the above formulas are presented in Appendix~\ref{sec:LCDA} for completeness.
The corresponding formulas for the axial-vector and  pseudotensor  ones can be obtained by the following replacement:
\begin{eqnarray}
H^{G^{(T)}_i}_\xi&=&\pm H^{F^{(T)}_i}_\xi|_{r\to -r,\quad \phi _{2,4}\to -\phi _{2,4},\quad \mathcal{Y}\to-\mathcal{Y}},
\end{eqnarray}
where the plus and minus signs refer to $i=1,3$ and $i=2,4$, respectively.

\section{Baryonic light-cone distribution amplitudes}\label{sec:LCDA}
In the momentum space, the LCDAs of the sextet $\Omega_b$ baryon  reads~\cite{Rui:2023fiz}
\begin{eqnarray}
(\Psi_{\Omega_b})_{\alpha\beta\gamma}(x_i,\mu)=&=&\frac{1 }{6N_c}\{\frac{f^{(1)}}{4\sqrt{2}}[(\phi_2(x_2,x_3)\slashed{ n}^+
-\phi_4(x_2,x_3)\slashed{ n}^-)C^T]_{\alpha\beta}\nonumber\\&&+\frac{f^{(2)}}{4}[(\phi_{3a}(x_2,x_3)+i\phi_{3s}(x_2,x_3)
\sigma_{n^+n^-})C^T]_{\alpha\beta}\}[\gamma_5 \frac{\slashed{n}^--\slashed{n}^+}{\sqrt{2}} u_1]_\gamma.
\end{eqnarray}
where $n^+=(1,0,\textbf{0}_T)$ and $n^-=(0,1,\textbf{0}_T)$ are two dimensionless vectors on the light cone, satisfying $n^+\cdot n^-=1$.
$\phi_{2,3s,3a,4}$ are four parallel LCDAs with  definite twists,
whose expressions are  given by
\begin{eqnarray}\label{eq:twust}
\phi_2(x_2,x_3)&=&m_1^4x_2x_3\sum_{l=0}^2\frac{a_l}{\epsilon_l^4}\frac{c_l^{3/2}(\frac{x_2-x_3}{x_2+x_3})}{|c_l^{3/2}|^2}e^{-\frac{(x_2+x_3)m_1}{\epsilon_l}},\nonumber\\
\phi_{3}(x_2,x_3)&=&\frac{1}{2}m_1^3(x_2+x_3)\sum_{l=0}^2\frac{a_l}{\epsilon_l^3}\frac{c_l^{1/2}(\frac{x_2-x_3}{x_2+x_3})}{|c_l^{1/2}|^2}e^{-\frac{(x_2+x_3)m_1}{\epsilon_l}},\nonumber\\
\phi_4(x_2,x_3)&=&m_1^2\sum_{l=0}^2\frac{a_l}{\epsilon_l^2}\frac{c_l^{1/2}(\frac{x_2-x_3}{x_2+x_3})}{|c_l^{1/2}|^2}e^{-\frac{(x_2+x_3)m_1}{\epsilon_l}},
\end{eqnarray}
where $c_l$ are the Gegenbauer polynomials~\cite{Ali:2012pn}
\begin{eqnarray}
[c_0^{z}(x),c_1^{z}(x), c_2^{z}(x)]&=&[1, 2zx,2z(1+z)x^2-z],\nonumber\\
(|c_0^{1/2}|^2,|c_1^{1/2}|^2,|c_2^{1/2}|^2)&=&(1,\frac{1}{3},\frac{1}{5}),\nonumber\\
(|c_0^{3/2}|^2,|c_1^{3/2}|^2,|c_2^{3/2}|^2)&=&(1,3,6).
\end{eqnarray}
The dependence of the two shape parameters \(a_l\) and \(\epsilon_l\) on the free parameter \(A\) has been determined in Ref.~\cite{Ali:2012pn}, and these results are collected in Table~\ref{tab:LCDAss} to make the paper self-contained. For the numerical calculations, we take \(A=0.5\pm0.2\)~\cite{Ali:2012pn}.

\begin{table}[!htbh]
	\caption{ Shape parameters entering the transverse LCDAs of $b$ baryons at the scale  $\mu=1.0$ GeV. The longitudinal ones can be obtained by replacing $A$ to $1-A$.}
	\label{tab:LCDAss}
	\begin{tabular}[t]{lccccccc}
	\hline\hline
  &     & $a_0$    & $a_1$ & $a_2$ & $\epsilon_0$[GeV] &$\epsilon_1$[GeV]  &$\epsilon_2$[GeV] \\ \hline
 & $\phi_2$ & $1$ & $\cdots$    & $\dfrac{8A+1}{A+1}$ & $\dfrac{1.3A+1.3}{A+6.9}$      &$\cdots$ & $\dfrac{0.41A+0.06}{A+0.11}$ \\
 & $\phi_{3s}$ & $1$ & $\cdots$   & $\dfrac{0.17A-0.16}{A-2}$ & $\dfrac{0.56A-1.1}{A-3.22}$      &$\cdots$ & $\dfrac{0.44A-0.43}{A+0.27}$ \\
 & $\phi_{3a}$ & $\cdots$ & $1$    & $\cdots$ & $\cdots$      &$\dfrac{0.45A-0.63}{A-1.4}$ & $\cdots$ \\
 & $\phi_4$ & $1$ & $\cdots$    & $\dfrac{-0.10A-0.01}{A+1}$ & $\dfrac{0.62A+0.62}{A+1.62}$      &$\cdots$ & $\dfrac{0.87A+0.07}{A+2.53}$ \\
		\hline\hline
	\end{tabular}
\end{table}

The LCDAs of the baryon decuplet lack systematic studies; in particular, higher-twist models are still unavailable yet. Following Refs.~\cite{Farrar:1988vz,Braun:1999te,Mannel:2011xg,Han:2024ucv}, the LCDAs of $\Omega$ baryon to the leading twist accuracy are defined as
\begin{eqnarray}\label{eq:LCDAs10}
4\langle0|\epsilon^{ijk}s^i_{1\alpha}(z_1)s^j_{2\beta}(z_2)s^k_{3\gamma}(z_3)|\Omega(p_2)\rangle &=&\lambda^{1/2}_{\Omega}
[(\gamma_\mu C)_{\alpha\beta}u^\mu_{2\gamma} \mathcal{V}(z_lp')+(\gamma_\mu \gamma_5C)_{\alpha\beta}(\gamma_5u_2^\mu)_\gamma \mathcal{A}(z_lp')
\nonumber\\&&-\frac{\mathcal{T}(z_lp')}{2}(i \sigma_{\mu\nu}C)_{\alpha\beta}(\gamma^\mu u_2^\nu)_\gamma]\nonumber\\&&-f^{3/2}_{\Omega}(i \sigma_{\mu\nu}C)_{\alpha\beta}
(p'^{\mu} u_2^\nu-\frac{1}{2}m_2\gamma^\mu u_2^\nu)_\gamma \mathcal{Y}(z_lp'),
\end{eqnarray}
with $f^{1/2}_{\Omega}=\sqrt{\frac{2}{3}}\frac{\lambda^{1/2}_{\Omega}}{m_2}$.
The dimensionless amplitudes $\mathcal{V,A,T} $ determine the distribution of quarks in the helicity-\(\frac{1}{2}\)  state,
while the $\phi$ determines the one in the helicity-\(\frac{3}{2}\) state.
These model functions are still lacking at the current stage; thus we use the asymptotic forms~\cite{Farrar:1988vz}
\begin{eqnarray}
\mathcal{V, T, Y}=120x_1x_2x_3, \quad \mathcal{A}=0.
\end{eqnarray}
The values of the decay constants are set as~\cite{Farrar:1988vz}
\begin{eqnarray}\label{eq:ddd} 
|f_{\Omega}^{1/2}|&=&(1.6\pm0.4)\times 10^{-2} \text{GeV}^2,\quad |f_{\Omega}^{3/2}|=(1.7\pm0.4)\times 10^{-2} \text{GeV}^2.
\end{eqnarray} 

\end{appendix}

\bibliographystyle{bibstyle}
\bibliography{Omega_b-JHEP} 
\end{document}